\documentclass[intlimits,twoside,a4paper]{article}
\usepackage[cmyk]{xcolor} 

\usepackage[cp1251]{inputenc}
\usepackage[eqsecnum]{cmpj3}

\issue{2026}{29}{4}{43607}
\doinumber{10.5488/CMP.29.43607}
\title[Energy landscape and structural transitions of confined hydrogel particles]
{Energy landscape and structural transitions of confined hydrogel particles}
\author[A. Huerta, A. Trokhymchuk]{A. Huerta\orcid{0000-0003-2435-6397}\refaddr{label1}\thanks{Corresponding author: \email{adhuerta@uv.mx}},
        A. Trokhymchuk\orcid{0000-0003-2257-0779}\refaddr{label4}}
\addresses{
\addr{label1} Facultad de F\'isica, Universidad Veracruzana, Campus Arco Sur, Paseo 112, C. P. 91097 Xalapa, M\'exico
\addr{label4} Department for Soft Matter Theory, Yukhnovskii Institute for Condensed Matter Physics of the National Academy of Sciences of Ukraine, 79011 Lviv, Ukraine
}
\Keywords{soft matter, energy landscape, hydrogels, phenomenological elastic model, self-organization, adaptability, cooperativity, entropic and energetic networks}

\date{Received 01 October 2026; revised 10 December 2026; accepted 10 December 2026; published 30 December 2026}

\begin{document}
\maketitle

\begin{abstract}
We investigate experimentally and theoretically the self-organization of five hydrogel particles growing by hydration under quasi-two-dimensional square confinement. The system undergoes a pronounced rearrangement from a metastable amorphous-like configuration to a more ordered crystalline-like one. We describe this behavior using an elastic model involving two interconnected networks: an entropic network 
{representing geometrical excluded-volume constraints}
and an energetic network arising from elastic particle-particle and particle-wall contacts. Initially, particle rearrangements and progressive excluded-volume overlap create geometrical constraints and cages, mapping the system onto the configurational landscape of five confined hard disks. At larger particle sizes, elastic contacts form a system-spanning network capable of storing elastic energy. The competition between geometrical constraints and elastic deformation opens mechanical pathways between structural configurations, enabling the observed rearrangement. These results illustrate how particle deformability and confinement modify the geometrically constrained configurational landscape and promote structural reorganization in confined soft-particle systems.
\printkeywords
%
\end{abstract}

\section{Introduction}
Hydrogels are three-dimensional cross-linked polymer networks capable of absorbing and retaining large amounts of water while preserving mechanical coherence. Their combination of high water content, deformability, viscoelastic response, and sensitivity to environmental conditions makes them an important class of soft materials, with applications ranging from biomedical systems and drug delivery to flexible devices, environmental remediation, and industrial technologies~\cite{Chakraborty2026}. Recent developments increasingly emphasize the connection between molecular and interfacial processes and the resulting macroscopic mechanical response, making hydrogels particularly attractive systems for studying how local interactions generate a collective behavior in soft matter.
At a more elementary level, macroscopic hydrogel beads provide a convenient experimental realization of deformable particles whose size can be varied continuously through hydration. When such particles grow under confinement, their motion is governed first by geometrical restrictions and, once physical contacts are established, by elastic deformation. Therefore, they  provide a simple system in which excluded-volume constraints, mechanical contacts, confinement, and particle deformability can be observed directly during structural evolution.

{The collective behavior of deformable particles under increasingly restrictive geometrical conditions has been investigated in both microgel suspensions and granular materials. In concentrated microgel suspensions, crowding can be accommodated through particle deswelling, deformation, and interpenetration, giving rise to a structural behavior that cannot be captured by a purely hard-particle description~\cite{Karg2019}. Recent numerical studies have further demonstrated the importance of the coupling between individual particle deformation and collective structural properties~\cite{DelMonte2024}, as well as the influence of particle compressibility on the stability of crystalline structures~\cite{Alade2026}. Closely related problems arise in athermal assemblies of highly deformable particles, where densification involves particle deformation, reorganization of mechanical contacts, and collective rearrangements~\cite{Bares2022}. Moreover, recent investigations of compressed soft-particle assemblies have demonstrated how particle deformation modifies the geometry and connectivity of the interparticle void space~\cite{Vasseur2026}. Although these studies address different length scales and mechanisms of densification, they highlight a common physical problem: the interplay between geometrical constraints and particle deformability in determining the collective behavior of soft-particle systems. }

In our recent work~\cite{Huerta_elastic}, we introduced a minimal elastic model motivated by the hydration-induced growth of hydrogel beads under confinement. The model describes particle-particle and particle-wall interactions by a purely repulsive elastic potential acting under compression. Two coupled networks naturally emerge during growth. 
The first, referred to as the entropic network, is defined by overlaps of excluded volumes and consequently describes geometrical constraints on the accessible configurational space. 
{The adjective ``entropic'' is used here in a geometrical rather than a thermodynamic sense. In the equilibrium statistical mechanics of hard-particle systems, the geometry of the accessible configurational space determines the configurational contribution to entropy, while its connectivity determines the possibility of continuous overlap-free rearrangements. In the present mechanically driven system, the same geometrical construction characterizes the constraints on particle rearrangements without implying equilibrium statistical sampling, entropy maximization, or entropic forces. The term entropic network is retained to emphasize its statistical-mechanical counterpart and to maintain continuity with the terminology introduced in reference~\cite{Huerta_elastic}.}

The second, the energetic network, arises when particles establish physical contacts and deform, allowing elastic energy to be stored and mechanical forces to be transmitted through the system. Therefore, the energetic network  develops within the geometrical constraints established by the entropic network. This simple description was shown to reproduce the emergence of self-organization, adaptability, and cooperativity in confined hydrogel-particle systems.
An important feature observed in that study was the strong dependence of the final structure on the initial particle configuration. During the early stage of growth, when sufficient free volume remains available, elastic contacts mainly displace the particles and little elastic energy is stored. 
{At the same time, progressive overlaps of excluded volumes restrict the possibilities for overlap-free particle displacement and may lead to the formation of geometrically localized regions of accessible configurational space.}
Therefore, the topology generated during this stage can  retain information about the pathway through which the structure was formed. 
At larger particle sizes, the appearance of a connected network of elastic contacts introduces an additional mechanism: elastic energy can be accumulated through deformation and can contribute to driving cooperative rearrangements.

This behavior naturally suggests a connection with the classical problem of a small number of hard disks confined in a box. 
Speedy~\cite{Speedy1} and Bowles and Speedy~\cite{Speedy2} studied the configurational properties of five hard disks under confinement, providing a particularly transparent example of how excluded-volume constraints divide configuration space into regions associated with different structural arrangements.
Related studies have emphasized the importance of overlaps of excluded volumes, including those involving second neighbors, in the formation of cages and in restricting particle motion~\cite{Huerta_landscape}. Similar geometrical mechanisms have also been investigated in two-dimensional~\cite{Huerta_mechanism} and quasi-one-dimensional confined hard-particle systems~\cite{Huerta_q1d}.

There is, however, an essential distinction between hard disks and hydrogel particles. For hard disks, an excluded-volume barrier cannot be crossed: configurations separated by such a geometrical constraint remain disconnected unless sufficient free space becomes available. 
Hydrogel particles, in contrast, are deformable. Once an energetic contact network develops, continued hydration can store elastic energy and generate forces that open mechanically accessible pathways between structural configurations that would remain disconnected in the corresponding hard-disk system.
Thus, the hard-disk landscape provides a useful geometrical reference, whereas elasticity introduces an additional route for transitions between its structural basins.
The shape of the confining boundary should consequently play an important role. Our previous study considered primarily circular confinement, where the curvature of the boundary influences both particle arrangement and force transmission~\cite{Huerta_elastic}. A square container introduces flat walls and qualitatively different mechanical constraints. In particular, contacts with opposite walls can support a system-spanning elastic backbone, while excluded-volume constraints in the transverse direction can simultaneously cage individual particles. 
The competition between these two effects provides a simple mechanism by which increasing elastic deformation and mechanical loading may eventually enable a cooperative structural rearrangement.

The purpose of the present work is to investigate this mechanism experimentally and within the elastic model for the particularly instructive case of five hydrogel particles growing under quasi-two-dimensional square confinement. Experimentally, we observe the particles evolving from a dilute, fluid-like arrangement to a metastable amorphous-like configuration and, under suitable geometrical conditions, undergoing an abrupt rearrangement toward a more ordered crystalline-like configuration. We compare this evolution with simulations based on our elastic model and use 
the five-hard-disk-in-a-box configurational landscape studied by Speedy~\cite{Speedy1} and Bowles and Speedy~\cite{Speedy2}
as the corresponding geometrical reference. Our central question is how the entropic constraints established during the initial self-organization stage interact with the subsequently developing energetic contact network to permit a transition between configurations that are disconnected in the hard-disk reference system.
In this way, the present study goes beyond our previous formulation of the elastic model~\cite{Huerta_elastic}. 
Rather than asking whether a minimal elastic interaction can reproduce self-organization, adaptability, and cooperativity in confined hydrogel particles, we use that model to interpret a specific experimentally observed structural transition and to determine how particle deformability and square confinement modify the geometrically constrained configurational landscape of the corresponding hard-particle system.
The remainder of the paper is organized as follows. Section~\ref{sec-2} describes the experimental realization and image analysis of five hydrogel particles growing in a quasi-two-dimensional acrylic box. 
Section~\ref{sec-3} introduces the phenomenological description of the square-confinement geometry and its relation to the corresponding hard-disk configurational landscape.
Section~\ref{sec-4} presents the simulations and analyzes the evolution of the entropic and energetic networks during growth and structural rearrangement. The main conclusions are summarized in section~\ref{sec-5}.

\section{Experiment: methodology and observation}
\label{sec-2}

{The experiments were conducted using commercial hydrogel spheres composed of cross-linked sodium polyacrylate. Prior to hydration, the dry beads had an initial diameter of $D_0 \approx 2.0\text{--}2.5\,\mathrm{mm}$. In the experiment analyzed in this work, five beads ($N = 5$) were placed inside a rigid, transparent acrylic box with inner lateral dimensions of   26.43 mm in $x$ direction and 27.83 mm in $y$ direction,
and an inner height of $h = 10\,\mathrm{mm}$. The height of the box was chosen to restrict the hydrated particles to a single layer, thereby providing quasi-two-dimensional confinement. 
{The acrylic box was bounded vertically by rigid bottom and top plates, while lateral openings allowed the initially dehydrated particles to be introduced into the box and ensured continuous contact with the surrounding water during hydration. The acrylic box was immersed in a substantially larger glass container filled with water at room temperature. During filling, fluid-induced displacement of the dry beads prevented precise control of their initial positions, resulting in different initial particle configurations across experimental trials.}

{Five exploratory experimental runs were conducted to investigate the influence of the initial particle configuration and the lateral dimensions of the confining box on structural evolution during hydration. In the two experiments performed using a $26.43 \times 27.83\,\mathrm{mm}$ quasi-square box, two distinct structural pathways were observed. In one experiment, a more symmetric initial particle configuration evolved directly toward a crystalline-like arrangement without passing through an intermediate amorphous-like state. In the other experiment, a less symmetric initial configuration evolved into a metastable amorphous-like arrangement, followed by an abrupt collective rearrangement toward a crystalline-like structure upon further growth. The latter experiment is analyzed in detail in the present work. In three additional experiments conducted using larger square boxes, the particles formed amorphous-like configurations but did not undergo a transition toward a crystalline-like arrangement, even upon completion of hydration. These observations indicate that both the initial particle configuration and the relative size of the hydrated particles with respect to the confining box play important roles in determining the structural evolution of the system.  }

The system was illuminated from below, and the hydration process was recorded from above using a Logitech webcam over a period of $10\,\mathrm{h}$. A sequence of $1501$ frames, separated by a uniform time interval of $\Delta t = 24\,\mathrm{s}$, was extracted from the recording to follow the structural evolution of the system. The recorded images were processed using Fiji: they were converted to 8-bit grayscale, cropped to the region containing the acrylic box, and adjusted in brightness and contrast to facilitate particle identification.

\begin{figure}[h]
	\centering
a)\includegraphics[width=0.30\textwidth]{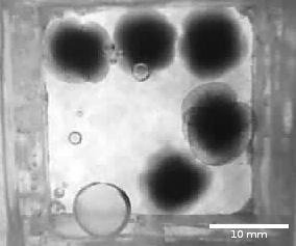}b)\includegraphics[width=0.30\textwidth]{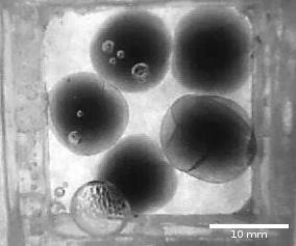}c)\includegraphics[width=0.30\textwidth]{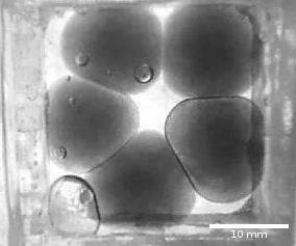}
d)\includegraphics[width=0.30\textwidth]{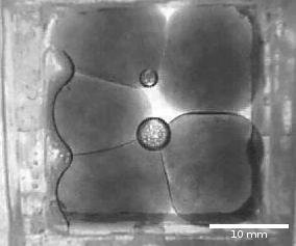}e)\includegraphics[width=0.30\textwidth]{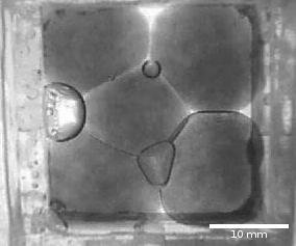}f)\includegraphics[width=0.30\textwidth]{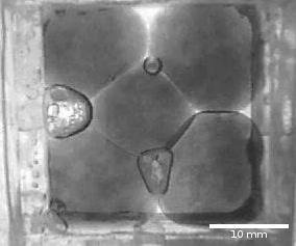}
\caption{Experimental evolution of five hydrogel particles during hydration under quasi-two-dimensional square confinement. Representative configurations correspond to frames (a)~1, (b)~91, (c)~401, (d)~801, (e)~1201, and (f)~1501 of the processed recording. The particles evolve from an initially dilute configuration through a metastable amorphous-like arrangement and finally undergo a collective rearrangement toward a more ordered crystalline-like structure. The height of the acrylic box in the $z$ direction restricts the particles to a single layer. The scale bar corresponds to 10 mm. 
{Note that the system consists solely of the $N = 5$ swollen hydrogel beads; the smaller circular features visible inside the interstitial and contact regions correspond to trapped air bubbles nucleated during hydration rather than additional particles.} 
Supplementary video: \url{https://youtu.be/ELvzwhoOmcA}.}
 \label{fig1}
\end{figure}

Figure~\ref{fig1} shows six representative configurations extracted from the experiment, corresponding to frames 1, 91, 401, 801, 1201, and 1501. Initially [figure~\ref{fig1}(a)], the particles are sufficiently separated that their growth is accompanied mainly by translational motion within the available space. As hydration proceeds, the particles approach one another and the confining walls, eventually forming the pentagonal, amorphous-like arrangement shown in figure~\ref{fig1}(b). Subsequent growth becomes progressively constrained, and particle deformation becomes visible through the appearance of flattened particle-particle and particle-wall contact regions [figures~\ref{fig1}(c)--\ref{fig1}(e)]. Finally, the system undergoes a pronounced collective rearrangement and reaches the more ordered crystalline-like configuration shown in figure~\ref{fig1}(f).

Therefore, the evolution observed in figure~\ref{fig1}  exhibits two qualitatively different stages. During the first stage, particle growth is accommodated predominantly through particle displacement and structural self-organization, with little visible deformation. During the second stage, the available configurational space becomes strongly restricted and continued hydration produces appreciable elastic deformation at the contacts. The system remains for a comparatively long time in the amorphous-like configuration before undergoing the abrupt rearrangement toward the crystalline-like structure.
{To quantify this evolution, the positions of the particle centers and their common effective radius were determined from the recorded images using GeoGebra. During the initial stage of growth (approximately up to frame 91), when particle deformation remained
small, the particle centers and the common radius $r(f)$, where
$f$ denotes the frame number, were obtained by fitting congruent
circles to the approximately circular portions of the projected
particle contours.}
At later stages of growth, when appreciable deformation developed,
the particle centers and the common radius were determined using
the Voronoi-based geometrical construction introduced in our
previous work~\cite{Huerta_elastic}. The positions and radii of
the circles were adjusted so that the intersection chords of
neighboring overlapping circles approximately coincided with the
observed flattened particle-particle contact interfaces, taking
into account the corresponding Voronoi cells and the boundaries
of the confining box (see supplementary videos at \url{https://youtu.be/ZAhX4054l90}).

{The radius determined in this way should be interpreted as an
effective in-plane radius rather than the actual radius of a
spherical particle. The corresponding effective diameter is
defined as $D(f)=2r(f)$. Within this geometrical representation,
overlaps between neighboring circles and between circles and
the confining walls characterize particle deformation rather
than physical interpenetration. This construction provides a
natural connection between the experimentally observed
configurations and the two-dimensional elastic model employed
below. The resulting trajectories of the particle centers are
analyzed in section~\ref{sec-3}.

The evolution of the effective in-plane radius $r(f)$ during
hydration is shown in figure~\ref{fig:swelling}. The experimental
data were obtained from 18 selected frames covering the entire
recorded growth process. The effective particle radius increases
from $4.61\,\mathrm{mm}$ at frame 1 to $8.45\,\mathrm{mm}$ at
frame 1501. The observed dependence of the effective radius on
the frame number $f$ is well represented by the empirical
four-parameter growth law
\begin{equation}
r(f) = r_0 + \frac{r_{\max}-r_0}{1+(f_0/f)^p},
\label{eq:swelling}
\end{equation}
with the fitted parameters $r_0 = 4.61\,\mathrm{mm}$,
$r_{\max} = 9.47\,\mathrm{mm}$, $f_0 = 436.5$, and $p = 1.11$.
Here, $r_0$ and $r_{\max}$ represent the lower and upper
limiting radii of the empirical growth law, corresponding
to $f\to 0^+$ and $f\to\infty$, respectively.
Note that $r_0$ does not correspond to the radius of the dry
particles, since hydration had already commenced before the
recording started. The analytical representation of the
experimental growth law given by equation~(\ref{eq:swelling})
was used to prescribe particle growth in the numerical
simulations.

\begin{figure}[htbp]
\centering
\includegraphics[scale=1.3]{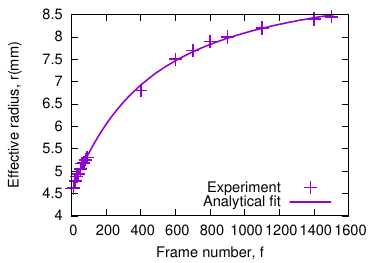}
\caption{(Colour online) Evolution of the effective in-plane radius $r$ of the hydrogel particles during hydration under quasi-two-dimensional confinement. Symbols represent the experimental data obtained from selected frames using the geometrical construction described in the text. The solid curve represents the empirical growth law given by equation~(\ref{eq:swelling}).
}
\label{fig:swelling}
\end{figure}

The experimentally observed sequence is particularly useful for comparison with the configurational landscape of five hard disks confined in a box~\cite{Speedy1,Speedy2}. The amorphous-like and crystalline-like arrangements observed during hydration correspond geometrically to characteristic configurations of that reference system. There is, however, an essential difference: hard disks cannot cross an excluded-volume barrier by deformation, whereas hydrogel particles can deform under sufficiently strong confinement. The experiment therefore provides a direct means of investigating how elasticity modifies the geometrically constrained configurational landscape. 
This comparison, and the role of elastic interactions in enabling the observed rearrangement, are developed in sections~\ref{sec-3} and~\ref{sec-4}.

{It should be emphasized that the experimental confinement is
quasi-two-dimensional rather than strictly two-dimensional.
Already at frame 91, the effective in-plane diameter of the
hydrogel particles ($D_1 = 10.60\,\mathrm{mm}$) exceeds the
height of the acrylic box ($h = 10\,\mathrm{mm}$).
Vertical confinement thus becomes relevant at a relatively
early stage of hydration. As hydration proceeds, particle
growth is accommodated by lateral expansion and deformation
under both vertical and lateral confinement. The resulting
vertical flattening may influence the mechanical response
of the particles to lateral compression. Although the top-view
images allow us to characterize the in-plane structural
evolution, they do not provide direct information on the
three-dimensional particle shapes or the distribution of
elastic stresses within the particles. The strictly
two-dimensional elastic model employed below should therefore
be regarded as an effective description of the in-plane
structural evolution rather than a quantitative representation
of the full three-dimensional deformation of the hydrogel
particles.}

\section{Phenomenological modeling}
\label{sec-3}

To interpret the structural evolution observed experimentally, we extend the phenomenological description introduced in our previous work~\cite{Huerta_elastic} from circular to square confinement. The essential difference between the two geometries is illustrated schematically in figure~\ref{fig2}. For a particle confined within a circular boundary, figure~\ref{fig2}(a), contact with the wall generates a restoring force directed toward the center of the container. 
Consequently, the particle-wall interaction potential
increases with radial displacement from the center
once contact with the wall is established.
In a square box, figure~\ref{fig2}(b), by contrast, the particle interacts independently with the four flat walls. Away from the corners, contact with one wall produces a force normal to that wall, whereas simultaneous contacts with two opposite walls constrain motion in one direction while leaving displacement in the perpendicular direction possible. The confinement geometry therefore modifies both the accessible particle trajectories and the manner in which elastic stresses can propagate through the system.
For the present five-particle system, this distinction becomes especially important once the growing particles establish contacts with one another and with the walls. A particle confined between two opposite walls may become part of a mechanically connected sequence of contacts spanning the box in one direction. At the same time, excluded-volume constraints generated by the neighboring particles restrict its motion in the transverse direction. Thus, square confinement naturally permits a competition between directional elastic loading and geometrical caging.

\begin{figure}[h]
	\centering
	a)\includegraphics[width=0.425\textwidth]{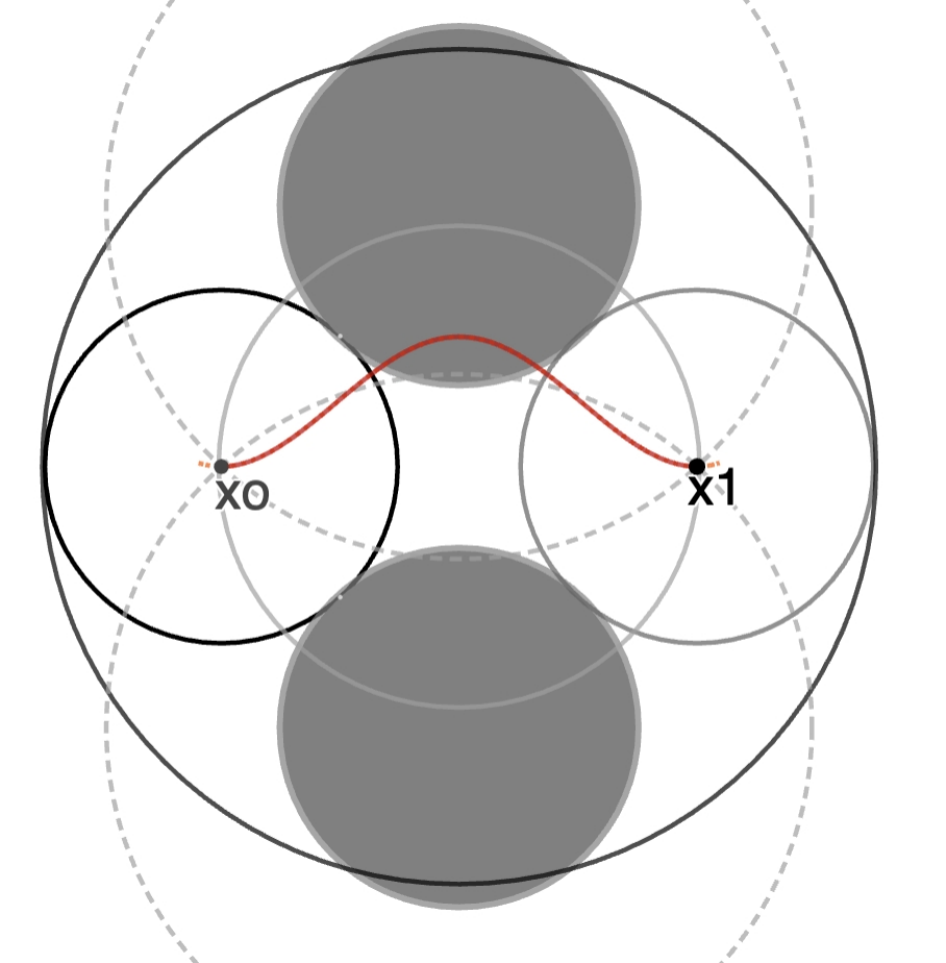} b)\includegraphics[width=0.425\textwidth]{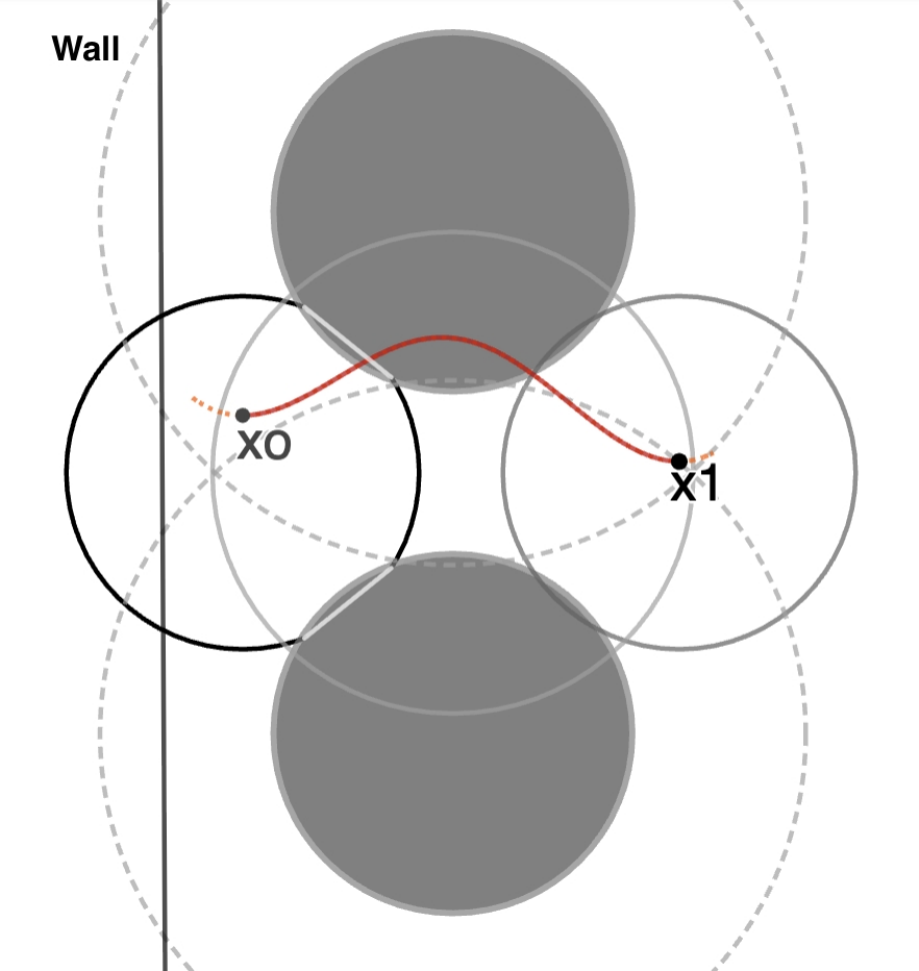}
	\caption{(Colour online) Schematic representation of the confinement geometry and particle-wall interactions for (a) a circular container and (b) a square box. The grey disks represent two neighboring particles whose positions are kept fixed, while the dashed circles indicate the boundaries of their corresponding excluded areas. The unfilled solid circles represent the mobile particle at two positions, $x_0$ and $x_1$, corresponding to local minima of its potential energy. The red curve schematically represents the potential-energy profile, illustrating the energy barrier separating these two minima. In circular confinement, wall contact generates a restoring force directed toward the container center. In square confinement, interactions with the flat walls act independently along the corresponding normal directions, allowing mechanically constrained motion to develop differently along the two Cartesian directions.}
	\label{fig2}
\end{figure}

Figure~\ref{fig3}(a) shows the trajectories of the five particle centers obtained from the experimental recording described in section~\ref{sec-2}. The positions corresponding to the selected experimental frames are indicated along the trajectories. During the initial stage of hydration, the particles undergo comparatively large displacements while remaining approximately circular. Their growth is therefore accommodated predominantly by translational rearrangement rather than by elastic deformation. This stage corresponds to the progressive self-organization of the system within the geometrically accessible configurational space.
As hydration proceeds, the trajectories become increasingly localized. The particles approach one another and the confining walls, and the available free space becomes progressively divided into restricted regions. In the language introduced in reference~\cite{Huerta_elastic}, the overlaps of the corresponding excluded volumes define an entropic network: a geometrical network that constrains the accessible configurations without itself representing a mechanically stressed contact network. The resulting localization can be interpreted as the formation of cages around individual particles.
 Here, caging refers to geometrical localization rather than localization through thermal sampling. For a given instantaneous arrangement of the surrounding particles, the overlap of their excluded volumes may prevent a tagged particle from leaving its local environment along a continuous overlap-free pathway. In the present system, such geometrical constraints become mechanically relevant when growth-induced particle displacements encounter them.

\begin{figure}[h]
	\centering
	a)\includegraphics[width=0.48\textwidth]{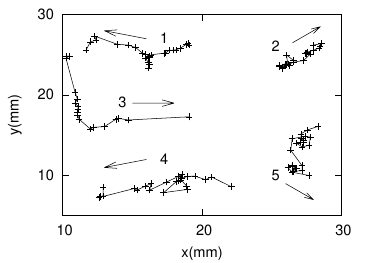}
	b)\includegraphics[width=0.45\textwidth]{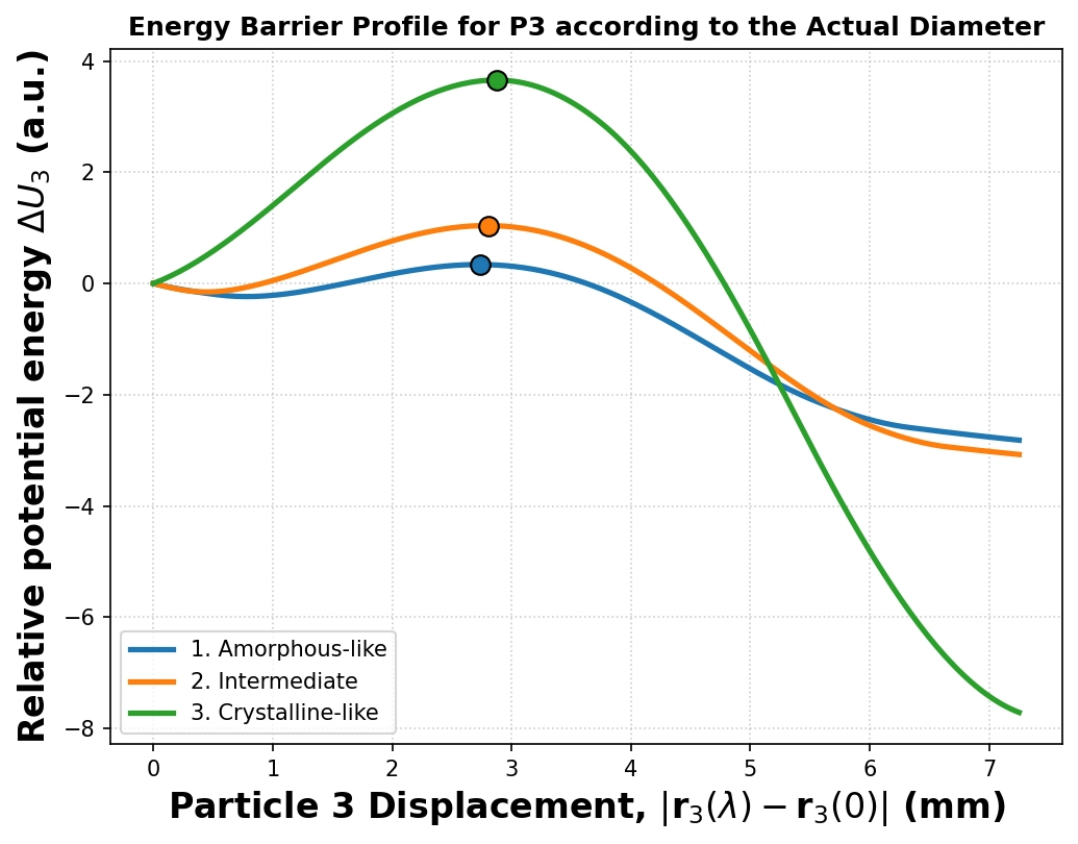}
	\caption{(Colour online) (a) Trajectories of the centers of the five hydrogel
		particles obtained from the experimental recording during
		hydration under square confinement. Symbols indicate the
		particle positions corresponding to selected frames shown in
		figure~\ref{fig1}. The initially extended trajectories become progressively
		localized as excluded-volume constraints and elastic contacts
		develop during growth.
		(b)~Relative elastic potential-energy profiles experienced by
		particle 3 along its trajectory $\lambda$, calculated while
		keeping the positions of the remaining particles fixed.
		The three curves correspond to the amorphous-like
		($D_1=10.60\,\mathrm{mm}$), intermediate
		($D_2=16.40\,\mathrm{mm}$), and crystalline-like
		($D_3=16.90\,\mathrm{mm}$) configurations shown in figure~\ref{fig5}.
		For each curve, the energy at zero displacement is taken as
		the reference value. The profiles characterize the elastic-energy
		cost associated with displacement of particle 3 within the
		geometrically constrained environment established by the
		surrounding particles.
		The coordinate origin in panel~(a) is defined with respect
		to the experimental image rather than the walls of the
		confining box.}
	\label{fig3}
\end{figure}

At larger particle sizes, physical particle-particle and particle-wall contacts become increasingly important. The hydrogel particles then deform, and elastic energy can be stored in the corresponding contacts. These contacts constitute the energetic network. Because of the square geometry, sequences of elastic contacts can connect opposite walls of the container and form a system-spanning mechanical backbone. Continued hydration then increases the elastic deformation while the entropic network simultaneously restricts the possible relaxation pathways.
This evolution can be related to the configurational landscape previously obtained for five hard disks confined in a square box~\cite{Speedy1,Speedy2}. 
In the hard-disk reference system, excluded-volume constraints restrict the pathways connecting distinct structural arrangements in configuration space. The amorphous-like configuration observed in the experiment corresponds geometrically to one such locally confined arrangement, whereas the final crystalline-like configuration belongs to a more ordered region of the configurational landscape.
For perfectly hard disks, a transition between configurations separated by an excluded-volume barrier cannot occur unless sufficient free volume is available to provide a continuous allowed pathway.

The importance of the pathway through an evolving energy landscape has also been emphasized in recent studies of mechanical memory and hysteresis. Lindeman et al.~\cite{Varda} considered simple bistable spring systems and demonstrated that the state selected during deformation can result from a competition between energetic relaxation and the pathway imposed by the driving dynamics. In their dynamical hysteron model, sufficiently slow driving favors relaxation toward the energetically preferred minimum, whereas faster driving can trap the system in a metastable state determined by its trajectory through configuration space. Although the hydration-driven hydrogel system considered here is different and our modeling is essentially quasi-static, this picture provides a useful analogy: the structure reached during growth can depend not only on the final energy landscape but also on the configurational pathway by which that landscape is explored.
Hydrogel particles differ fundamentally in this respect. Their finite deformability allows continued hydration to generate elastic compression after the geometrical degrees of freedom have become strongly restricted. Consequently, elastic energy can accumulate within the energetic network. 
When the mechanically driven displacement becomes sufficiently large, elastic deformation can open a mechanically accessible pathway between structural configurations that would remain disconnected in the corresponding hard-disk system. 

The resulting collective rearrangement then carries the system
into another region of the configurational landscape. A more
direct representation of the elastic contribution to this
mechanism is provided by figures~\ref{fig3}(b) and \ref{fig4}. In figure~\ref{fig3}(b) we show
the elastic potential-energy profiles as a function of the
displacement experienced by particle 3 along its trajectory
$\lambda$. The three curves represent static cross-sections
of the relative elastic energy landscape
$\Delta U_3(\lambda)=U_{\mathrm{tot}}(\lambda)
-U_{\mathrm{tot}}(0)$ evaluated at three fixed effective
particle diameters corresponding to the amorphous-like
($D_1=10.60\,\mathrm{mm}$, frame 91), intermediate
($D_2=16.40\,\mathrm{mm}$, frame 1101), and crystalline-like
($D_3=16.90\,\mathrm{mm}$, frame 1501) configurations.  

\begin{figure*}[h]
	\centering
	\begin{minipage}{0.95\linewidth}
		\noindent\includegraphics[width=\linewidth]{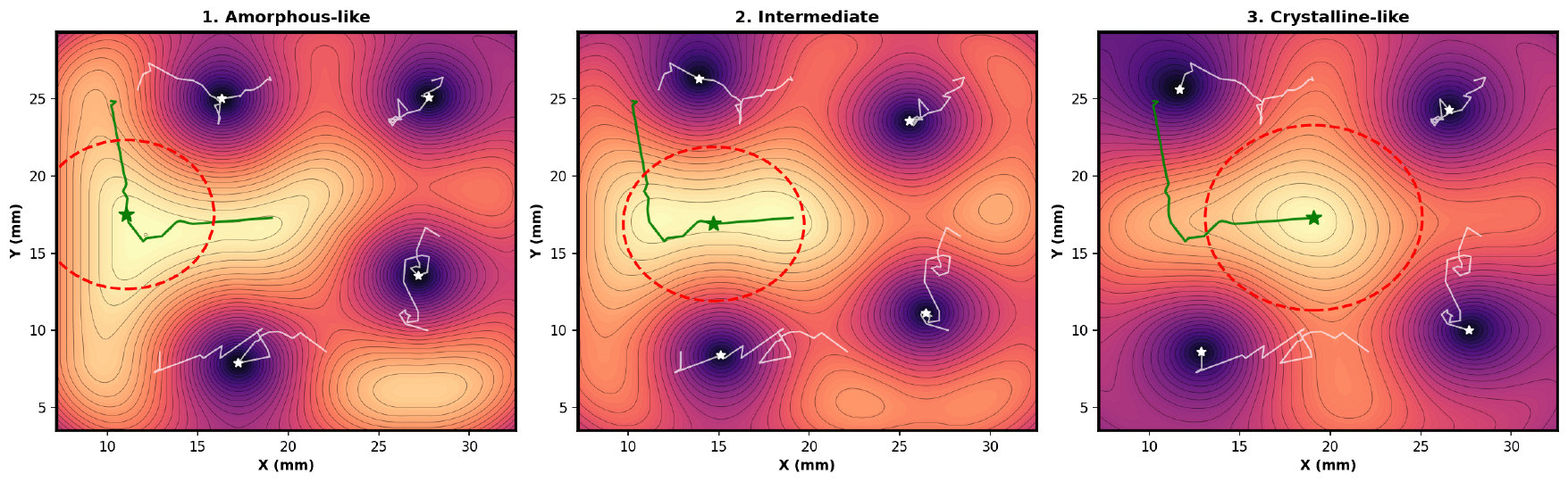}\par
		\noindent
		\hspace*{0.035\linewidth}%
		\includegraphics[width=0.295\linewidth]{Fig1b_91}%
		\hspace{0.038\linewidth}%
		\includegraphics[width=0.295\linewidth]{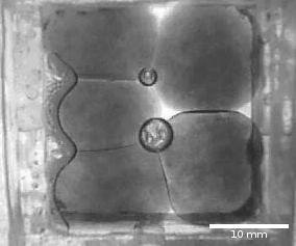}%
		\hspace{0.038\linewidth}%
		\includegraphics[width=0.295\linewidth]{Fig1f_1501}
	\end{minipage}
	\caption{(Colour online) Contour plots of the elastic-energy landscape
		experienced by particle 3, calculated with the dimensionless  model elastic constant $k=1$ while keeping the positions of the remaining
		particles fixed. The three landscapes correspond to the
		amorphous-like (frame 91, $D_1=10.60\,\mathrm{mm}$),
		intermediate (frame 1101, $D_2=16.40\,\mathrm{mm}$), and
		crystalline-like (frame 1501, $D_3=16.90\,\mathrm{mm}$)
		configurations shown below the corresponding panels.
		The coordinate system is the same as in figure~\ref{fig4}(a), with
		the origin defined with respect to the experimental image
		rather than the box walls.}
	\label{fig4}
\end{figure*}

The crystalline-like curve exhibits the highest energy barrier
along the selected displacement pathway. However, the
experimentally observed structural transition does not involve
crossing this barrier at a fixed particle diameter. Instead,
continued hydration progressively modifies both the geometrical
constraints and the elastic energy landscape. At smaller
particle diameters, the system remains localized within the
amorphous-like configuration primarily due to geometrical
constraints. As the particles grow toward the intermediate
diameter $D_2$, compression against neighboring particles and
the rigid acrylic boundaries increases the elastic loading of
the amorphous-like configuration. Unlike ideal hard disks,
for which the excluded-volume constraints prohibit passage
through geometrical bottlenecks, deformable particles can
access such pathways at a finite elastic-energy cost.
The collective rearrangement toward the crystalline-like
configuration can therefore be understood in terms of the
evolution of the elastic energy landscape during particle
growth.

Figure~\ref{fig4} extends the one-dimensional representation
shown in figure~\ref{fig3}(b) to the corresponding two-dimensional
elastic-energy landscapes.
For each of the three selected configurations --- amorphous-like, intermediate, and crystalline-like --- the positions of the remaining particles are kept fixed, so that the calculated landscape represents the elastic-energy cost associated with displacement of particle 3 within the instantaneous geometrical environment. Therefore, these landscapes should  not be interpreted as the complete configurational landscape of the five-particle system. Rather, they provide a reduced representation of how the elastic contribution experienced by an individual particle changes as the surrounding structure evolves. Together with the experimentally observed trajectories, they illustrate how progressive confinement and the development of elastic contacts can modify the mechanically accessible pathways between geometrically distinct configurations.

This interpretation emphasizes that the transition does not result from elasticity or excluded-volume constraints independently. The excluded-volume geometry establishes cages and restricts the accessible configurational pathways, whereas elastic deformation introduces mechanical pathways that are absent in the corresponding hard-disk system. The experimentally observed structural evolution is therefore interpreted as arising from the competition between the entropic and energetic networks introduced in reference~\cite{Huerta_elastic}.

The phenomenological picture developed here provides the basis for the numerical simulations presented in section~\ref{sec-4}. There we examine explicitly how the two networks evolve during particle growth and whether the minimal elastic model reproduces the experimentally observed transition from the metastable amorphous-like configuration toward the more ordered structure.

\section{Elastic model simulation: results and discussion}
\label{sec-4}

To examine the mechanism suggested by the experiment and the phenomenological picture discussed above, we performed numerical simulations using the elastic model introduced in reference~\cite{Huerta_elastic}. 
{Five initially non-overlapping elastic particles of identical
radius were placed inside a square container of side length
$L=30$ mm bounded by hard walls. 
In the numerical simulations, the side length $L$
of the square container is taken as the unit of
length, while dimensional lengths are reported
in millimeters. 
The common nominal particle radius $R$ was progressively increased from 
$R_{\mathrm{ini}}=4.61$ 
mm to $R_{\mathrm{fin}}=8.45$  
mm, corresponding to the initial and final nominal packing fraction $\phi = N\piup R^2/L^2$ values of
$\phi_{\mathrm{ini}}\approx 0.371$ and $\phi_{\mathrm{fin}}\approx 1.246$,
respectively. In 
simulated growth sequences, all five
particles maintained the same nominal radius at each growth
step.}
After each growth step, the particle coordinates were relaxed by minimizing the elastic energy. 
{In this way, hydration is represented as a quasi-static increase in particle size, with particle rearrangements driven by elastic forces generated through contacts with neighboring particles and the confining walls. No thermal motion or statistical sampling of the accessible configurational space is introduced.}

{The representation of particle deformation through effective pairwise elastic interactions is necessarily approximate. At sufficiently large deformations, a more quantitative description may require explicit consideration of particle shape, nonlinear material response, and many-body effects~\cite{DelMonte2024,Bares2022}. The purpose of the present minimal elastic model, however, is not to reproduce the detailed constitutive behavior of individual hydrogel particles but to identify the essential geometrical and mechanical mechanisms underlying their collective structural evolution.}

Two different networks are monitored during this process. The first is the entropic network, defined geometrically through overlaps of the excluded volumes associated with neighboring particles and with the confining boundaries. Such overlaps progressively restrict the available free volume and can eventually localize a particle within a cage. 
{The entropic network does not itself generate forces in the present model. Instead, it characterizes the geometrical environment within which mechanically induced rearrangements take place. When a growth-induced displacement encounters the boundary of a geometrical cage, further displacement in that direction requires either a rearrangement of the surrounding particles or elastic deformation. Thus, the geometrical constraints become mechanically relevant through the development and reorganization of elastic contacts.}
This geometrical interpretation is closely related to the classical free-volume picture for hard disks, where increasing density changes the topology and connectivity of the accessible free volume~\cite{Hoover}. In extended hard-disk systems, Hoover et al. associated this change with a percolation transition from extensive to localized free volume. The present five-particle confined system is, of course, too small for a thermodynamic percolation transition; 
here the term percolation is used only in the geometrical sense of the formation of a connected network spanning the container.
The second network is the energetic network, formed by actual particle-particle and particle-wall contacts that carry elastic forces. Since physical contact requires a smaller separation than overlap of the corresponding excluded volumes, the energetic network develops within the constraints already established by the entropic network. During the early stage of growth, particles can respond primarily by translation and rearrangement, so that geometrical constraints may develop while the accumulated elastic energy remains small. 
At later stages, when the available configurational freedom has been substantially reduced, further growth produces particle deformation and a mechanically connected contact network capable of storing elastic energy. 
More generally, studies of elastic networks have shown that geometrical connectivity and mechanical rigidity are distinct properties and that the elastic response depends on the mechanical state of the network~\cite{Thorpe}.

To characterize the development of mechanical connectivity of the energetic contact network along the $x$ direction, in what follows we  introduce the effective affine network stiffness.
To do so, first, we note that for two overlapping particles $i$ and $j$, the elastic interaction is described by the harmonic contact potential~\cite{ Huerta_elastic} 
\begin{equation} 
U_{ij} = \frac{1}{2}k\delta_{ij}^{2} 
\qquad \text{with} \qquad  
\delta_{ij} = (R_i+R_j)-r_{ij} > 0\,, 
\tag{4.1} 
\end{equation} 
where $r_{ij}=|\mathbf{r}_i-\mathbf{r}_j|$ is the distance between the particle centers, $R_i$ and $R_j$ are their radii, and $k$ is the dimensionless contact spring constant~\cite{ Huerta_elastic}. In all numerical simulations presented below,
the dimensionless contact spring constant is
set to $k=1$.
{Although equation~(4.1) is written in a general form allowing for
particles of different radii, all particles in the present simulations have the same nominal radius, i.e., $R_i=R_j=R$ at each growth step. Consequently, the particle-particle overlap reduces to $\delta_{ij}=2R-r_{ij}$.}
Similarly, when a particle $i$ comes into direct compression against any of the four rigid walls of the square container $[0, L] \times [0, L]$, the particle-wall ($iw$) interaction is governed by an analogous one-sided harmonic potential~\cite{Huerta_elastic},
\begin{equation} 
U_{iw} = \frac{1}{2} k \delta_{i,w}^2
\qquad \text{with} \qquad 
\delta_{i,w} = R_i - r_{iw} > 0\,, 
\tag{4.2} 
\end{equation} 
where 
$r_{iw}$ is the distance between the particle center and one of the four square-container walls, and the wall overlaps are defined as $\delta_{i,x_0} = R_i - x_i$;\, $\delta_{i,x_L} = R_i - (L - x_i)$;\, $\delta_{i,y_0} = R_i - y_i$\, and $\delta_{i,y_L} = R_i - (L - y_i)$ (see reference~\cite{Huerta_elastic} for details).  
{Both interaction potentials vanish for nonpositive
overlaps, i.e., $U_{ij}=0$ for $\delta_{ij}\leqslant 0$
and $U_{iw}=0$ for $\delta_{i,w}\leqslant 0$.}
Then, to quantify the instantaneous stiffness of the resulting contact network in the $x$ direction, we define
\begin{equation}
K_{xx}^{\mathrm{aff}} =
\frac{1}{2V_0}
\left[
\sum_{\langle i,j\rangle_{\mathrm c}} k
\left(
\frac{\Delta x_{ij}}{r_{ij}}
\right)^2
+ \sum_{\langle i,w\rangle_{\mathrm c}} k
\right]\,,
\tag{4.3}
\label{eq-4.3}
\end{equation}
where $V_0=L^2$ and $\Delta x_{ij}=x_i-x_j$. The first sum extends over all overlapping particle pairs and the factor $(\Delta x_{ij}/r_{ij})^2=\cos^2\theta_{ij}$ weights each active particle-particle contact according to its orientation relative to the $x$ direction. 
The second sum extends over all active particle-wall
contacts with the two walls perpendicular to the
$x$ direction ($\delta_{i,x_0}>0$ or $\delta_{i,x_L}>0$),
each contributing the full contact stiffness $k$.
The prefactor $1/(2V_0)$ defines the normalization
adopted here for the effective affine network stiffness.
Thus, $K_{xx}^{\mathrm{aff}}$ provides a normalized
measure of the instantaneous stiffness of the energetic
contact network along the $x$ direction, accounting
for the number and orientation of mechanically active
contacts. This quantity should not be interpreted
as a conventional macroscopic elastic modulus of
the confined five-particle system.
The minimization algorithm and the growth step are the same as in our previous study~\cite{ Huerta_elastic}. 

Figure~\ref{fig9} shows the evolution of the effective affine network stiffness $K_{xx}^{\mathrm{aff}}$ as a function of the nominal
packing fraction $\phi=N\piup R^2/L^2$, comparing two structural
pathways obtained using the same quasi-static growth and
energy-minimization protocol but different initial particle
configurations. Here, $\phi$ is defined in terms of the nominal
particle radius $R$, without accounting for particle-particle
and particle-wall overlaps. Consequently, $\phi$ can exceed
unity and should not be interpreted as the actual fraction
of the box area occupied by the particles. 
{The two types of structural evolution are illustrated in figures~\ref{fig5} and \ref{fig6} using separate simulations of the amorphous-like and crystalline-like branches, respectively.}

	\begin{figure}[h]
		\centering\includegraphics[width=0.7\textwidth]{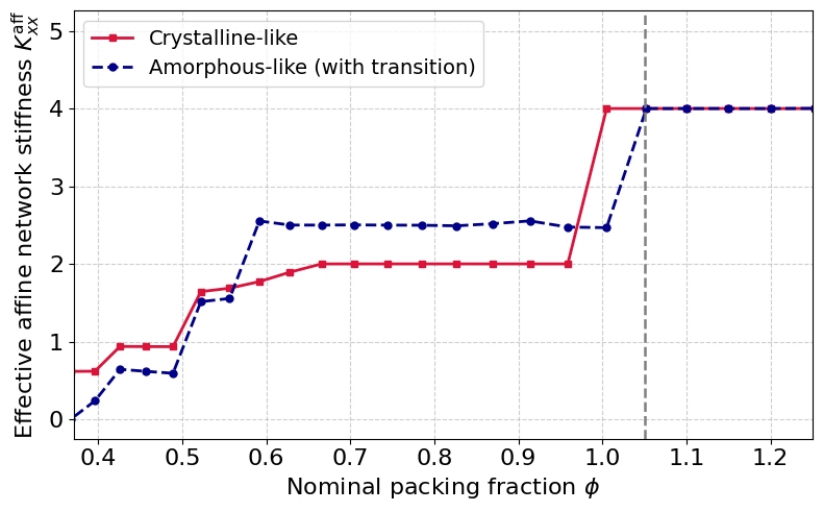}
		\caption{(Colour online) Evolution of the effective affine network stiffness
			$K_{xx}^{\mathrm{aff}}$ as a function of the nominal
			packing fraction $\phi$ for two simulated growth
			sequences following the structural pathways illustrated
			in figures~\ref{fig7} (amorphous-like branch with structural
			transition) and \ref{fig8} (crystalline-like branch).
			The discrete changes in $K_{xx}^{\mathrm{aff}}$ reflect the formation and reorganization of mechanically active particle-particle and particle-wall contacts during particle growth. The vertical dashed line indicates the amorphous-like-to-crystalline-like structural transition.} 
		\label{fig9}
	\end{figure}

Two features of figure~\ref{fig9} deserve particular attention. First, 
in the intermediate range of nominal packing fractions 
(\(\phi\approx 0.6\)--1.0), the amorphous-like branch exhibits a higher effective affine network stiffness than the crystalline-like branch. According to equation~\eqref{eq-4.3}, this difference reflects the number and orientation of mechanically active contacts. In particular, contacts oriented predominantly along the \(x\) direction contribute more strongly to \(K_{xx}^{\mathrm{aff}}\) than contacts oriented along the diagonals of the square container. A less symmetric configuration can therefore exhibit a larger effective stiffness along a selected direction.
Second, the two branches attain the same limiting
value of $K_{xx}^{\mathrm{aff}}$ at $\phi\approx 1.05$,
where the initially amorphous-like configuration
undergoes a structural transition to a crystalline-like
configuration. The coincidence of the two branches
is consistent with the formation of similar
crystalline-like contact networks. More generally,
the effective affine network stiffness should not
be regarded as a structural order parameter, since
different particle configurations and contact
networks may yield the same projected contact stiffness.
For the final symmetric crystalline-like configuration,
the contributions of the particle-particle and
particle-wall contacts in equation~\eqref{eq-4.3} yield
$K_{xx}^{\mathrm{aff}}=4$ in the adopted reduced units,
in agreement with the limiting value observed
in figure~\ref{fig9}.

It is also important to distinguish the effective affine network stiffness from the accumulated elastic energy. Whereas the former depends on the number and orientation of active contacts, the latter depends on the magnitudes of particle-particle and particle-wall overlaps. Consequently, elastic energy can continue to accumulate even when \(K_{xx}^{\mathrm{aff}}\) remains unchanged. 
Neither the higher stiffness of the amorphous-like
branch nor the coincidence of the two branches
at the structural transition contradicts the proposed
mechanism of mechanically driven structural rearrangement.

{For comparison with the experimental observations, we define
the corresponding experimental nominal packing fraction as
$\phi_{\mathrm{exp}}(f)=N\piup r^2(f)/(L_xL_y)$, where $r(f)$
is the effective in-plane radius determined in section~\ref{sec-2}
and $L_x$ and $L_y$ are the actual lateral dimensions of the
experimental box. For the three characteristic configurations
considered in section~\ref{sec-3}, the resulting nominal packing
fractions are approximately 0.60, 1.44, and 1.52,
respectively. Thus, the experimental intermediate configuration
is characterized by a larger nominal packing fraction than
that at which the structural rearrangement occurs in the
simulations ($\phi_{\mathrm{sim}}\approx 1.05$).
Comparing the experimental and simulated
configurations at the same nominal particle radius,
it should be noted that, owing to the smaller lateral
area of the experimental box, the experimental nominal
packing fraction is approximately 22\% higher than
the simulated one. Differences in the mechanical
response of the particles may also contribute to
the observed quantitative discrepancy.
In particular, vertical flattening of the hydrogel particles
may modify their mechanical response to lateral compression.
In addition, friction between the particles and the confining
surfaces and the slight departure of the experimental box
from square geometry may influence the conditions under
which the structural rearrangement occurs. These effects
are not explicitly incorporated into the present
two-dimensional elastic model. The agreement between
experiment and simulation should therefore be regarded
as primarily qualitative.}

As shown in figure~\ref{fig9}, $K_{xx}^{\mathrm{aff}}$ changes in discrete steps as particle growth creates or reorganizes mechanically active contacts. 
Its evolution therefore provides a measure of the progressive development of mechanical connectivity within the energetic contact network and complements the geometrical information provided by the entropic network.
This distinction also clarifies the use of the energy-landscape picture. For a system of hard disks, all allowed configurations have the same potential energy; consequently, the full configurational potential-energy landscape is flat. Nevertheless, projection onto a reduced configurational coordinate can generate effective free-energy minima and barriers of purely entropic origin.  Hunter and Weeks~\cite{Weeks} showed explicitly how geometrical confinement can localize hard disks in cages and how cage breaking corresponds to passage through an entropic bottleneck in such a reduced landscape.  
{In the present athermal hydrogel system, the analogy concerns the geometry of the accessible configurational space rather than its statistical sampling. The corresponding geometrical bottlenecks do not constitute thermodynamic free-energy barriers. Instead, when mechanically induced displacements encounter such bottlenecks, particle rearrangement may require elastic deformation and therefore involve a genuine potential-energy cost. The competition between the entropic and energetic networks should thus be understood as the interplay between geometrical restrictions on possible overlap-free rearrangements and mechanical loading, rather than as a competition between entropic and energetic contributions to the free energy.}

\begin{figure*}[p]
	\centering
a)\includegraphics[width=0.28\textwidth]{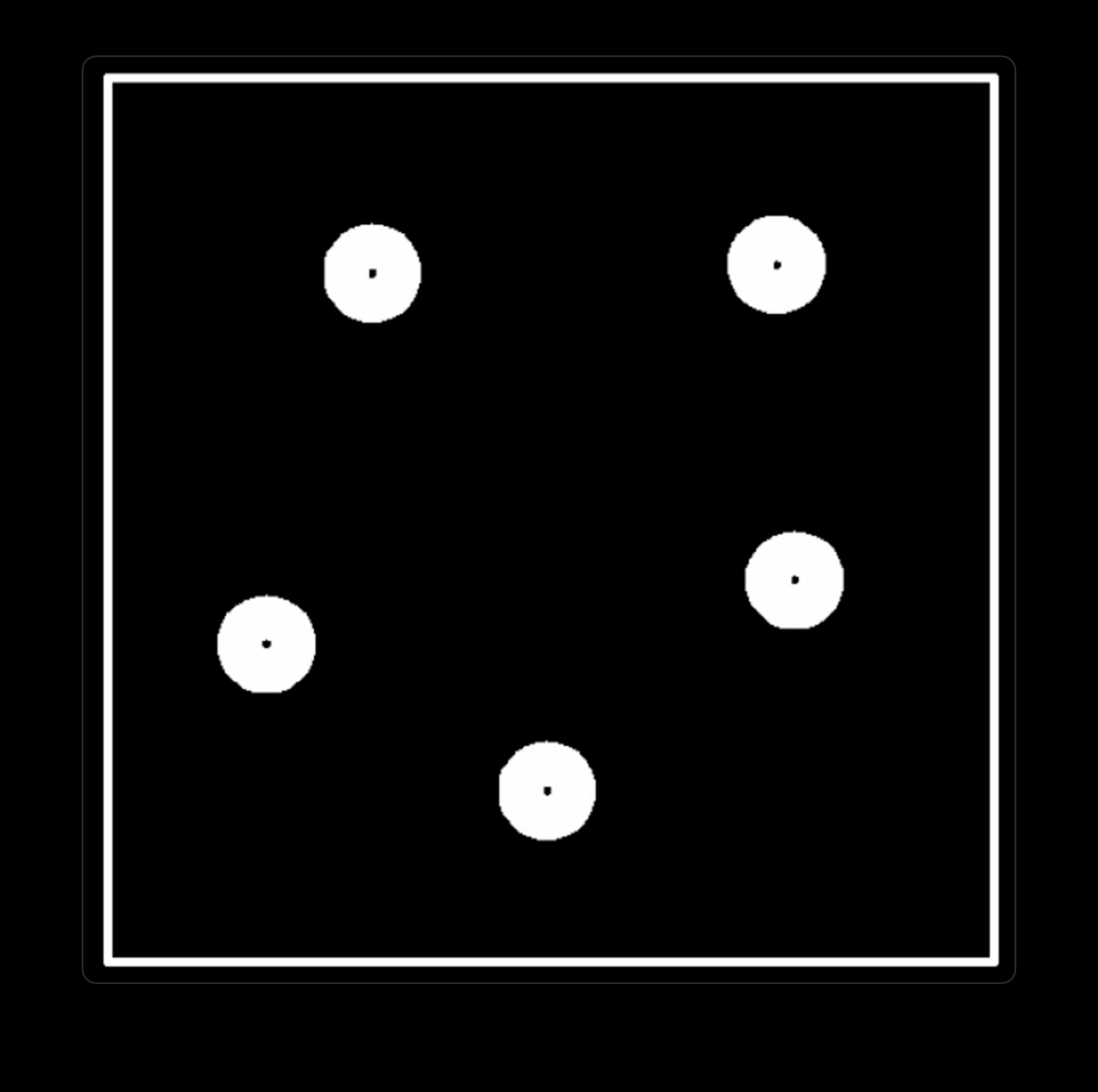}
b)\includegraphics[width=0.28\textwidth]{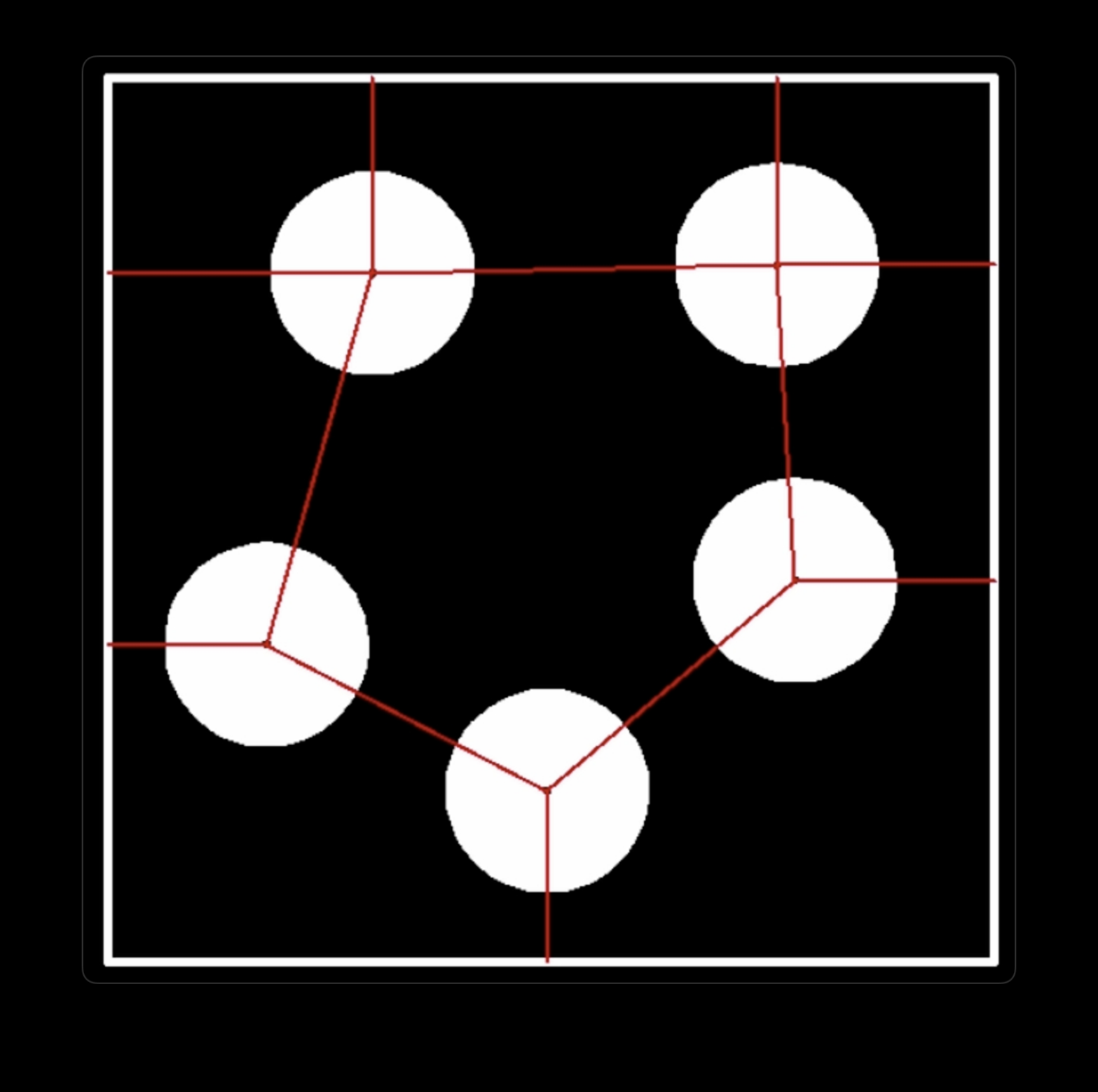}
c)\includegraphics[width=0.28\textwidth]{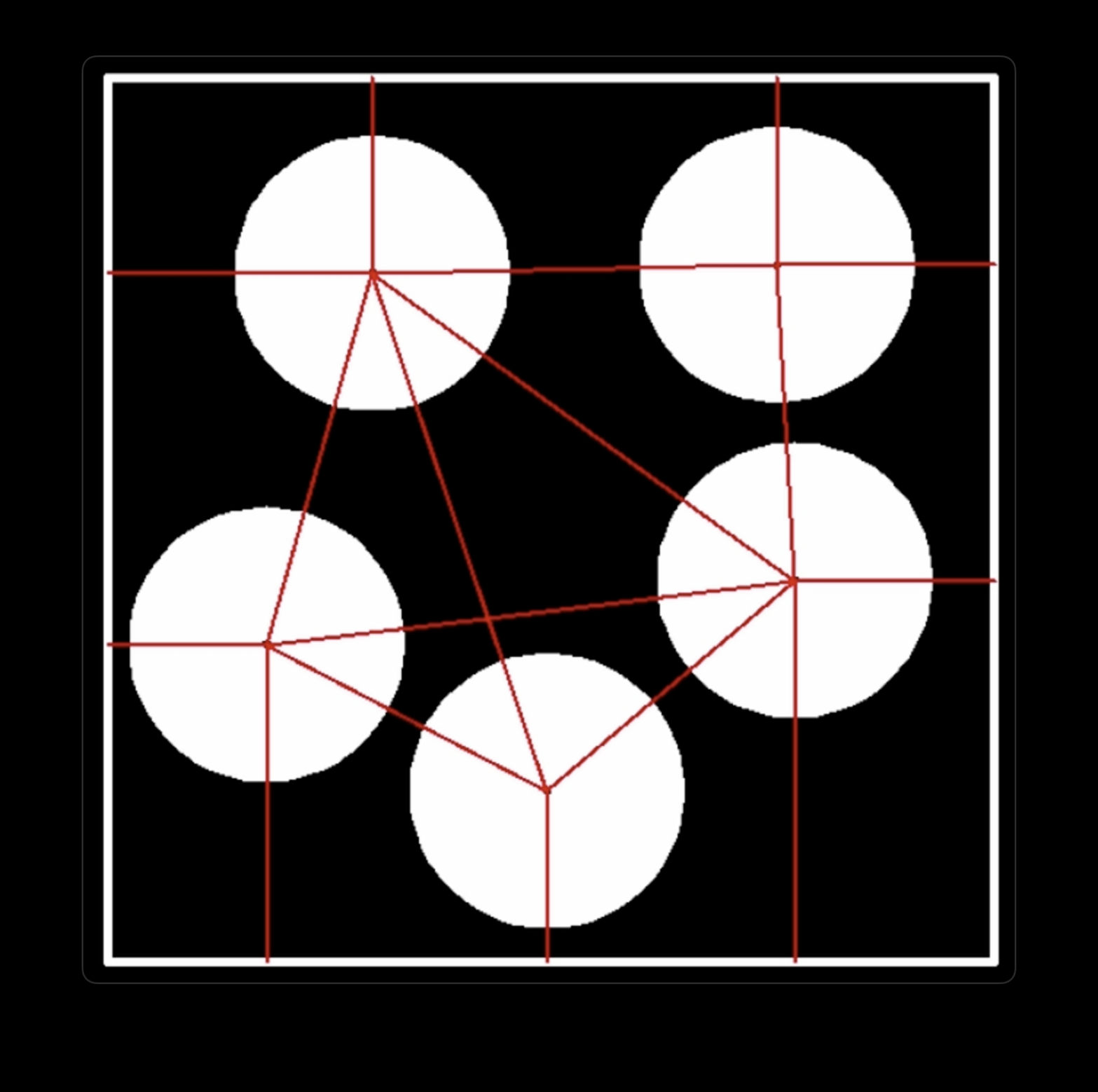}
d)\includegraphics[width=0.28\textwidth]{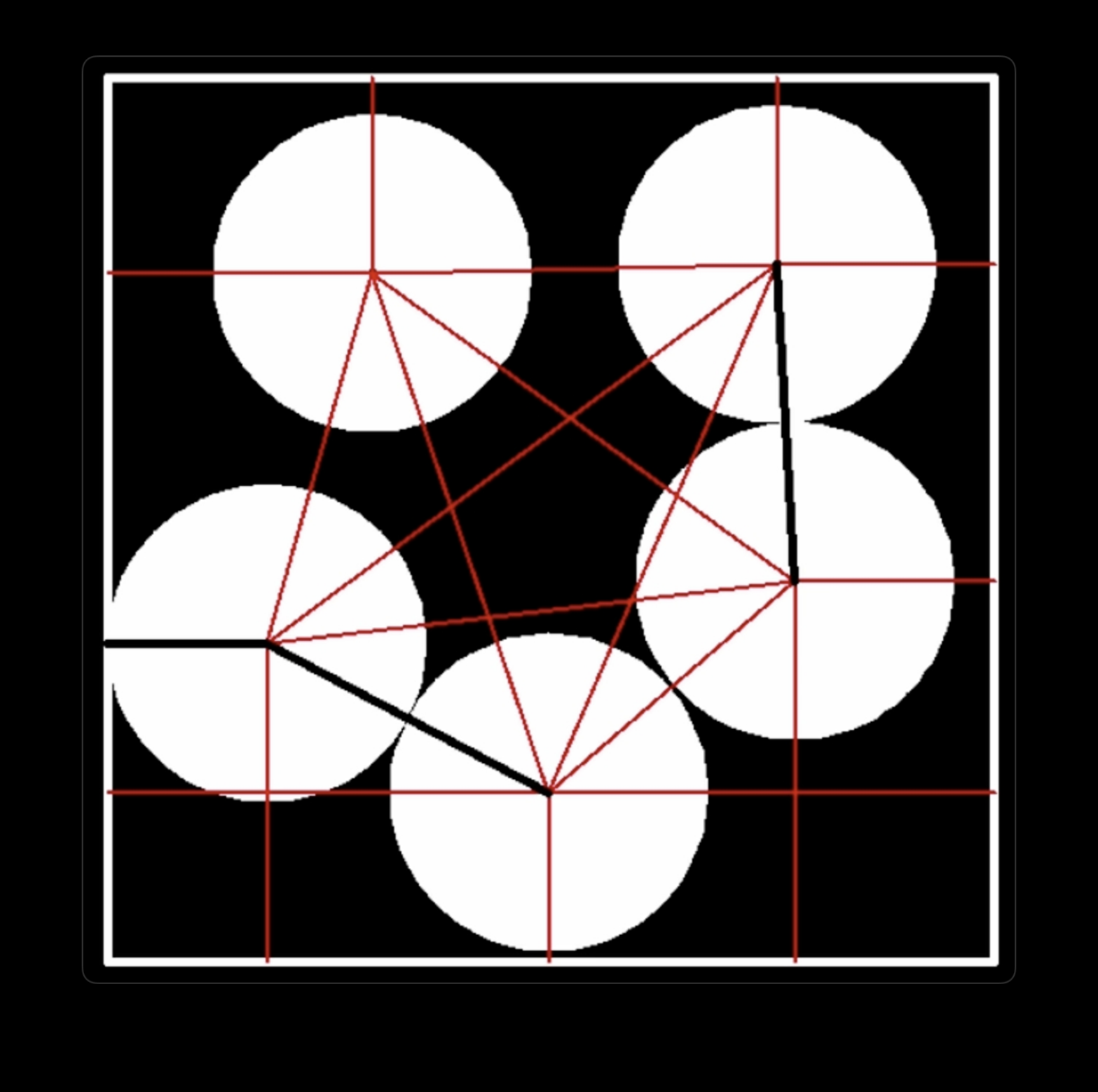}
e)\includegraphics[width=0.28\textwidth]{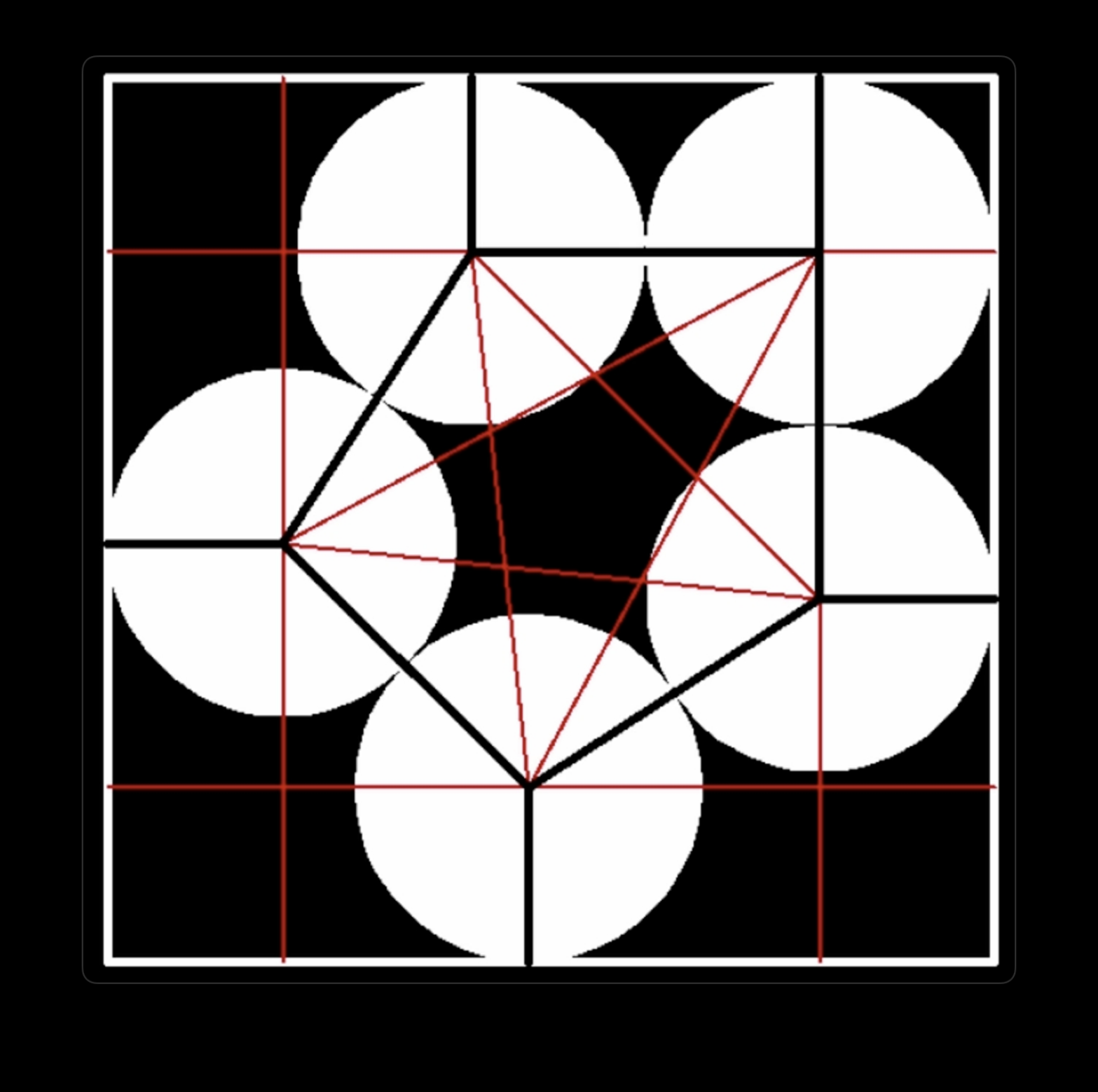}
f)\includegraphics[width=0.28\textwidth]{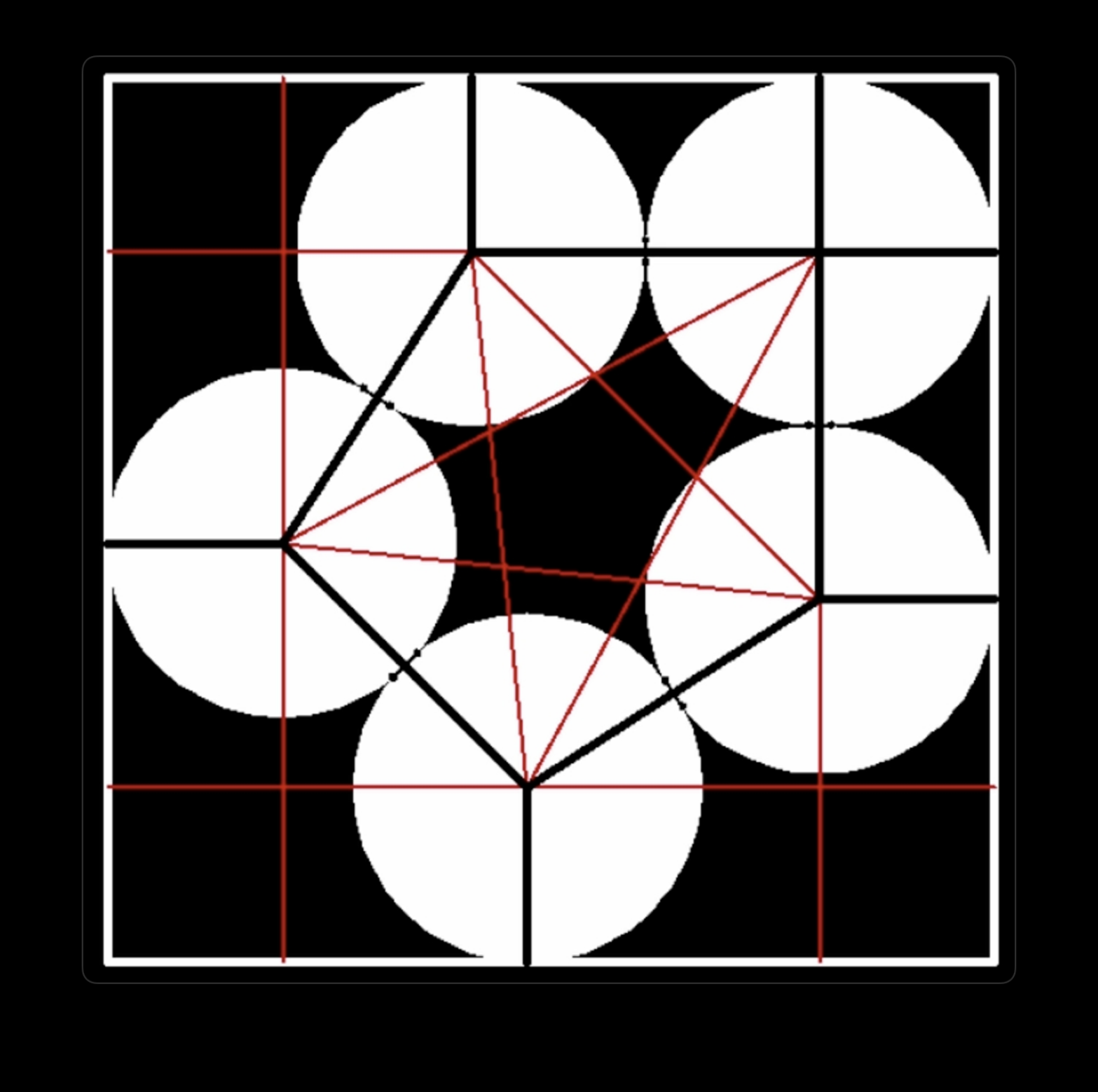}
g)\includegraphics[width=0.28\textwidth]{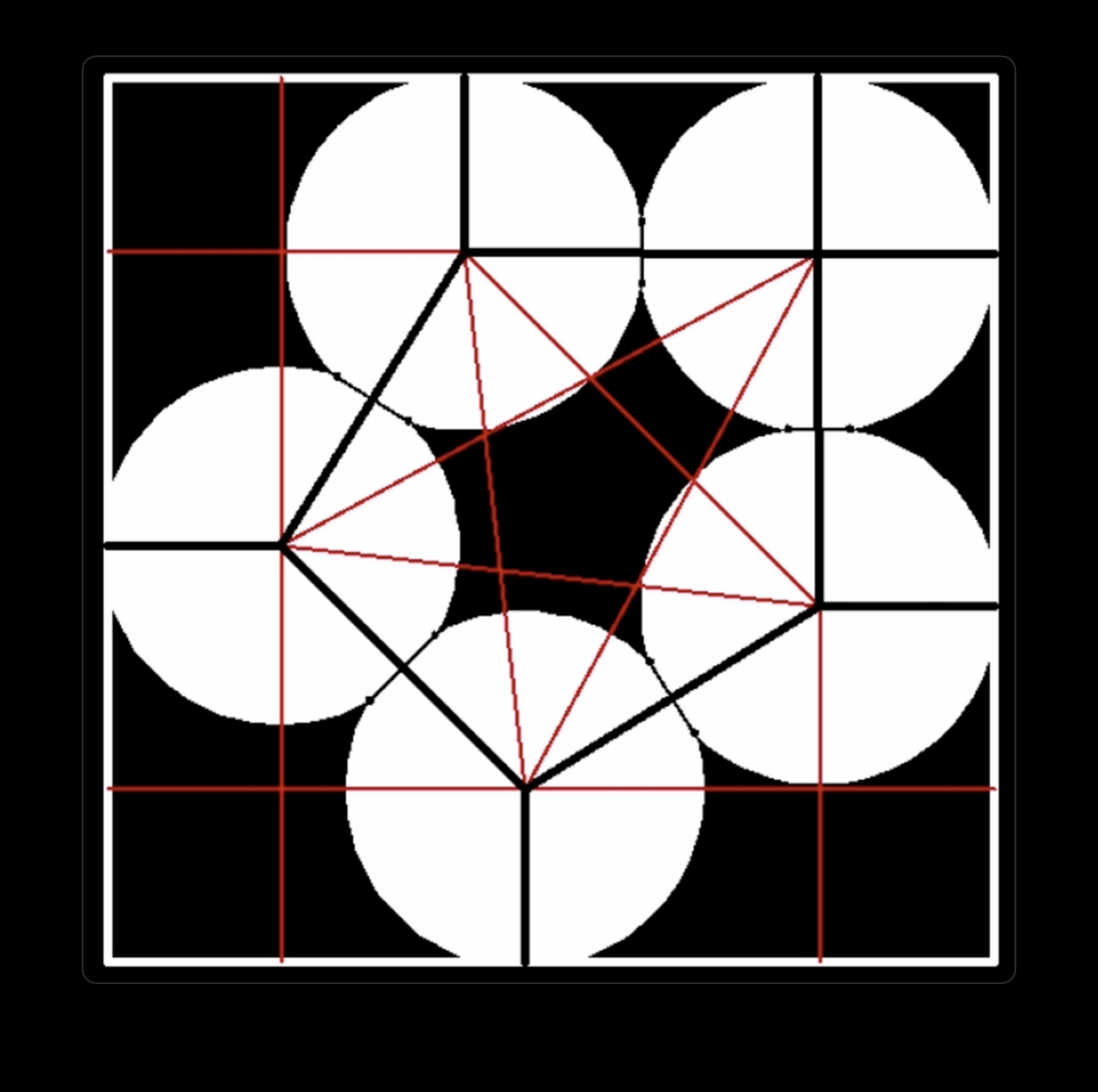}
h)\includegraphics[width=0.28\textwidth]{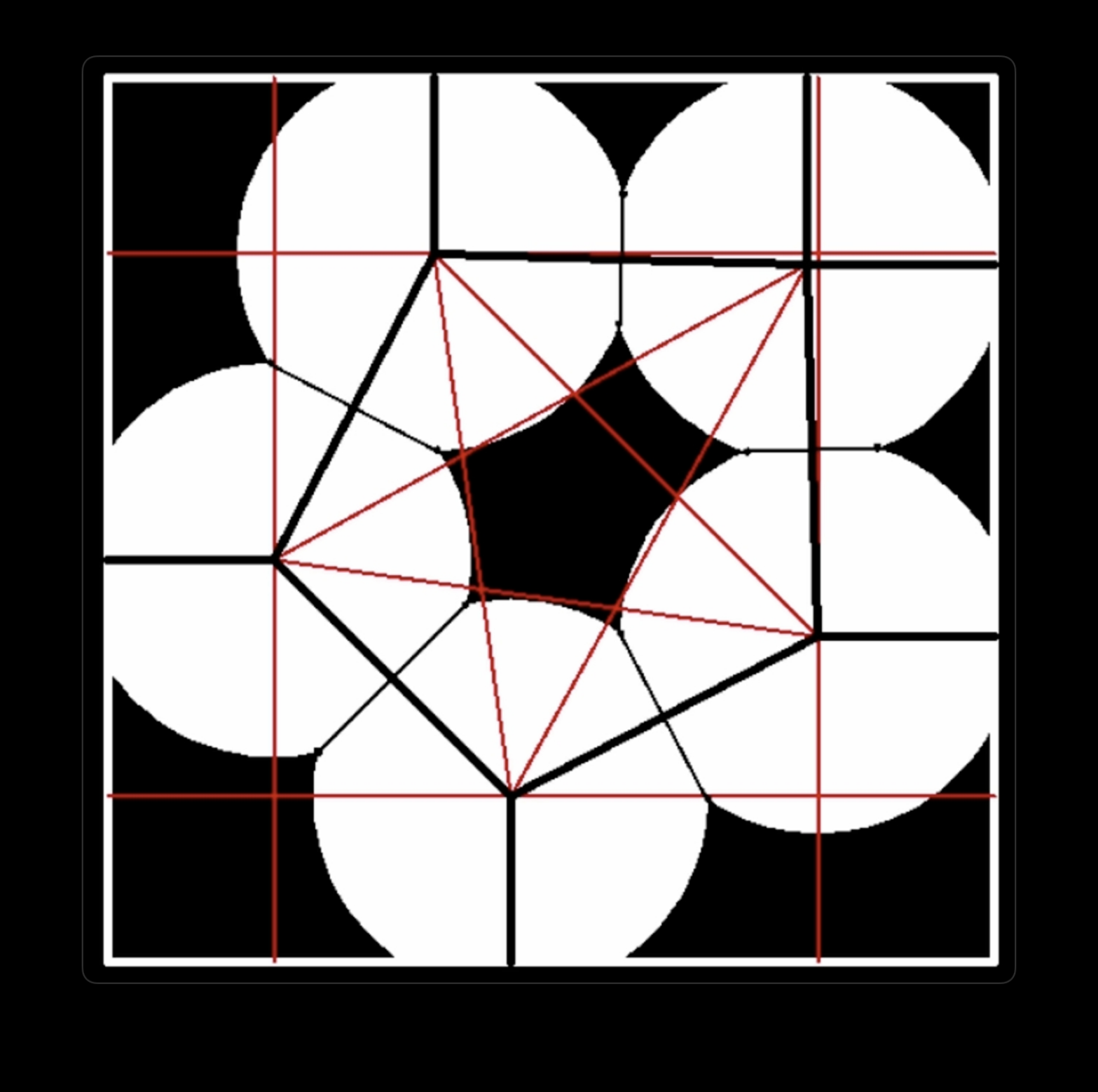}
i)\includegraphics[width=0.28\textwidth]{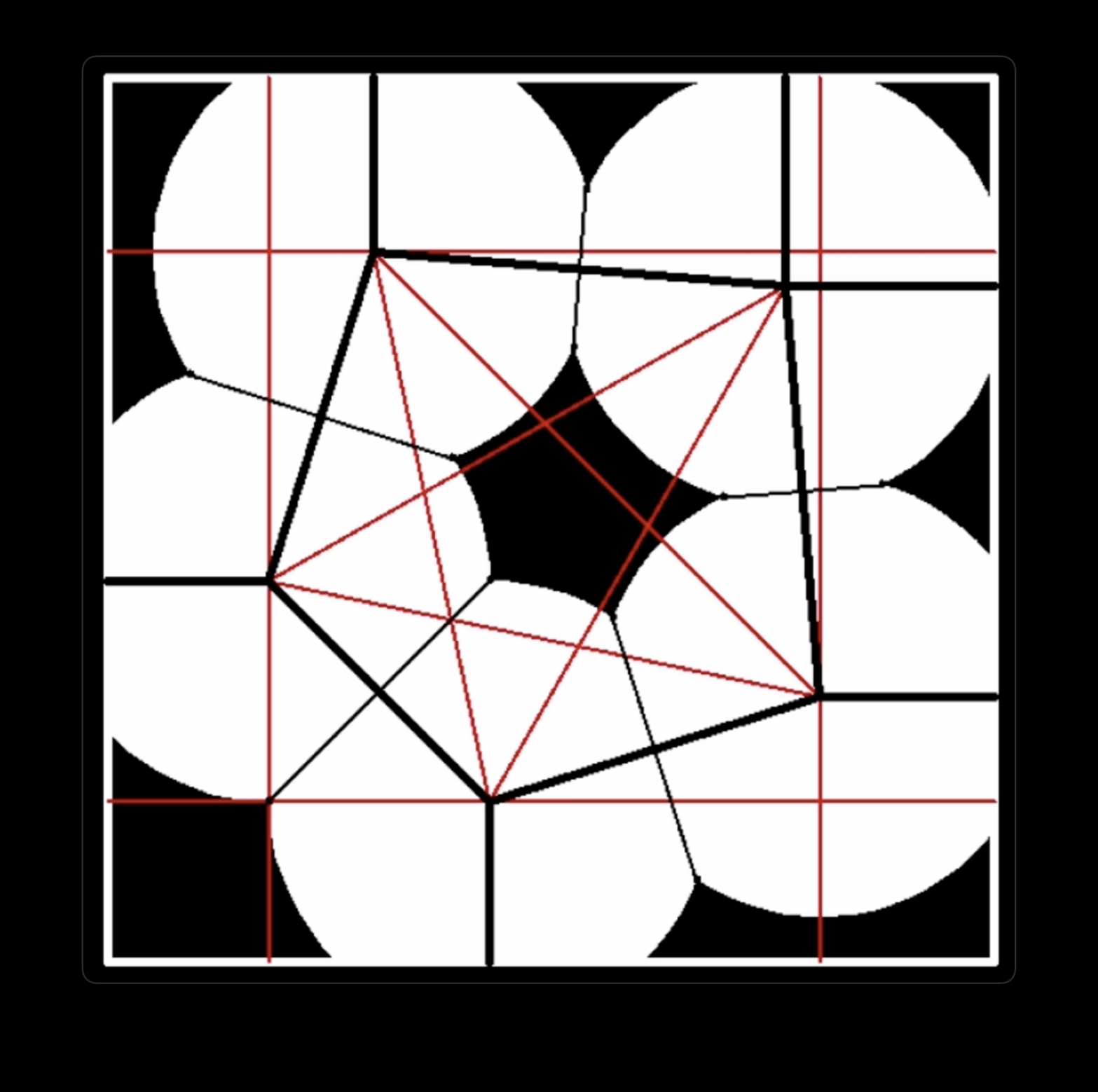}
j)\includegraphics[width=0.28\textwidth]{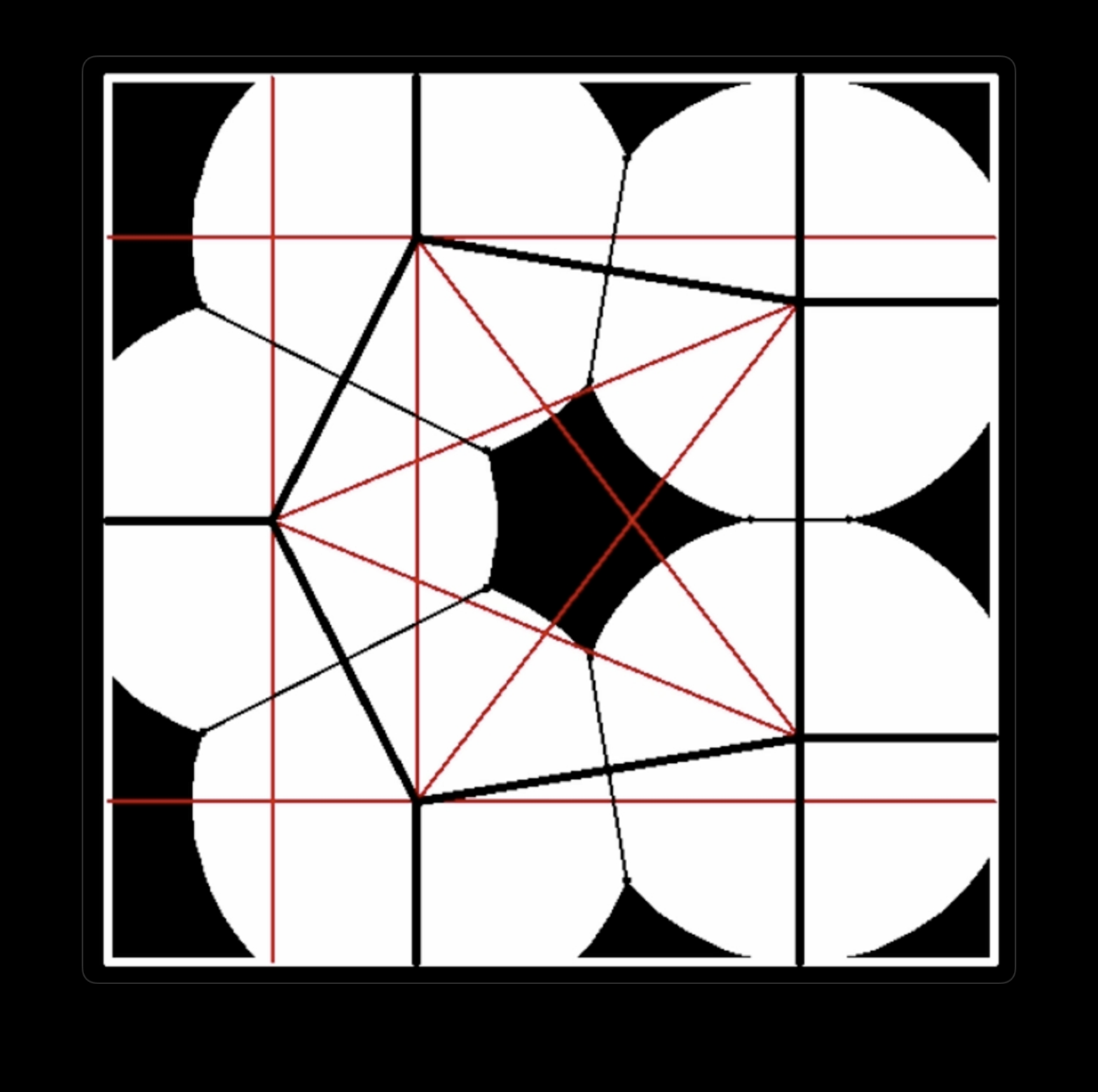}
k)\includegraphics[width=0.28\textwidth]{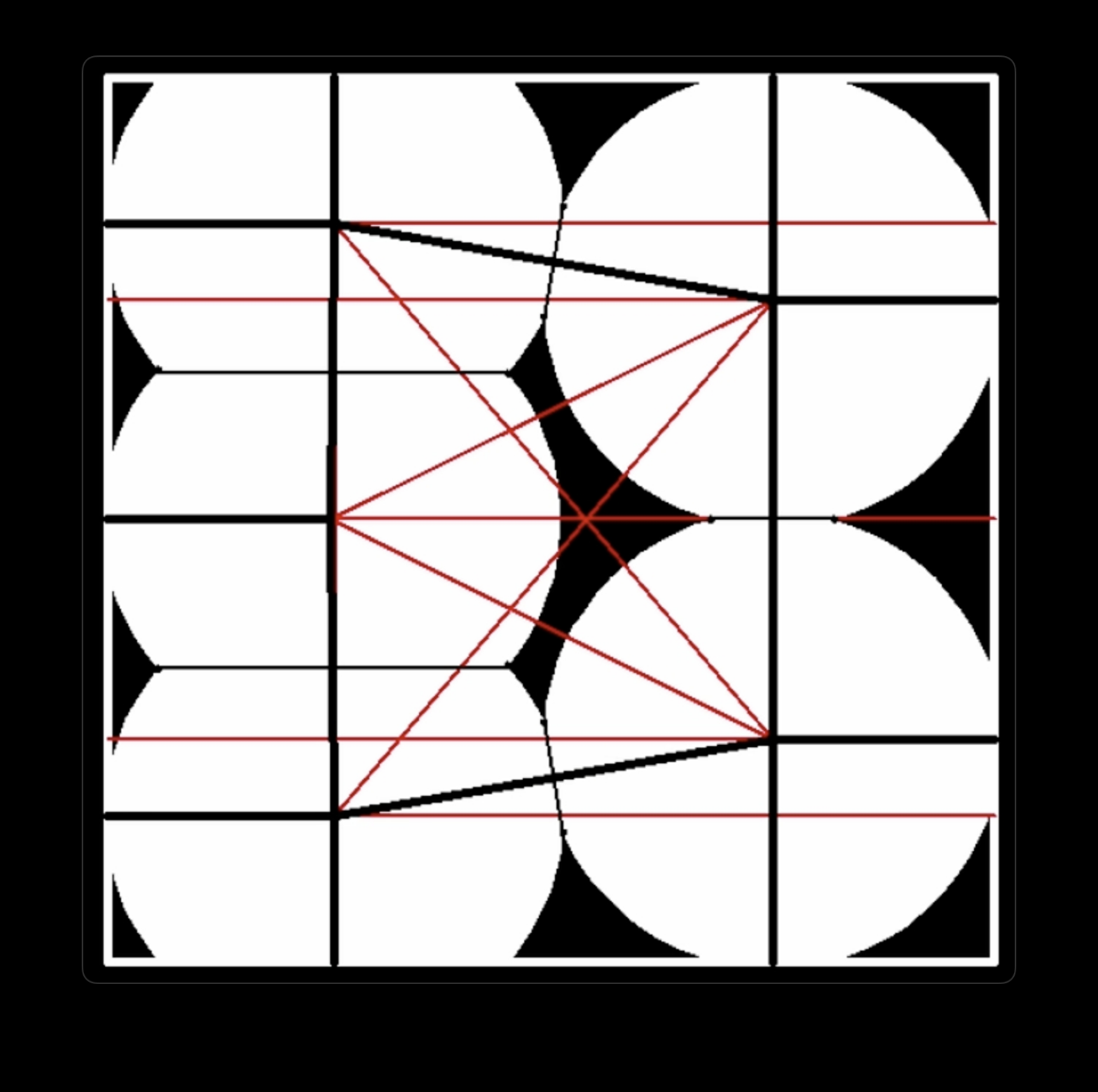}
l)\includegraphics[width=0.28\textwidth]{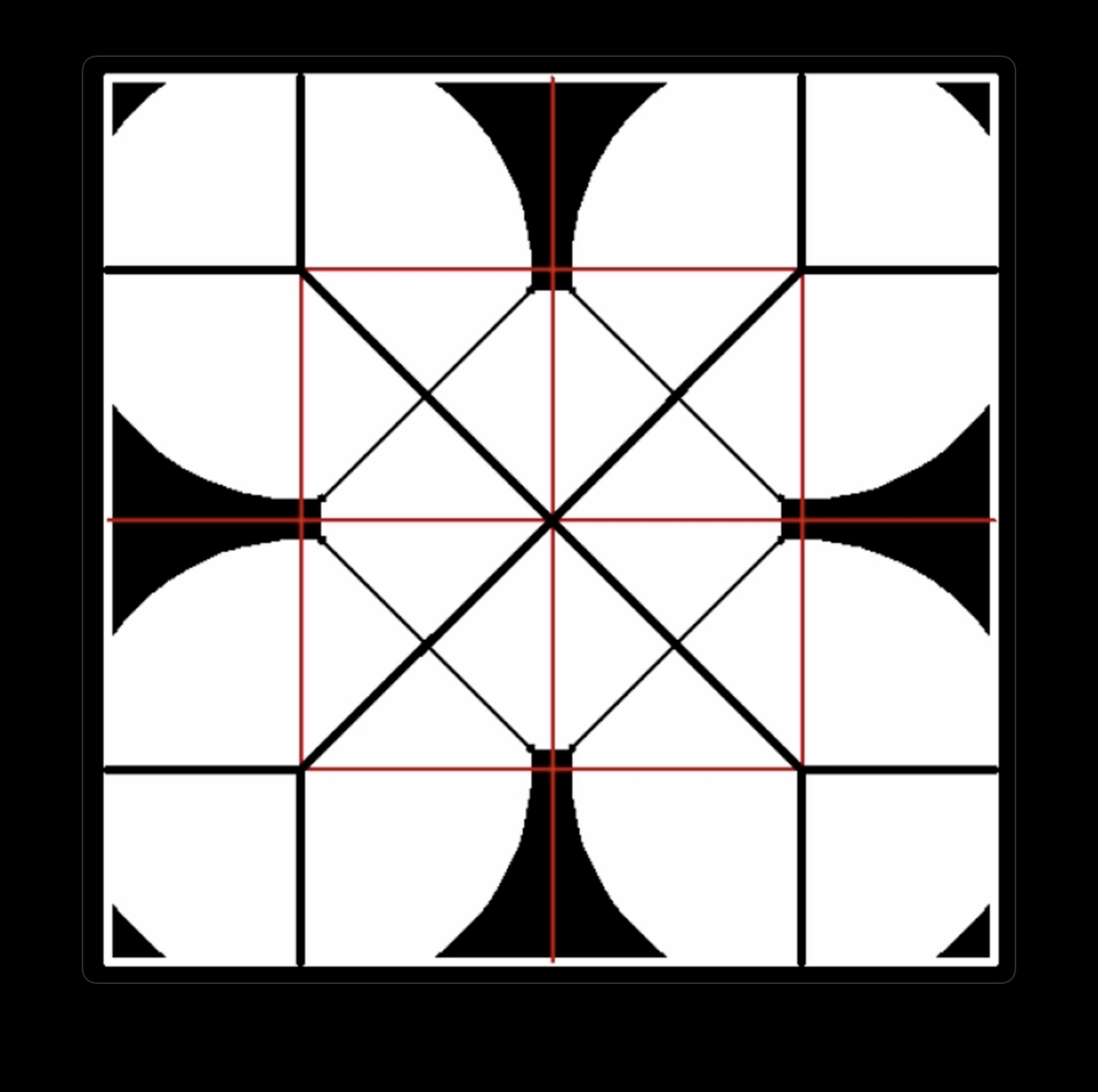}
\caption{(Colour online) Simulated growth of five elastic particles under square confinement from an initial configuration that develops into an amorphous-like arrangement. (a--c) Initial self-organization and progressive formation of the entropic network, represented by red lines connecting particles whose excluded volumes overlap. (d--f) Development of elastic particle-particle and particle-wall contacts, represented by thick black lines, within the pre-existing geometrical constraints; the system remains temporarily in an amorphous-like configuration while elastic deformation increases. (g--l) Collective structural rearrangement toward the more ordered crystalline-like configuration. The sequence illustrates the competition between the geometrical constraints of the entropic network and the mechanical loading associated with the energetic network. 
}
 \label{fig5}
\end{figure*}
\noindent

Figure~\ref{fig5} illustrates the simulated evolution starting from an initial configuration that develops into an amorphous-like arrangement. At small particle diameter [figure~\ref{fig5}(a)], the particles have sufficient free space to move without appreciable deformation. 
As their diameter increases [figures~\ref{fig5}(b,c)], overlaps between the excluded volumes (indicated by the red lines connecting the particle centers) progressively connect the particles and the walls, producing the entropic network and restricting the available configurational pathways.
The particles consequently become increasingly caged, while their positions still adjust to accommodate further growth.
At the stage shown in figure~\ref{fig5}(d), the system has reached an amorphous-like configuration closely resembling the intermediate structure observed experimentally before the structural rearrangement [figures~\ref{fig1}(b--e)].
The geometrical constraints are now sufficiently developed so that further particle growth can no longer be accommodated predominantly by translational motion. Particle-particle and particle-wall contacts therefore begin to carry elastic forces, and an energetic network develops (its existence is indicated by the thick black lines) within the already established entropic network.

Continued growth increases the elastic deformation while the system remains temporarily in the amorphous-like arrangement [figures~\ref{fig5}(d--f)]. The configuration is therefore mechanically metastable: geometrical constraints inhibit an immediate rearrangement, whereas elastic deformation continues to increase within the contact network. With further growth, a collective rearrangement becomes accessible [figures~\ref{fig5}(g--l)], and the system progressively reorganizes toward the more symmetric crystalline-like configuration. The simulated sequence thus reproduces the principal qualitative features of the experiment: an initial self-organization stage dominated by particle displacement, localization into an amorphous-like configuration, subsequent development of elastic deformation, and finally a collective rearrangement toward the crystalline-like structure. Importantly, the transition is not attributed solely to either excluded-volume constraints or elastic forces. The geometrical network restricts the accessible pathways and temporarily stabilizes the intermediate configuration, while the energetic network provides the mechanical loading that enables the subsequent rearrangement.

\begin{figure*}[p]
\centering
a)\includegraphics[width=0.28\textwidth]{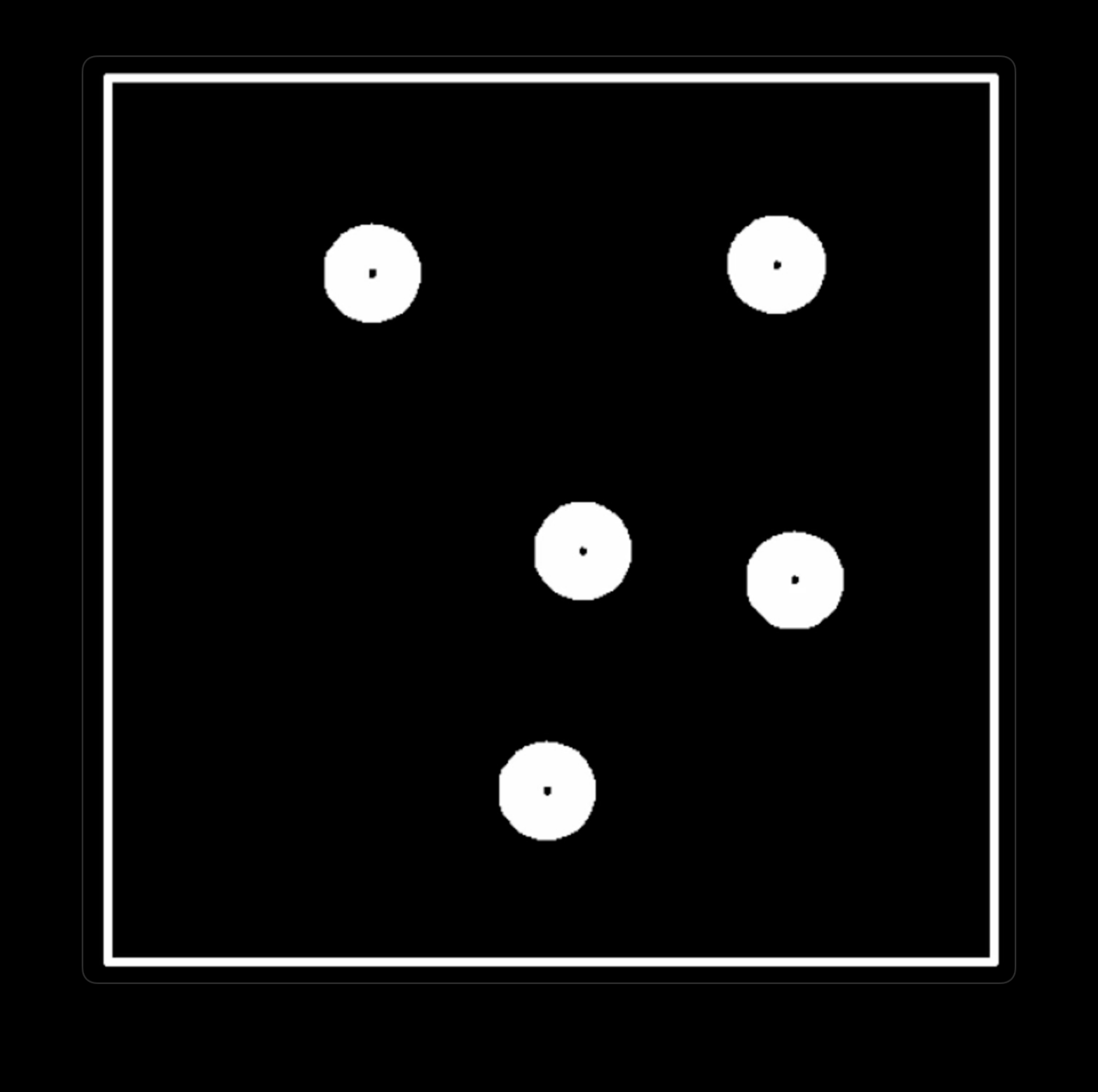}
b)\includegraphics[width=0.28\textwidth]{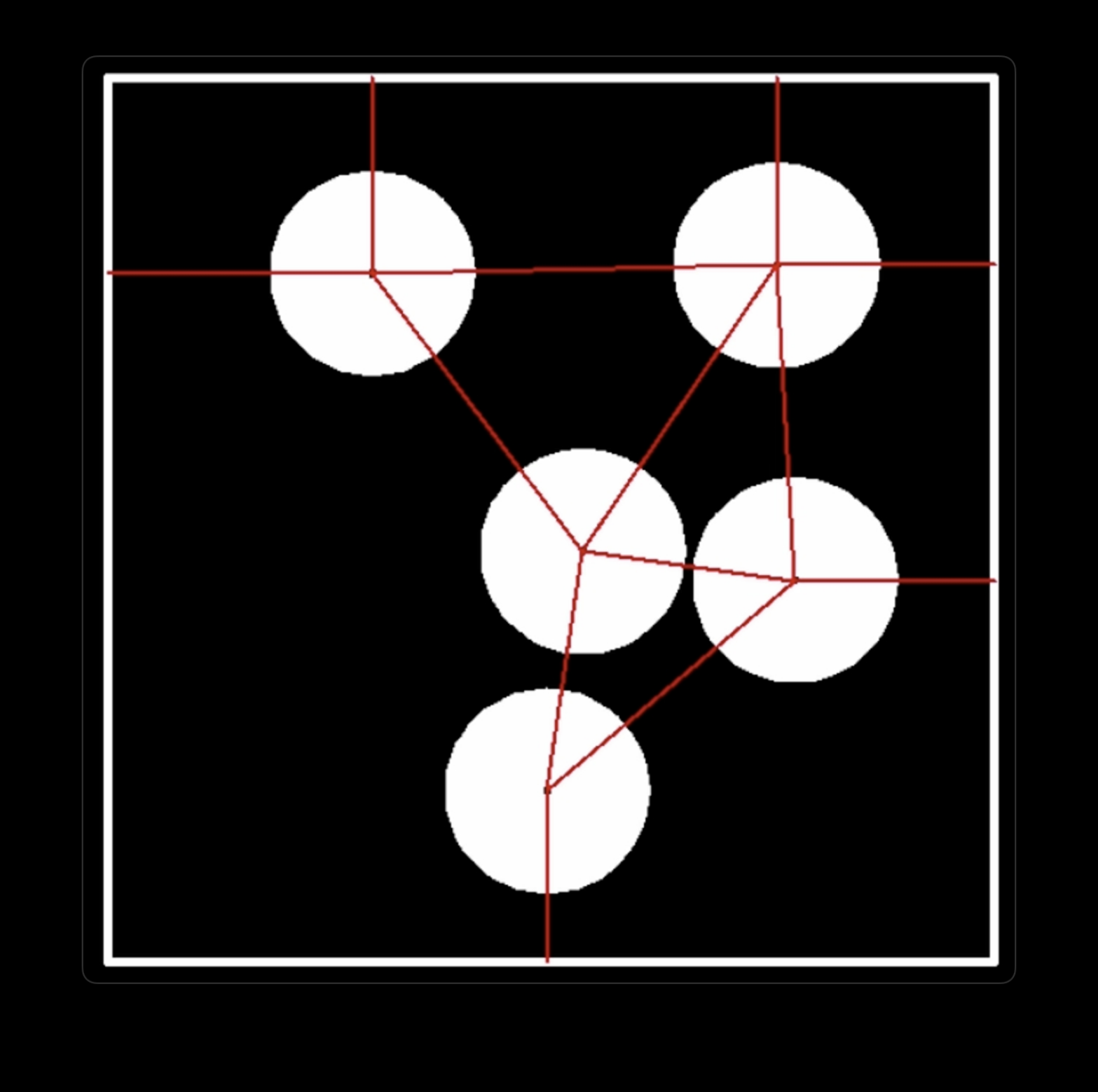}
c)\includegraphics[width=0.28\textwidth]{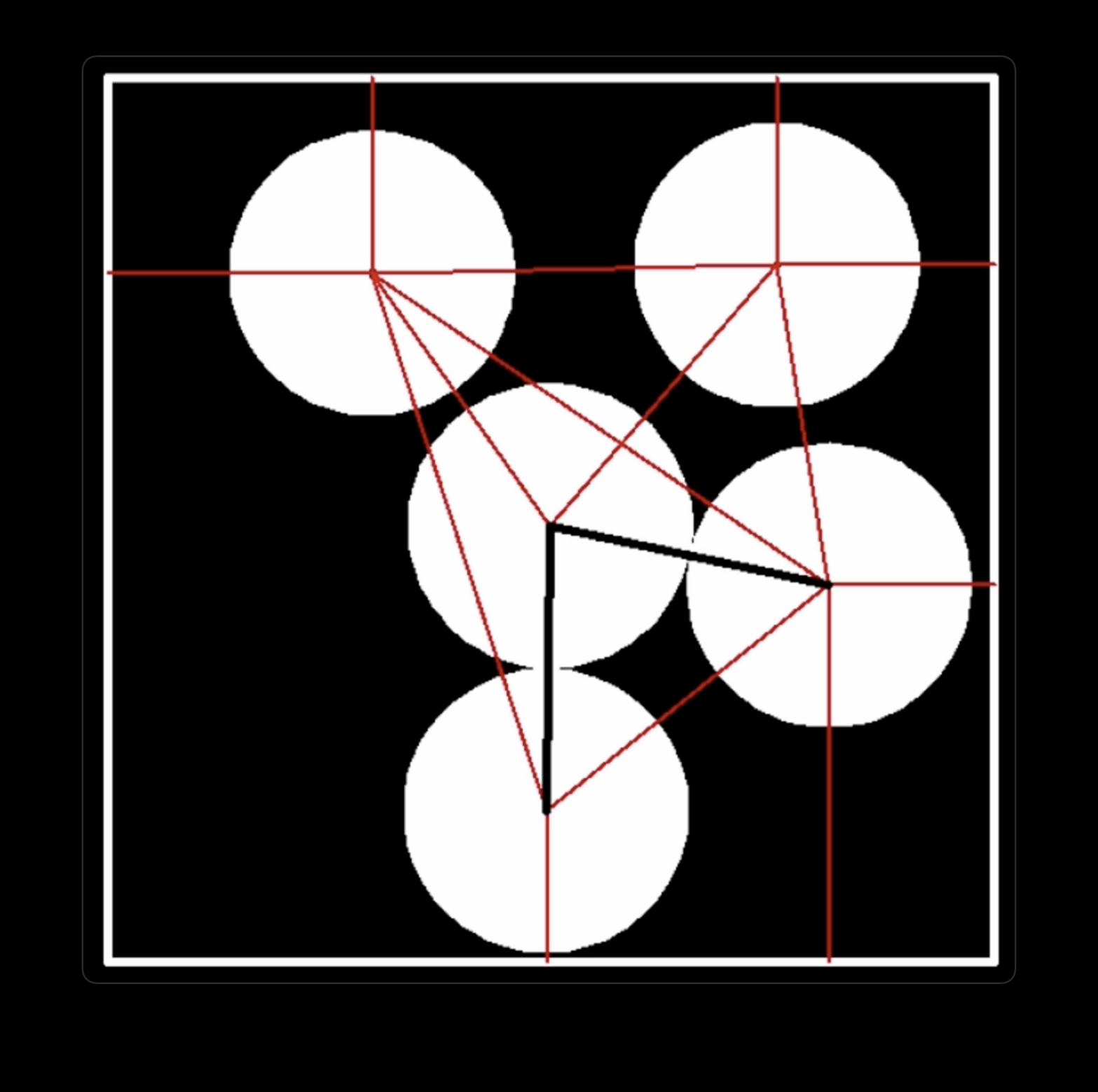}
d)\includegraphics[width=0.28\textwidth]{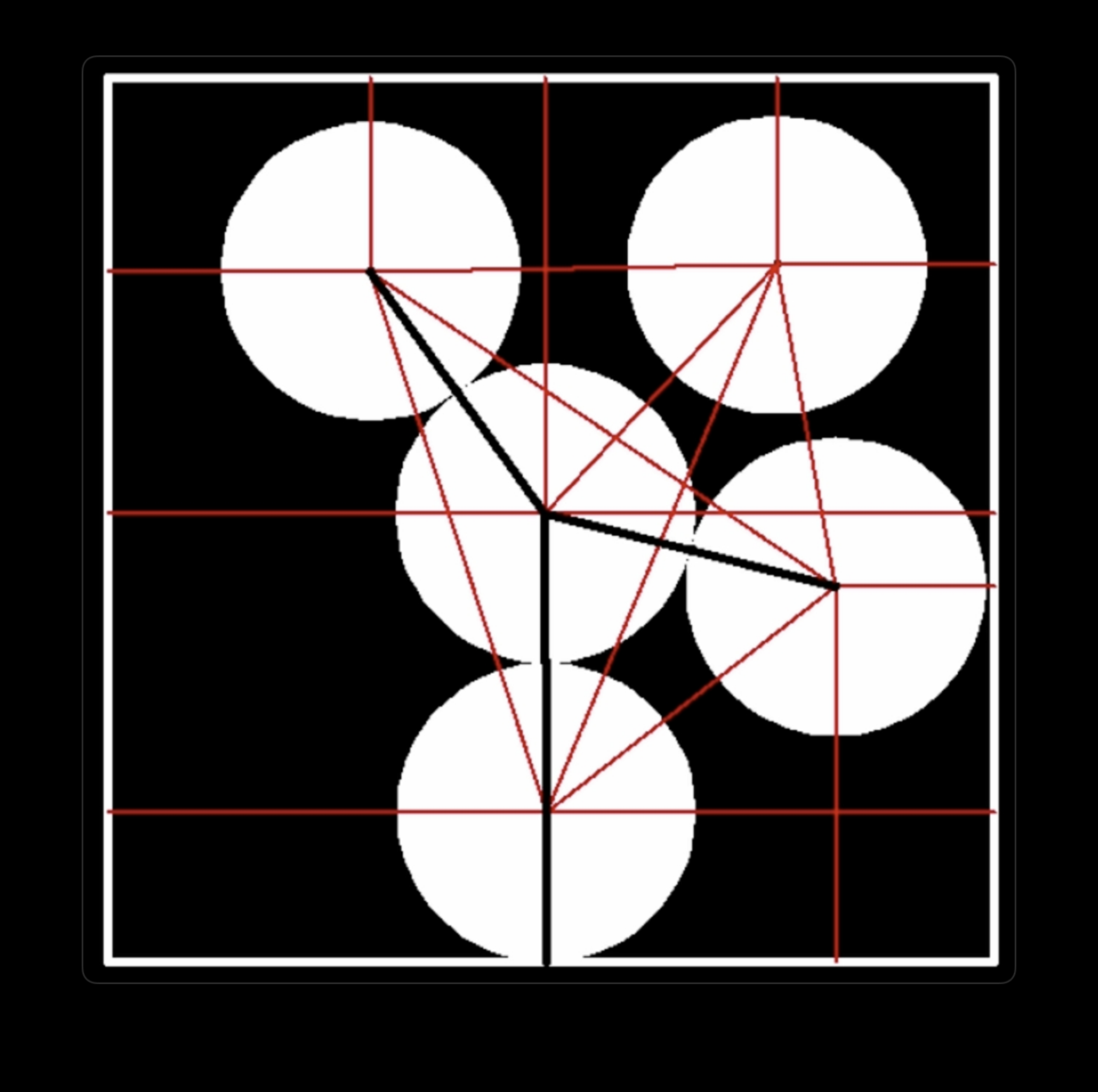}
e)\includegraphics[width=0.28\textwidth]{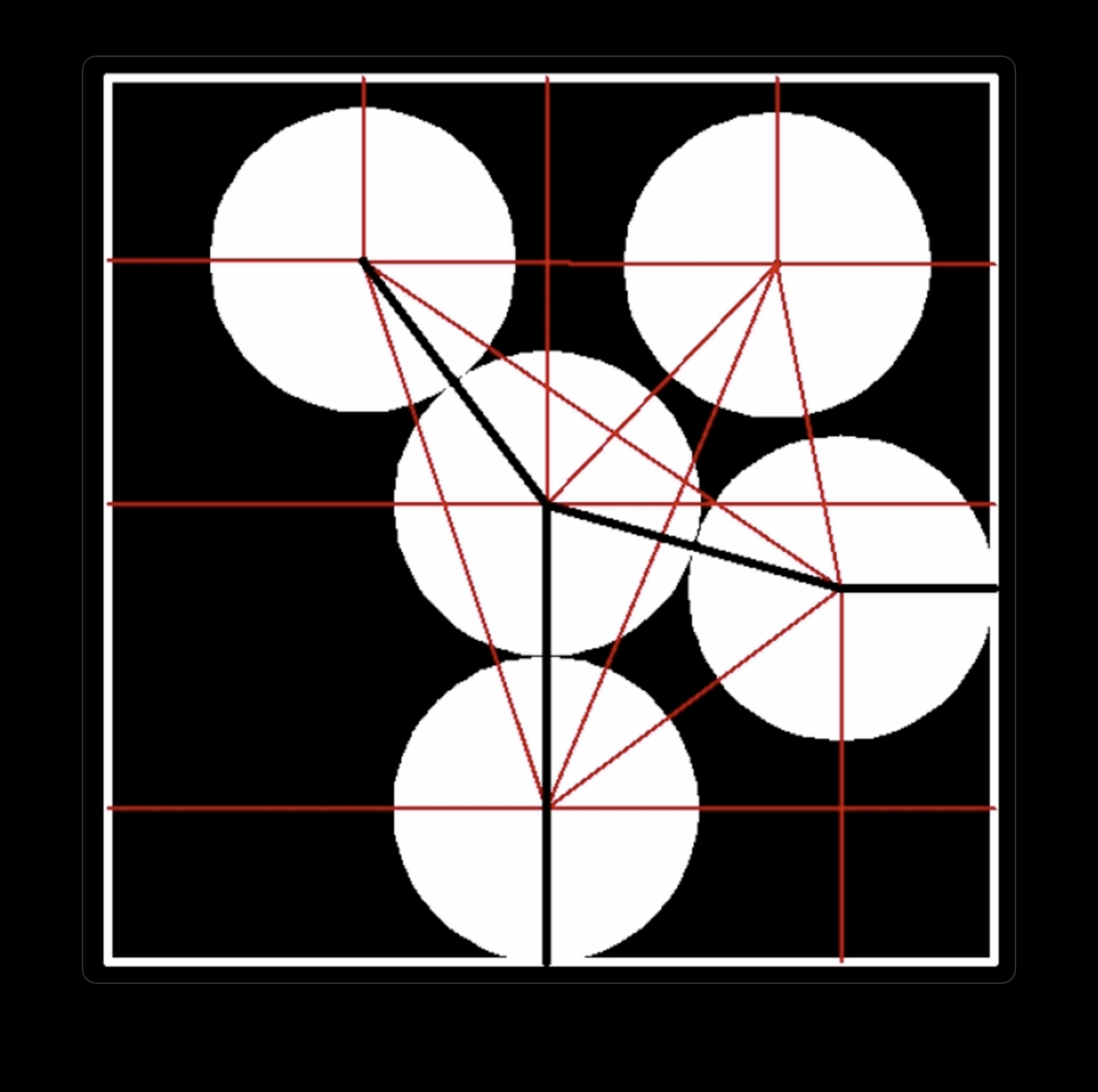}
f)\includegraphics[width=0.28\textwidth]{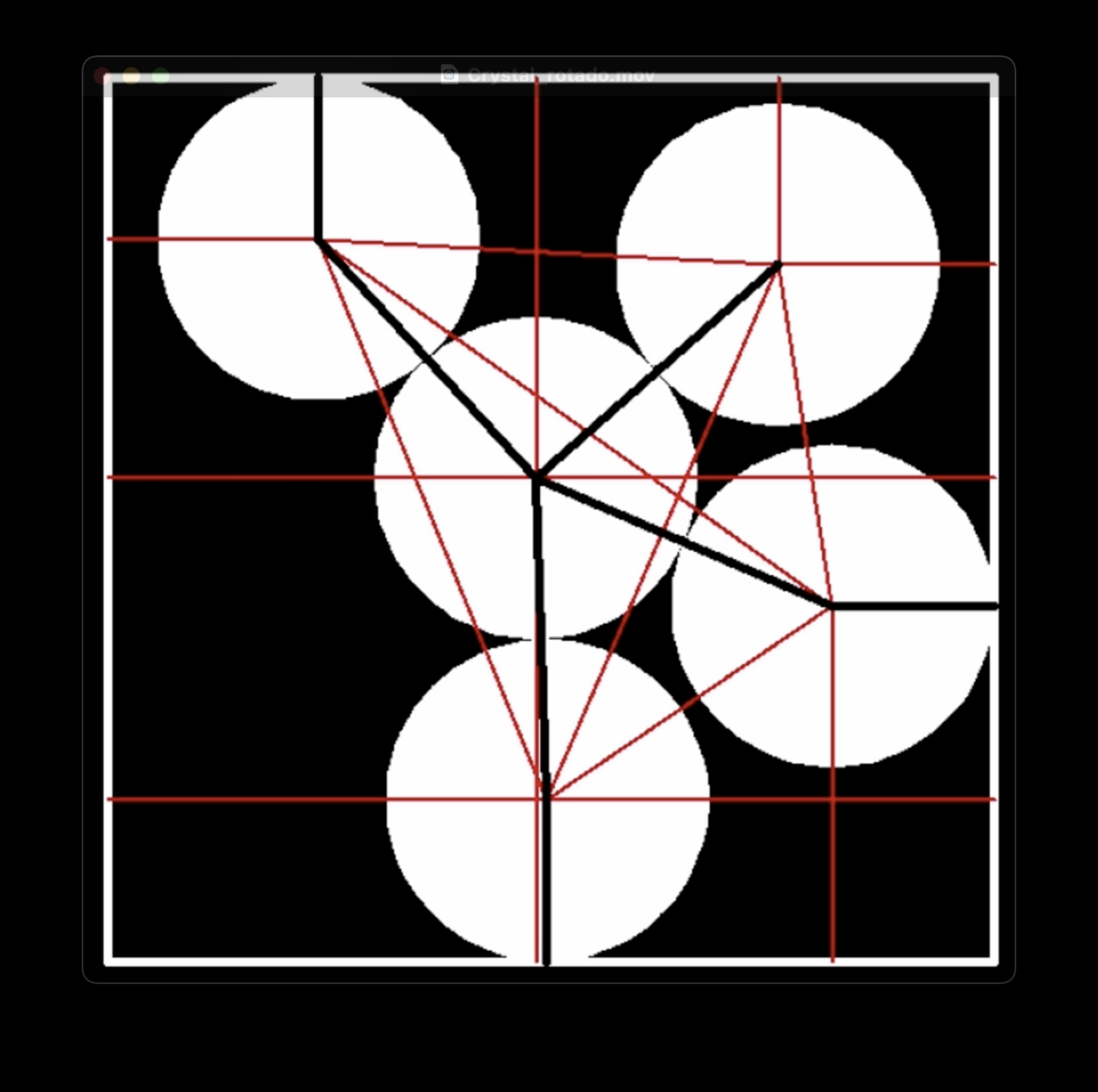}
g)\includegraphics[width=0.28\textwidth]{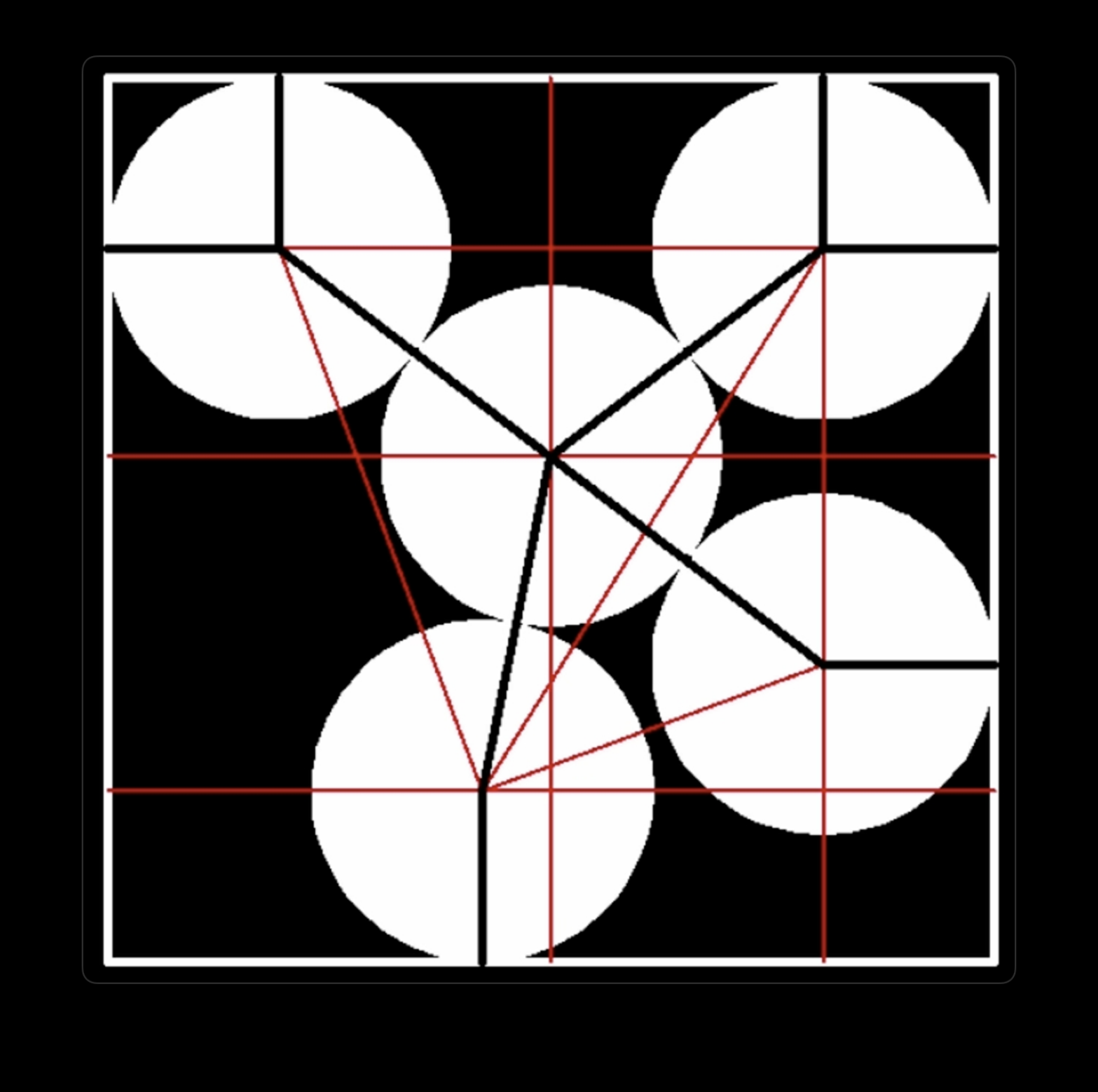}
h)\includegraphics[width=0.28\textwidth]{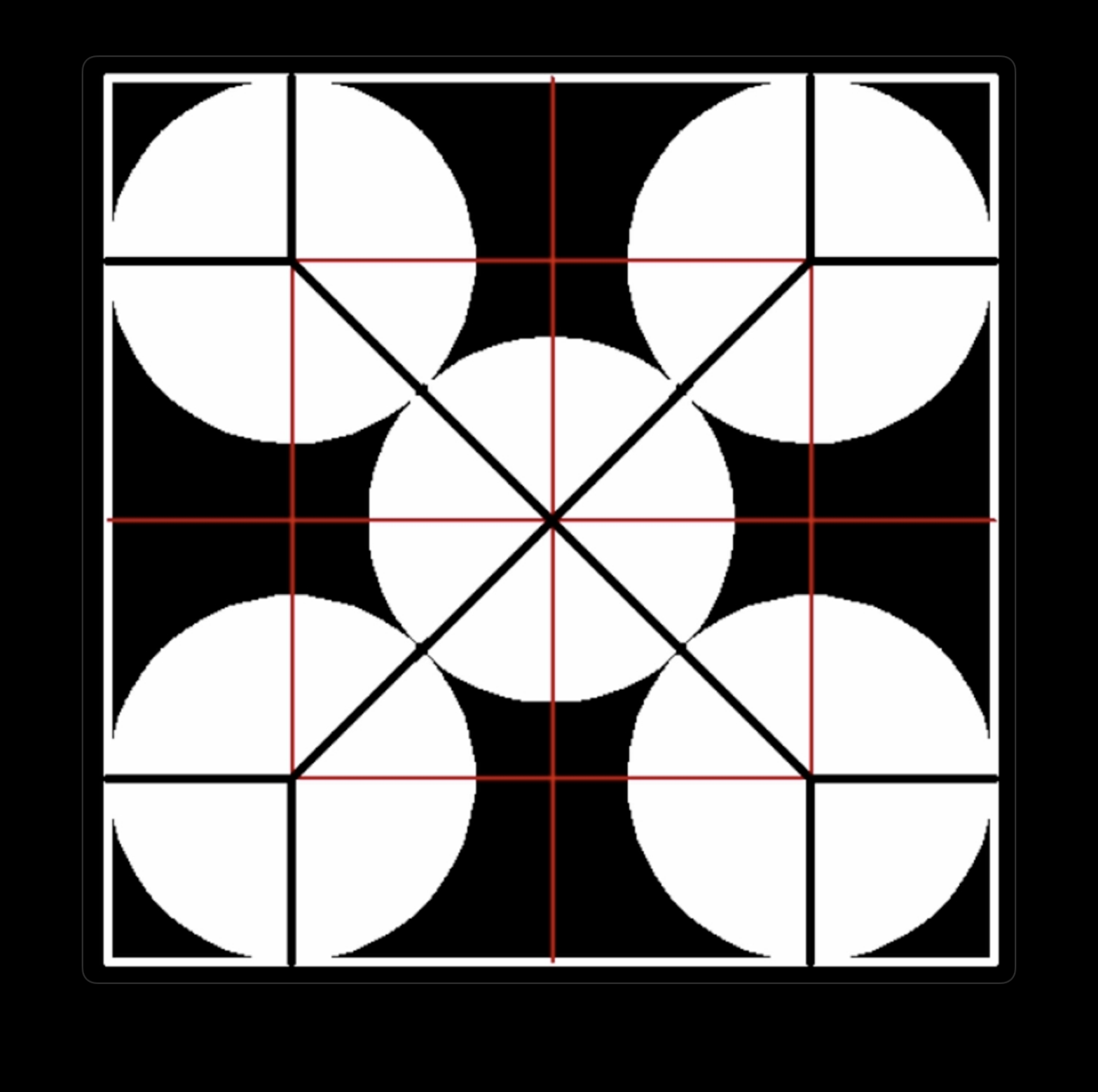}
i)\includegraphics[width=0.28\textwidth]{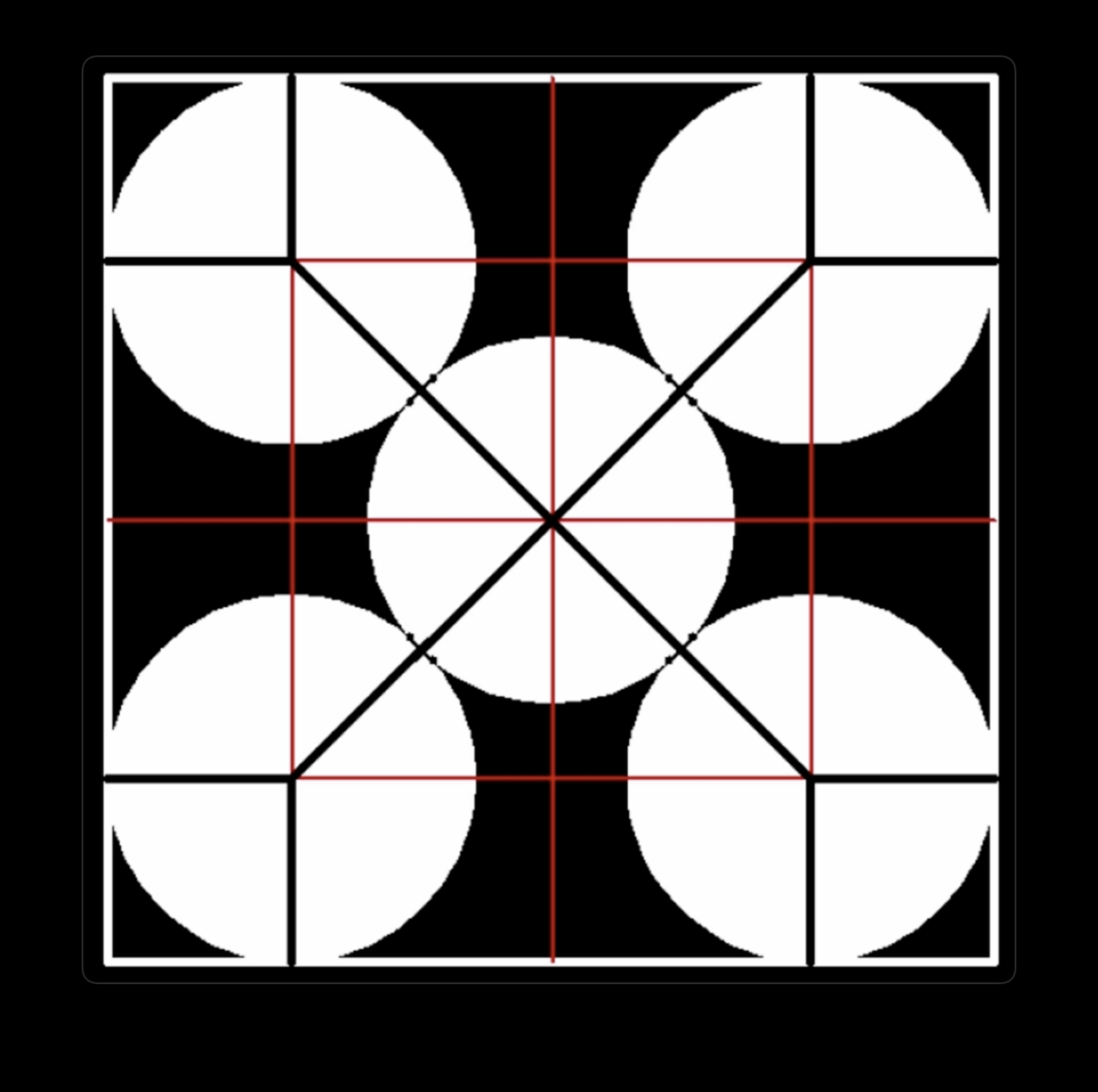}
j)\includegraphics[width=0.28\textwidth]{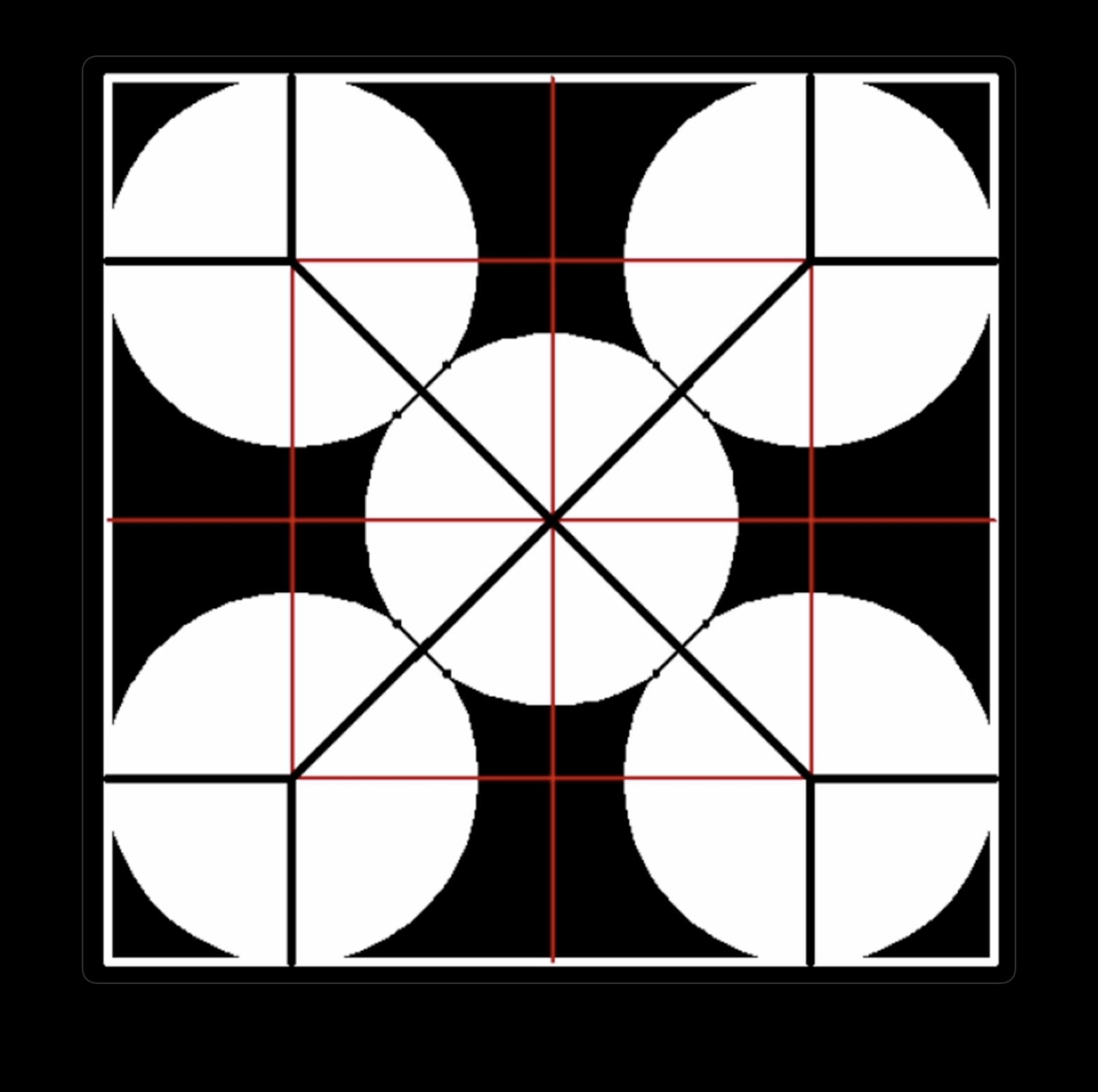}
k)\includegraphics[width=0.28\textwidth]{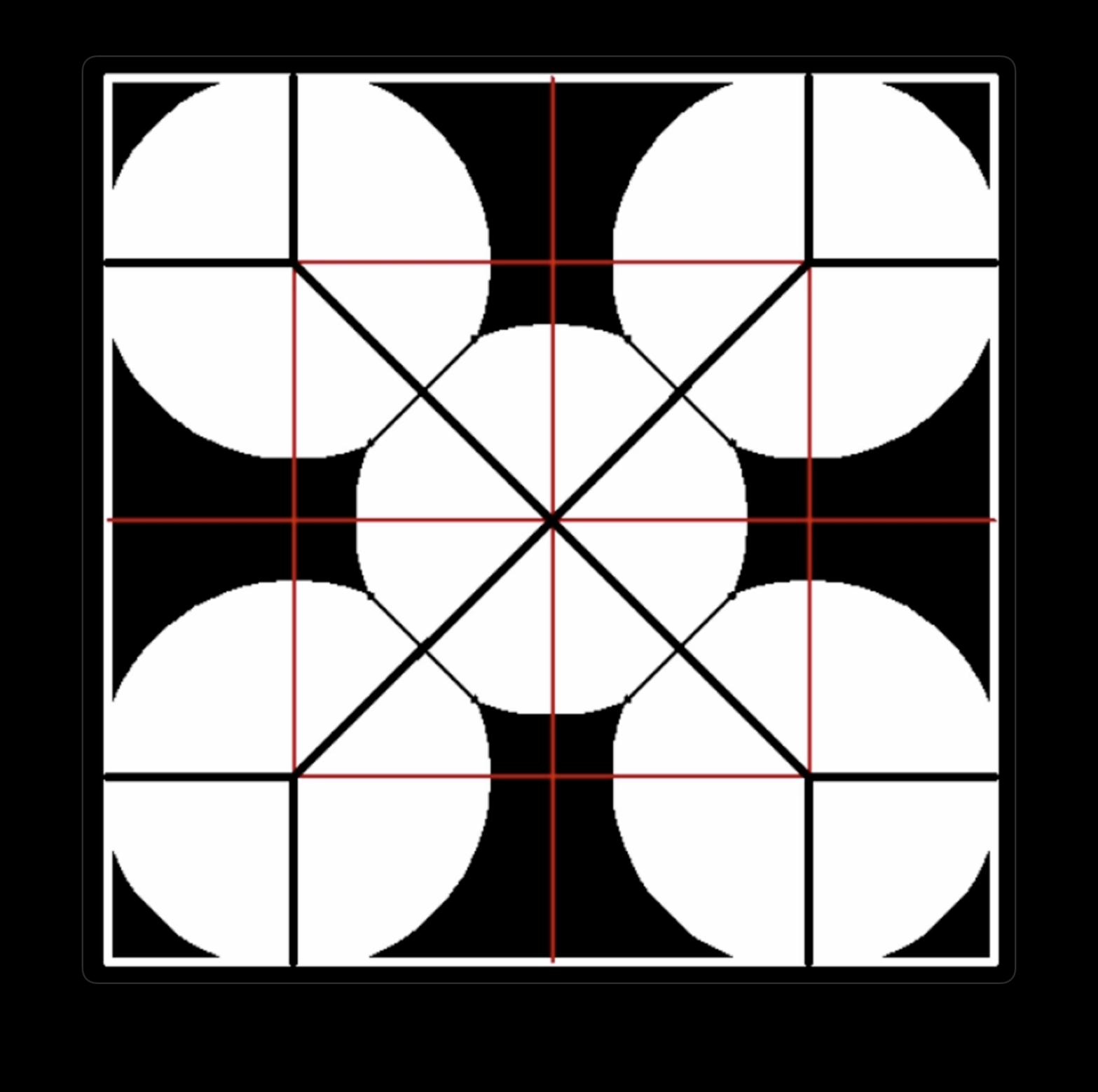}
l)\includegraphics[width=0.28\textwidth]{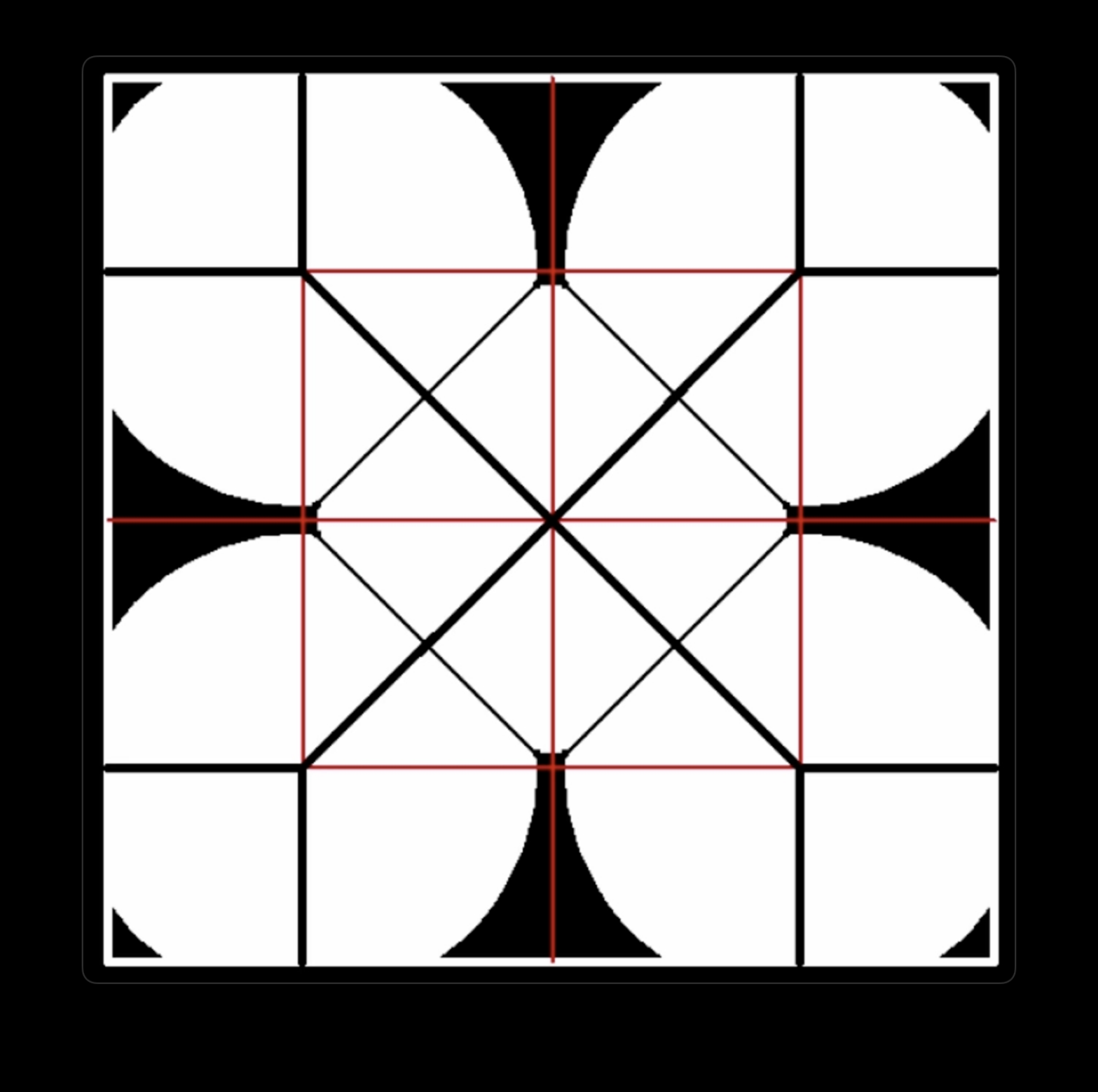}
\caption{(Colour online)  Simulated growth from an initial configuration differing from that of figure~\ref{fig5} by the displacement of one particle toward the center of the square box. (a--c) Formation of the entropic network (red lines) during the initial self-organization stage. The central particle promotes the formation of a cage topologically compatible with the crystalline-like configuration. (d--g) Development of elastic particle-particle and particle-wall contacts (black lines), forming the energetic network within the pre-existing geometrical constraints and stabilizing the crystalline-like arrangement. (h--l) Adaptive regime in which further growth is accommodated predominantly by particle deformation while the crystalline-like topology is preserved. The comparison with figure~\ref{fig5} illustrates the dependence of the structural pathway on the initial configuration and on the topology established during formation of the entropic network. Supplementary video: \url{https://youtu.be/nYQ5lWhPe3o}. }
\label{fig6}
\end{figure*}

The importance of the initial configuration can be examined more directly by comparing the sequence in figure~\ref{fig5} with that shown in figure~\ref{fig6}. The initial particle coordinates used in the two simulations are identical except for one particle, which in figure~\ref{fig6} is displaced toward the central region of the box. Although this represents only a relatively small modification of the starting configuration, it changes the topology of the excluded-volume network that develops during the subsequent growth.

At the beginning of the process [figures~\ref{fig6}(a--c)], particle growth is again accommodated mainly by translational rearrangements, with little accumulation of elastic energy. The important difference from figure~\ref{fig5} is that the particle located near the center participates in the early formation of a cage whose geometry is compatible with the crystalline-like arrangement. Consequently, the entropic network generated during this initial stage already 
constrains the system toward the region of the configurational landscape associated with the crystalline-like arrangement.
As growth proceeds [figures~\ref{fig6}(d--g)], particle-particle and particle-wall contacts develop within this pre-existing geometrical network. The corresponding energetic network progressively connects the particles with the confining walls and stabilizes the crystalline-like configuration. Elastic contacts initially produce particle displacements rather than substantial deformation, allowing the structure to adjust while remaining within the configurational region selected during the earlier stage of growth.
At still larger particle sizes [figures~\ref{fig6}(h--l)], the available configurational freedom becomes strongly restricted and further growth is accommodated predominantly through elastic deformation. The crystalline-like topology established during the initial self-organization stage is nevertheless preserved. The particles adapt their shapes to the available space while the system-spanning contact network supports the imposed mechanical load. Thus, in contrast to the sequence shown in figure~\ref{fig5}, no large-scale amorphous-like-to-crystalline-like rearrangement is required: the early geometrical organization has already directed the system toward the crystalline-like basin.

Therefore, the comparison between figures~\ref{fig5} and \ref{fig6} 
demonstrates the sensitivity of the structural
evolution to the pathway by which the entropic
network is formed. The initial coordinates do not simply determine the instantaneous particle arrangement; they influence the order in which excluded-volume constraints appear and, consequently, the topology of the cages formed during growth. Once the energetic network develops inside this geometrical framework, it tends initially to reinforce the structural pathway already selected. In this sense, the system retains a geometrical memory of formation encoded in the topology of the entropic network. 
{This memory reflects the history-dependent geometrical organization established during growth, which conditions the subsequent mechanical response. It does not imply statistical sampling of the available configurations or an entropy-driven selection of structural pathways.}
This path dependence is qualitatively consistent with the energy-landscape interpretation discussed in section~\ref{sec-3}. In the dynamical hysteron model of Lindeman et al.~\cite{Varda}, the state reached by a mechanically driven system can depend on the trajectory through an evolving landscape rather than solely on the final energetic minimum. The physical mechanisms are different -- the present simulations are quasi-static and do not address competition between driving and relaxation times -- but the analogy is useful: in both cases, the pathway followed while the constraints evolve influences which exactly  metastable configuration is selected.

\begin{figure*}[!ht]
	\centering
	a)\includegraphics[width=0.28\textwidth]{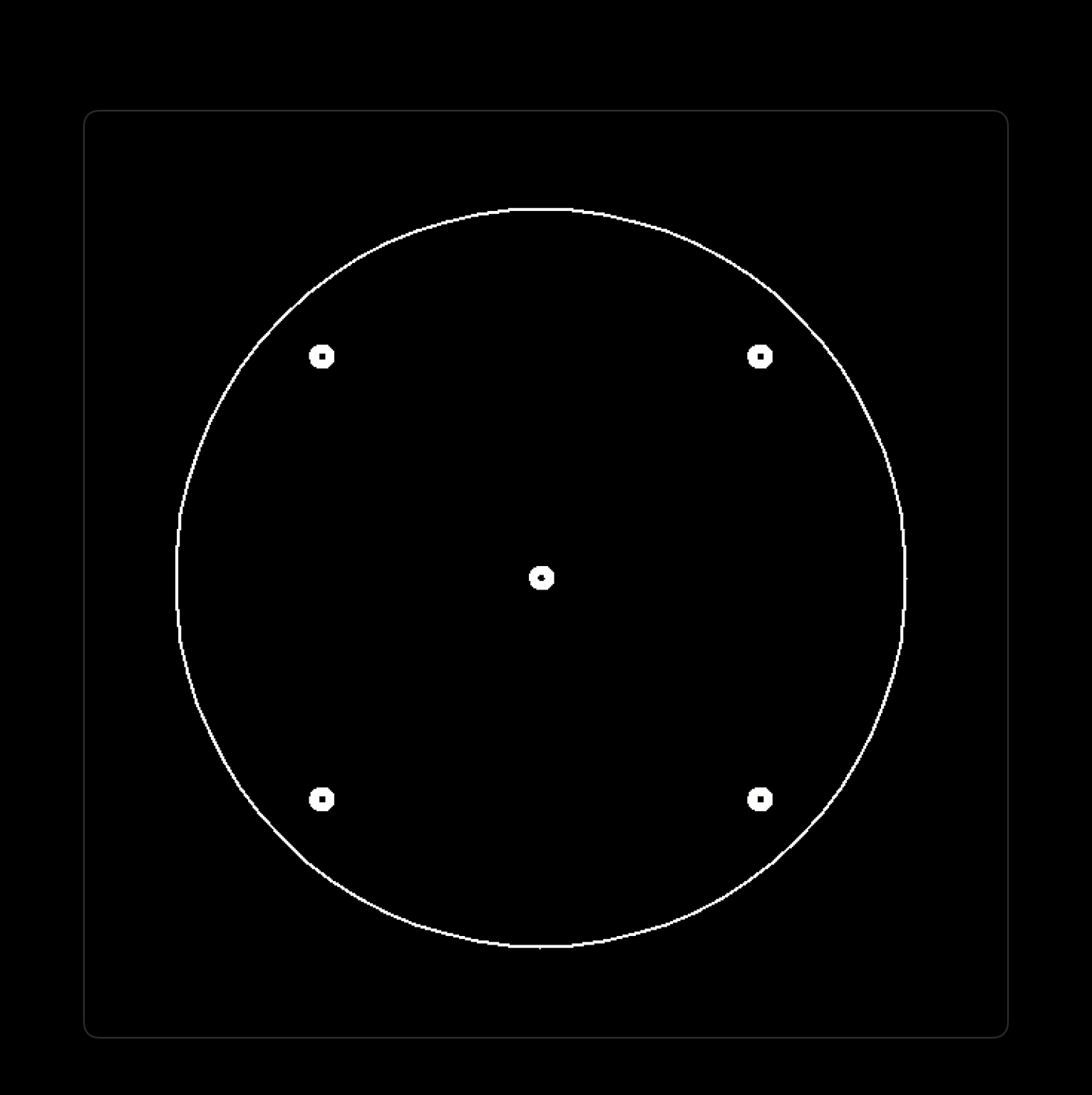}
	b)\includegraphics[width=0.28\textwidth]{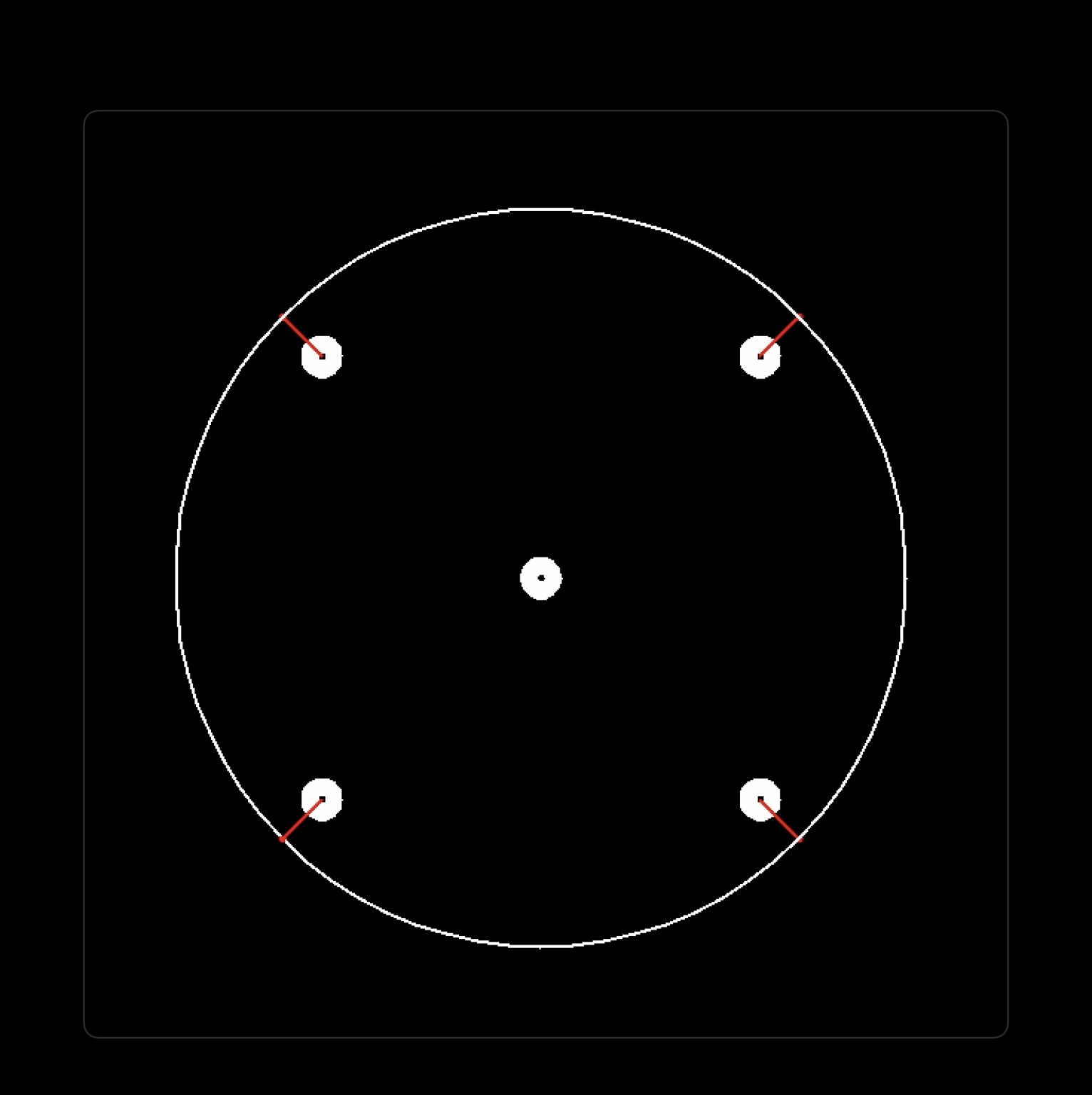}
	c)\includegraphics[width=0.28\textwidth]{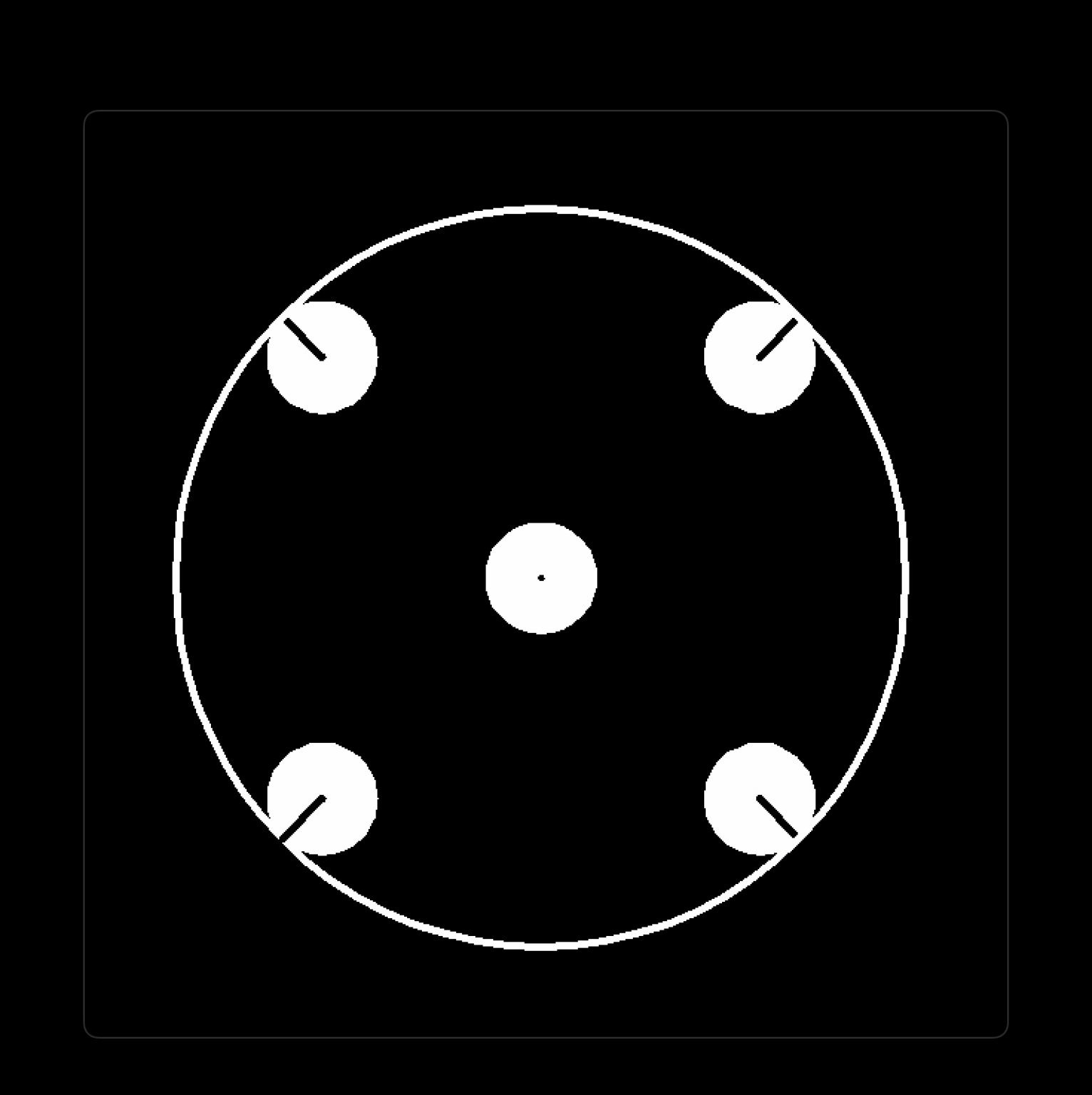}
	d)\includegraphics[width=0.28\textwidth]{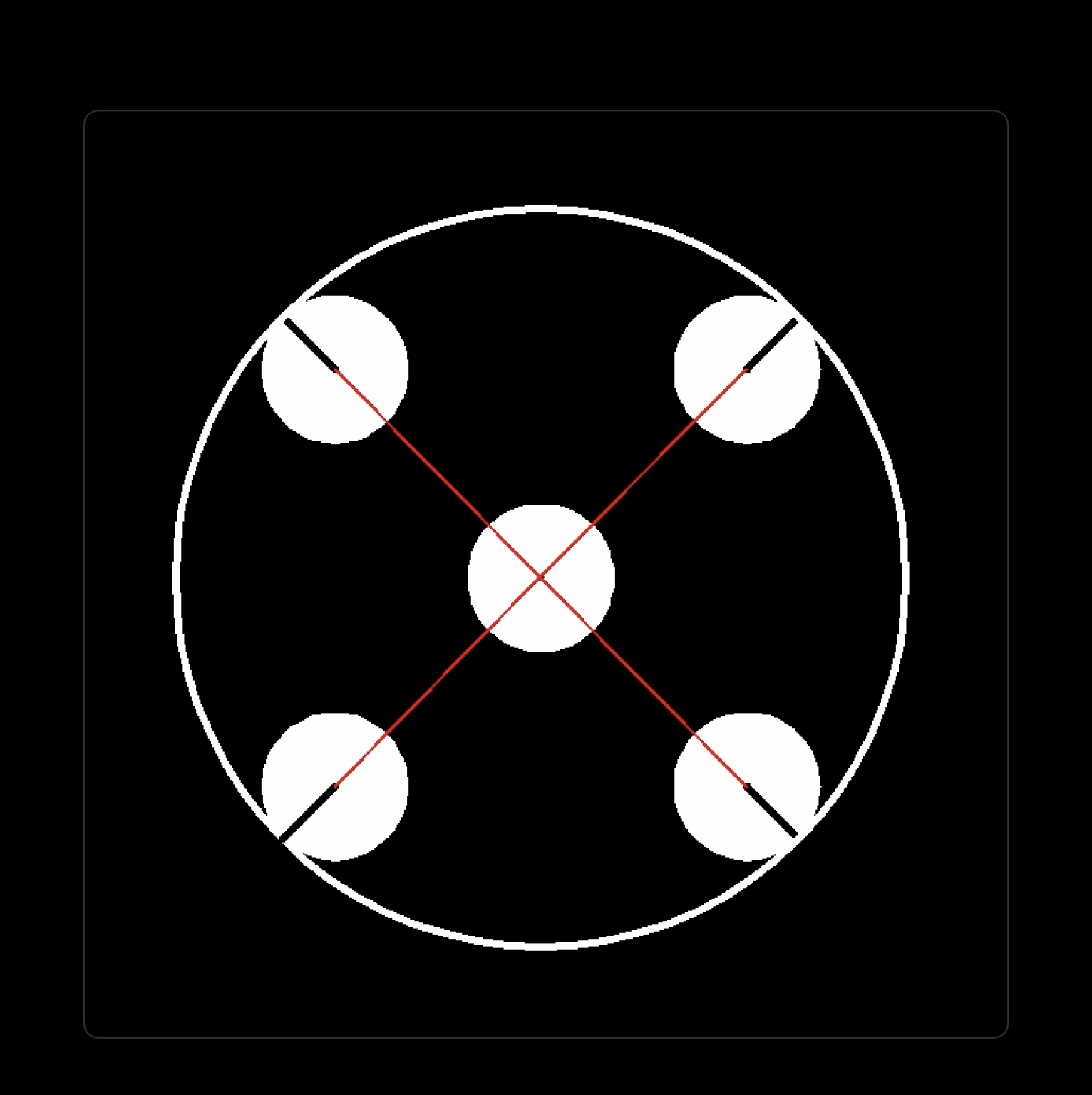}
	e)\includegraphics[width=0.28\textwidth]{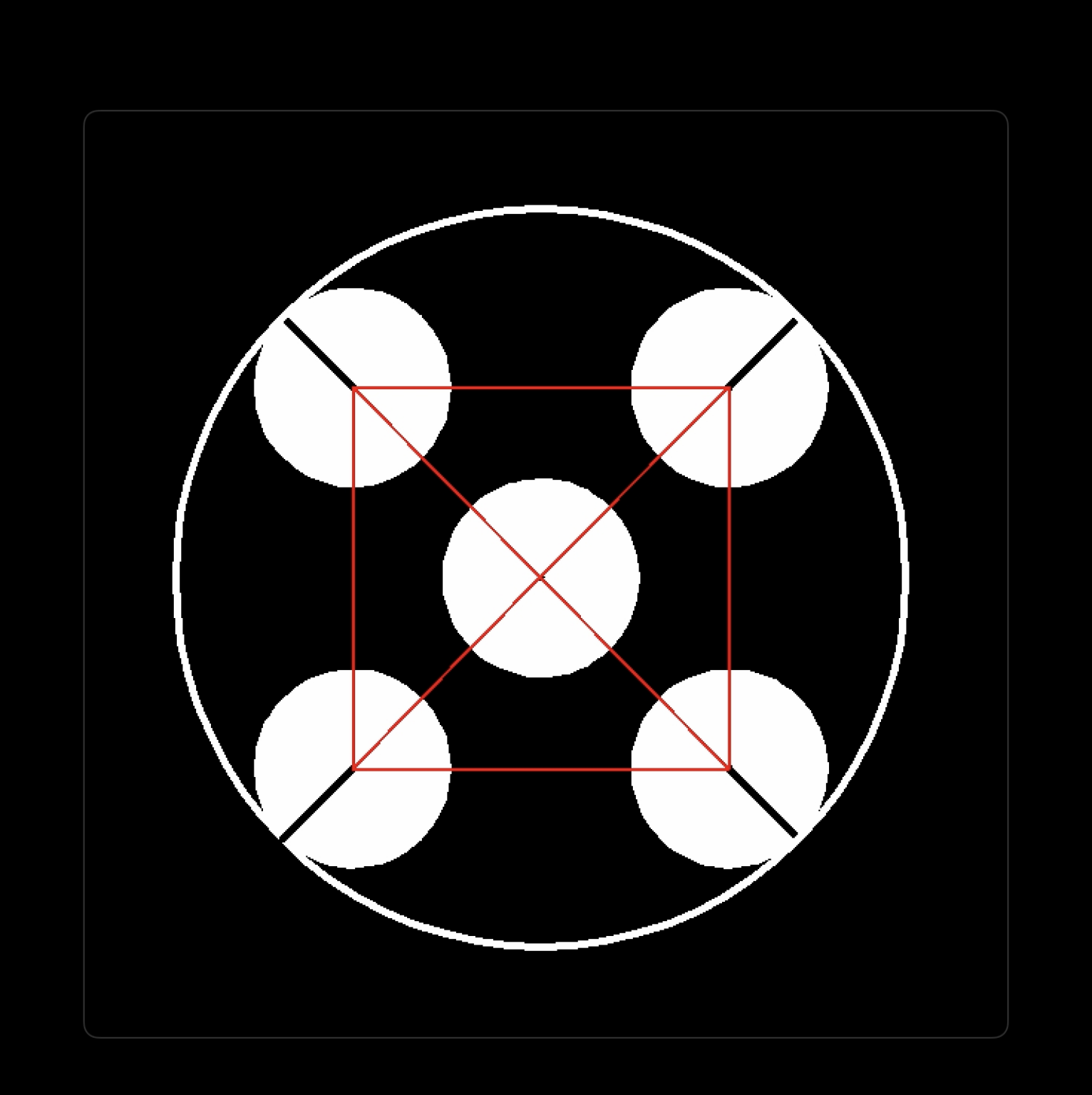}
	f)\includegraphics[width=0.28\textwidth]{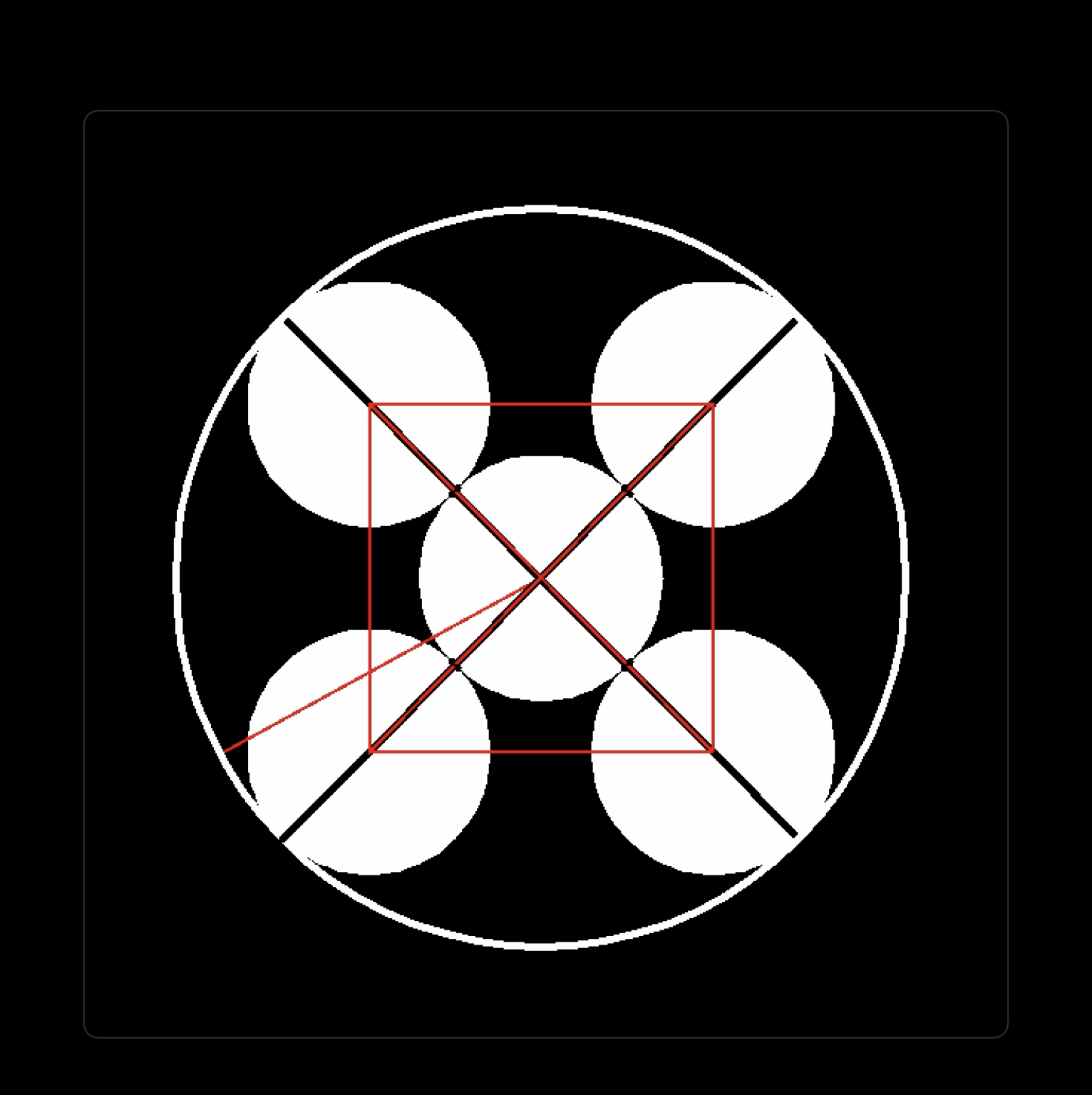}
	g)\includegraphics[width=0.28\textwidth]{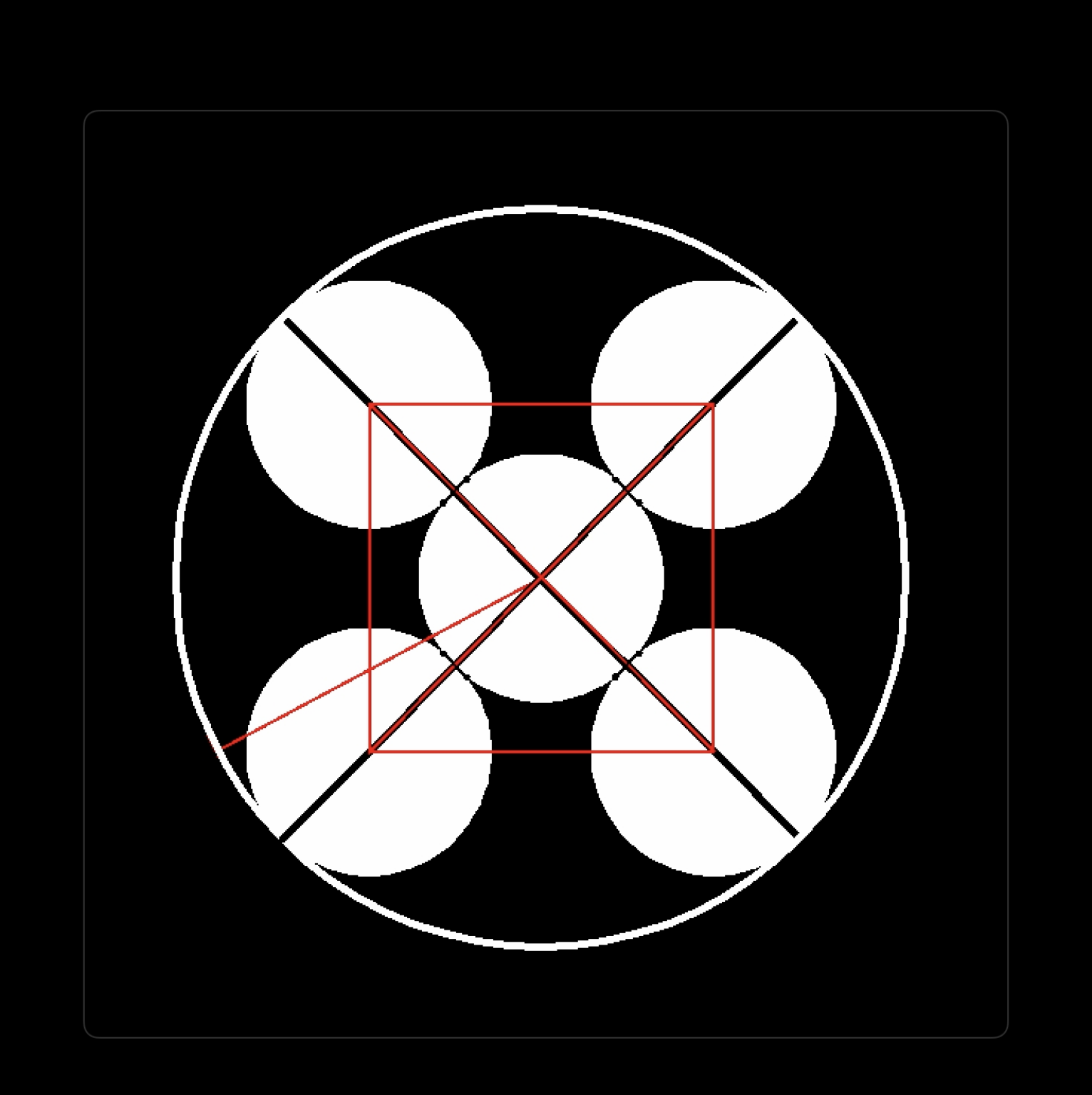}
	h)\includegraphics[width=0.28\textwidth]{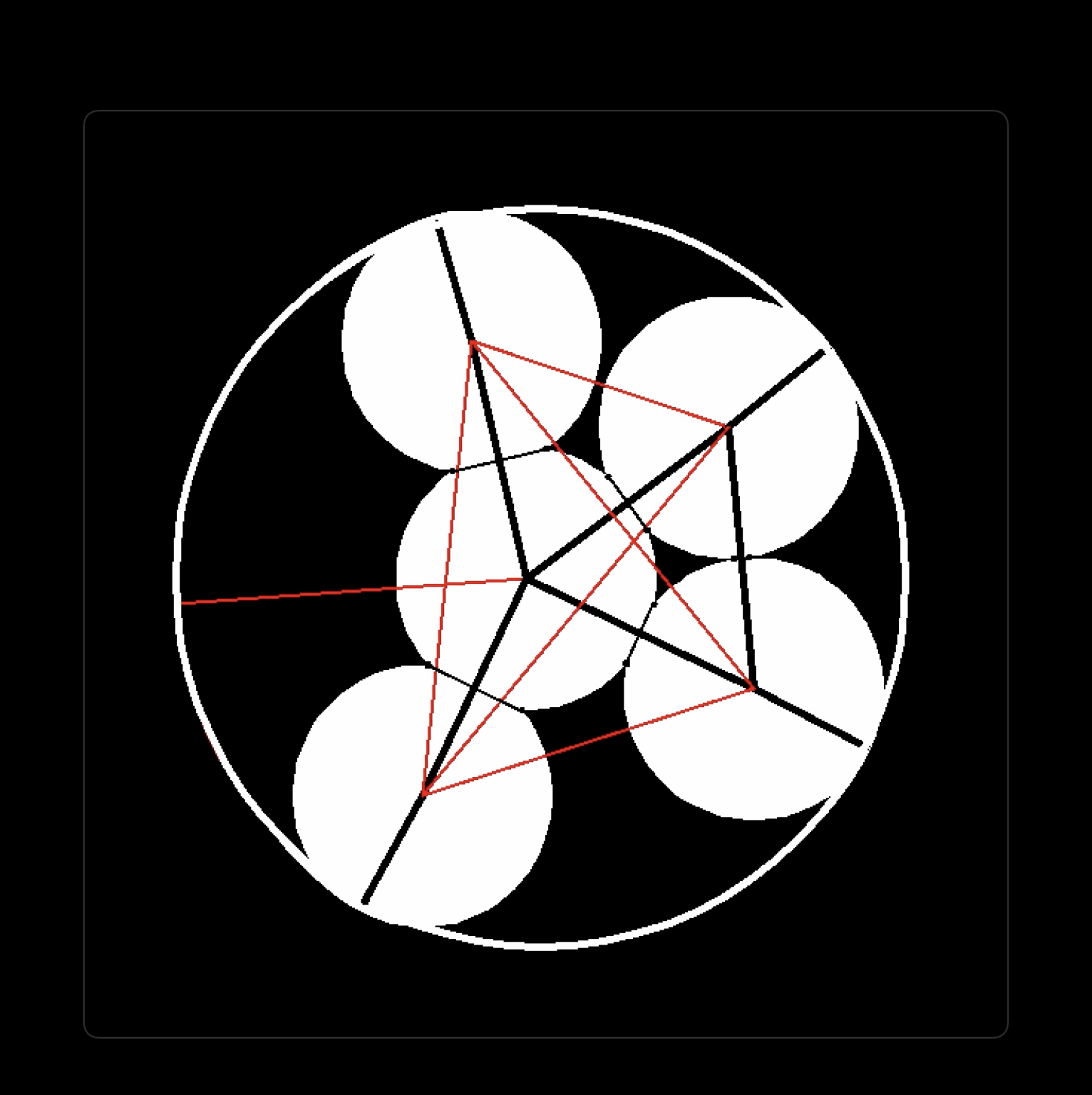}
	i)\includegraphics[width=0.28\textwidth]{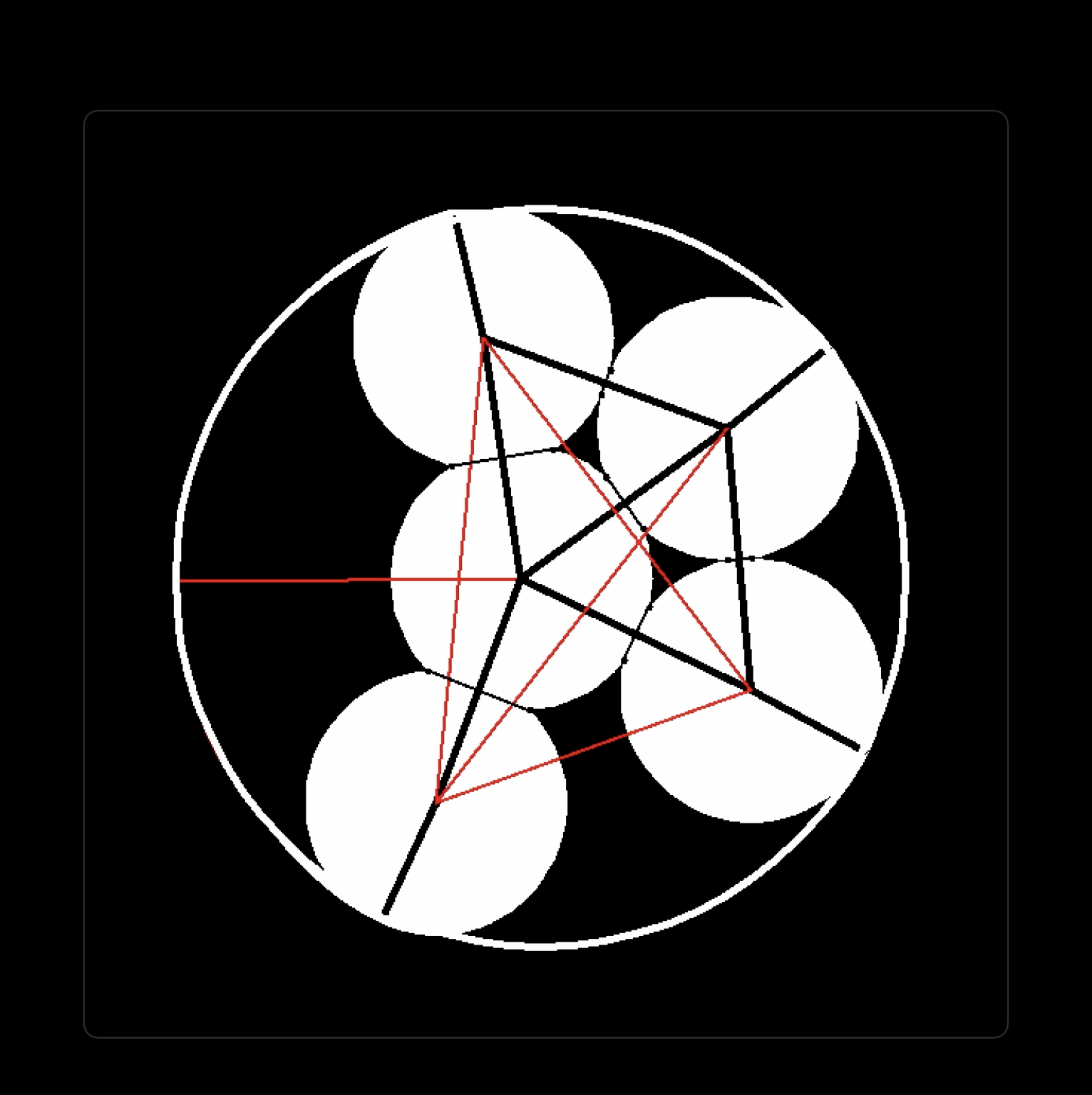}
	j)\includegraphics[width=0.28\textwidth]{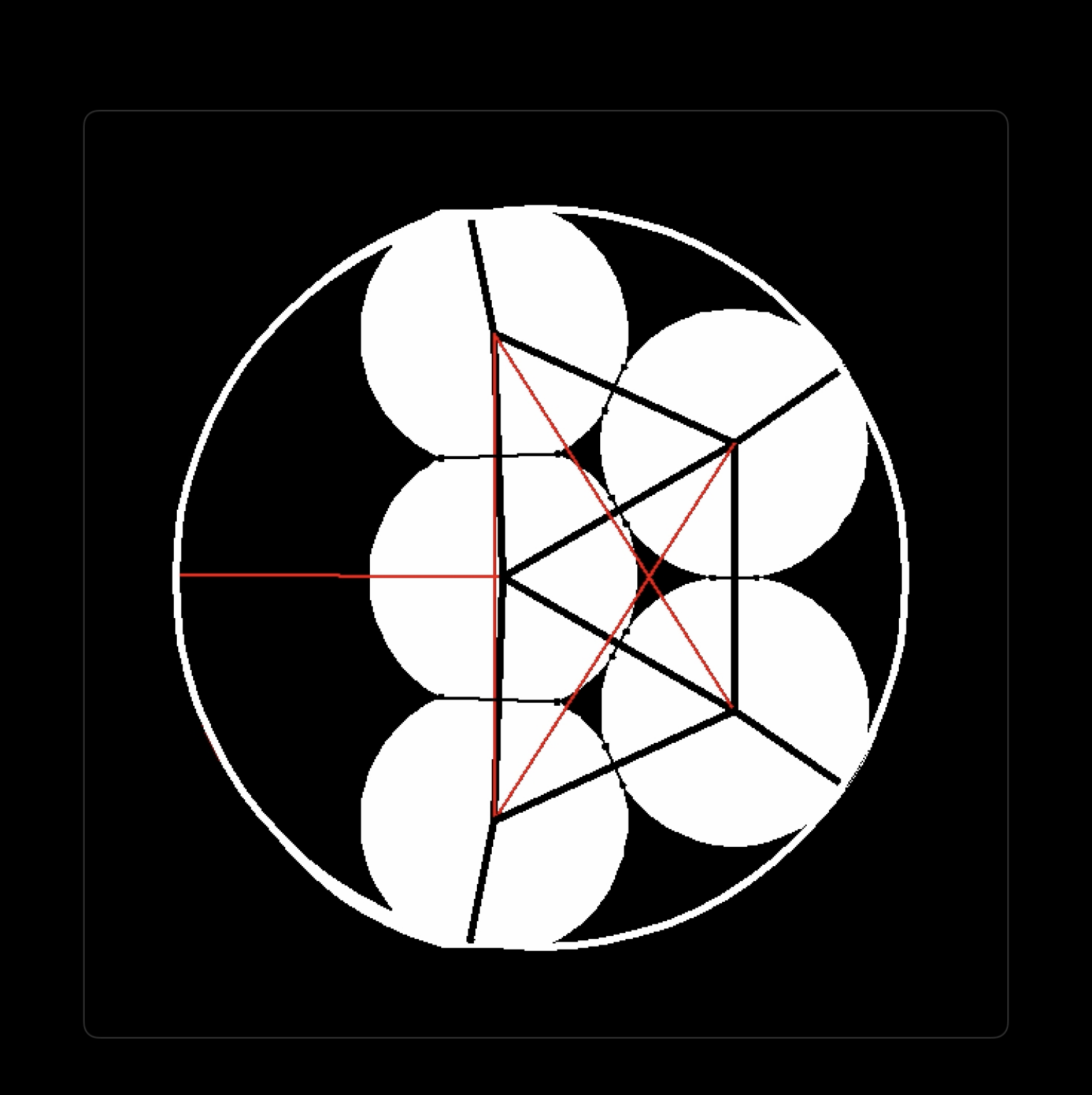}
	k)\includegraphics[width=0.28\textwidth]{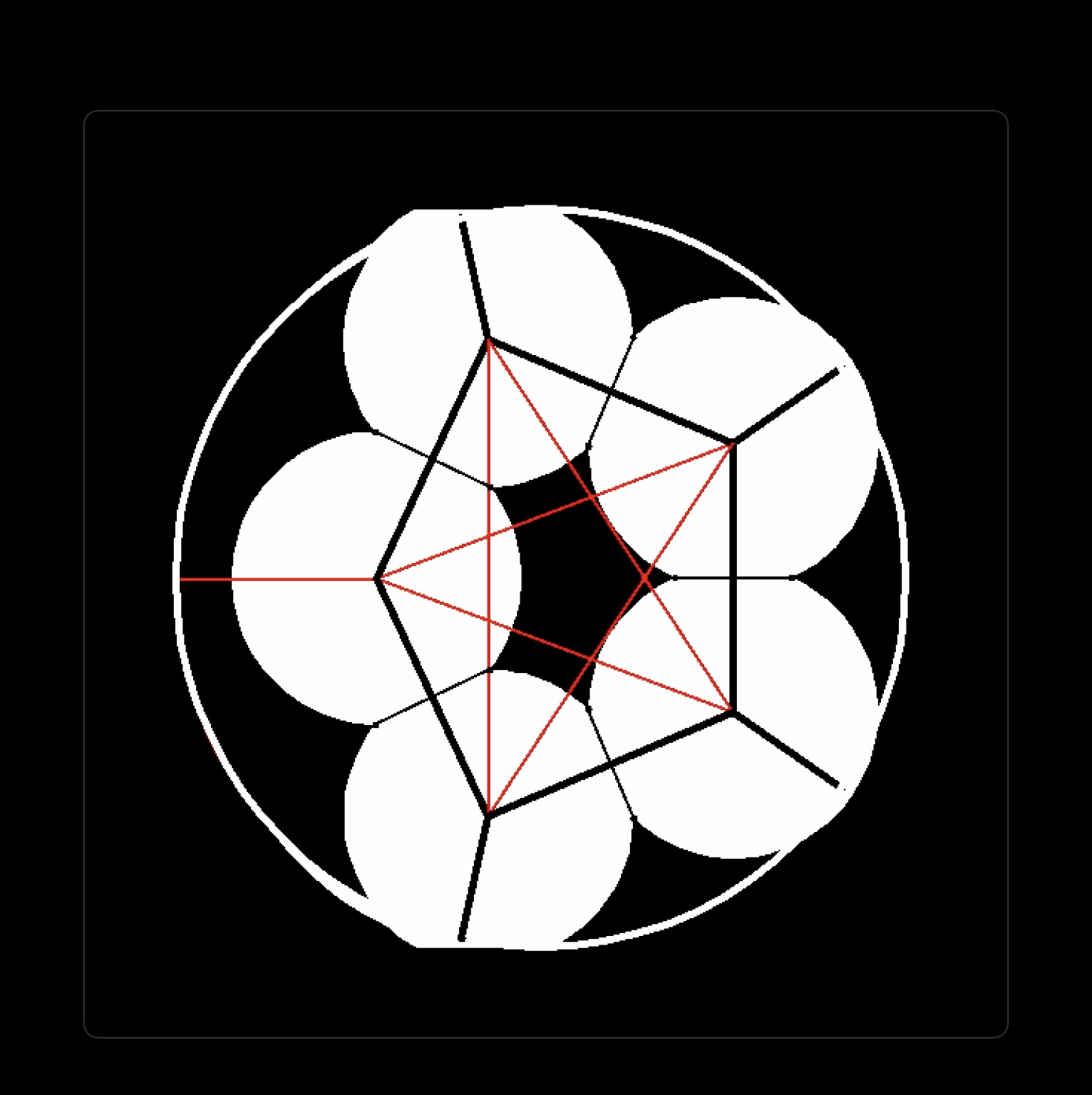}
	l)\includegraphics[width=0.28\textwidth]{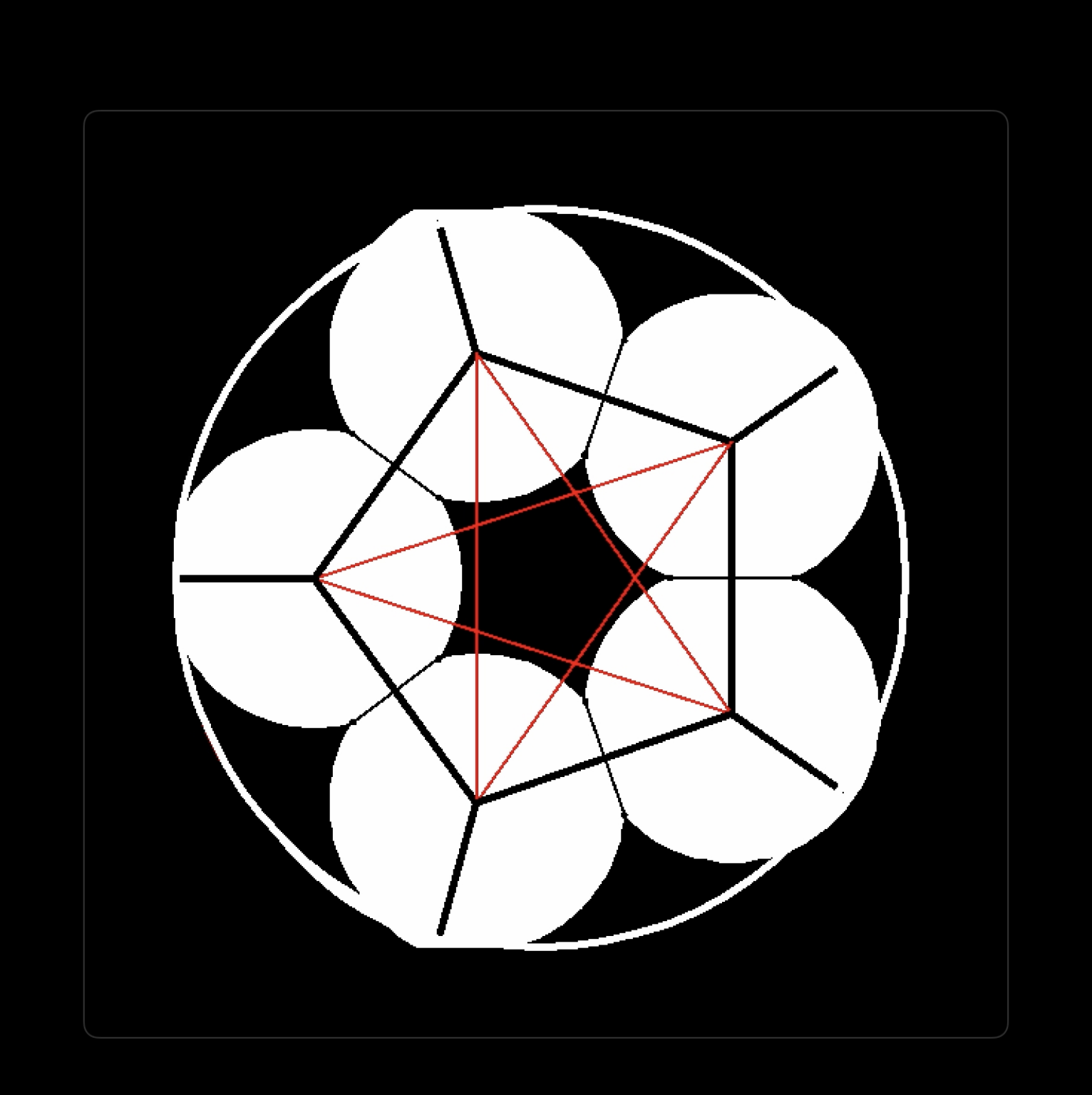}
	\caption{(Colour online)  Simulated growth of five elastic particles under circular confinement starting from a crystalline-like configuration. (a--e) Initial self-organization dominated by the formation of excluded-volume constraints, with little elastic deformation. 
		(f--g) Development of the energetic contact network progressively modifies the configuration selected during the geometrically dominated stage. \mbox{(h--l) Continued growth} and elastic loading produce a gradual rearrangement from the initial crystalline-like structure toward an amorphous-like configuration. The sequence illustrates how circular confinement modifies the mechanical pathway selected during growth. }
	\label{fig7}
\end{figure*}

The role of the confining geometry can be further clarified by repeating the same analysis for a circular container. Figures~\ref{fig7} and \ref{fig8} show two representative growth sequences obtained with the elastic model under circular confinement. 
{The diameter of the circular container was chosen
to be equal to the side length of the square container,
i.e., $2R_c=L=30$ mm. 
For comparison with the square confinement,
the nominal particle radii $R=4.61$ mm and
$R=8.45$ mm correspond to the nominal packing
fractions $\phi\approx 0.472$ and
$\phi\approx 1.587$, respectively.
Here, the nominal packing fraction is defined as
$\phi=N\piup R^2/(\piup R_c^2)$. }
As in the square box, the early evolution is governed primarily by the progressive formation of excluded-volume constraints, whereas elastic contacts become increasingly important only at larger particle sizes. The subsequent structural evolution, however, is qualitatively different because the curved boundary modifies both the topology of the accessible space and the directions along which elastic forces act.
Figure~\ref{fig7} starts from a crystalline-like configuration containing a particle close to the center of the container. During the initial growth stage [figures~\ref{fig7}(a--e)], the developing entropic network preserves this arrangement while the particles can still accommodate growth predominantly by displacement. As physical contacts subsequently develop, the energetic network begins to modify the particle positions. 
In contrast to the square box, where flat opposing walls can support directional mechanically connected pathways, the normal direction of particle-wall forces varies continuously along the circular boundary. Continued growth therefore generates a different pattern of mechanical loading, which progressively displaces the particles away from the initially selected crystalline-like configuration.
At larger particle sizes [figures~\ref{fig7}(f--l)], this evolution produces a gradual rearrangement towards an amorphous-like structure. Thus, a configuration initially compatible with the crystalline-like basin is not necessarily preserved once elastic loading becomes important. The circular boundary changes the mechanically preferred pathway and favors displacement of the centrally caged particle toward the outer region of the container. In this sense, the energetic network does not merely reinforce the structure selected by the initial entropic network; it can also reorganize it when the mechanical constraints imposed by the boundary favor another configuration.

\begin{figure*}[!ht]
	\centering
	a)\includegraphics[width=0.27\textwidth]{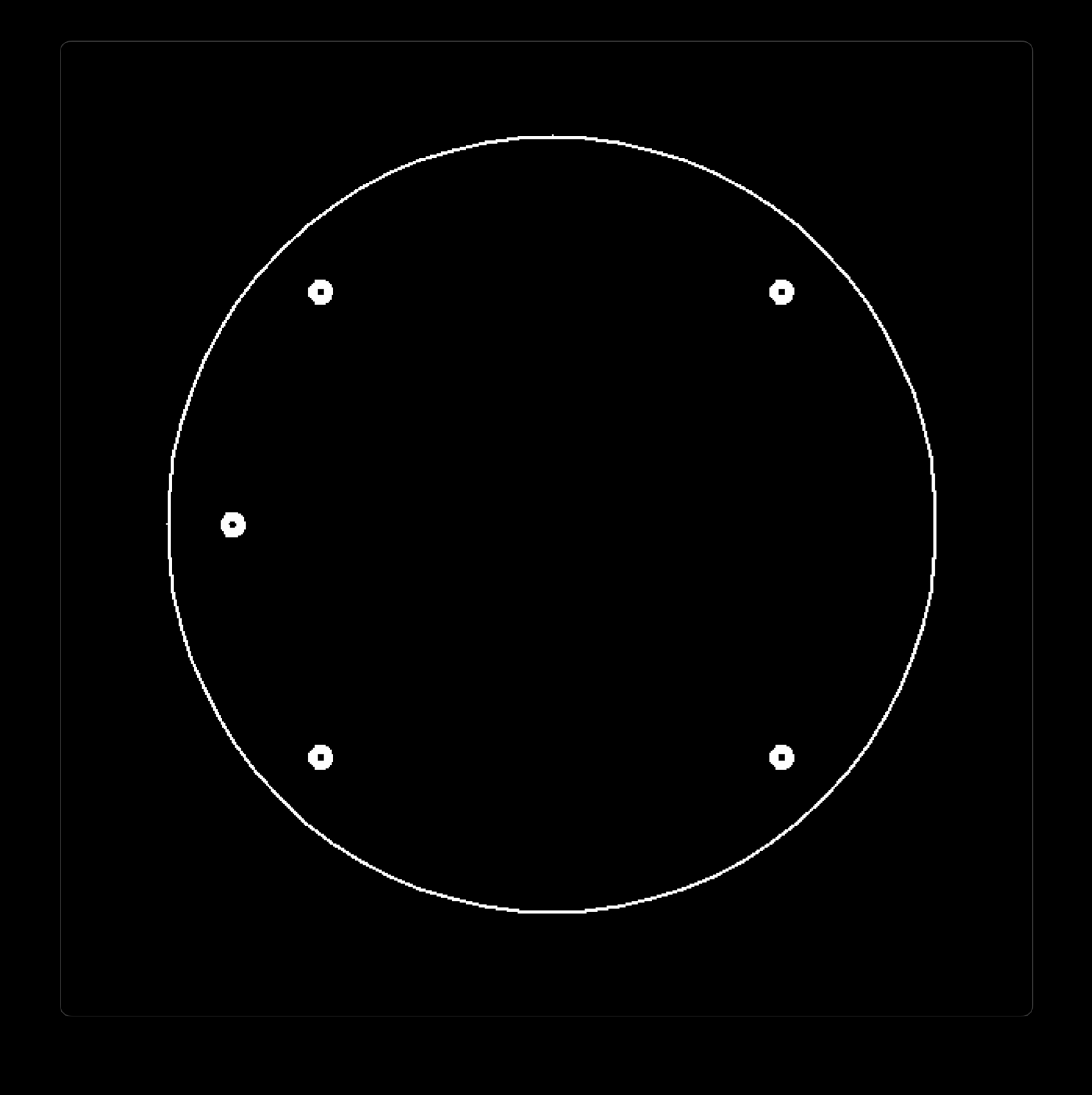}
	b)\includegraphics[width=0.27\textwidth]{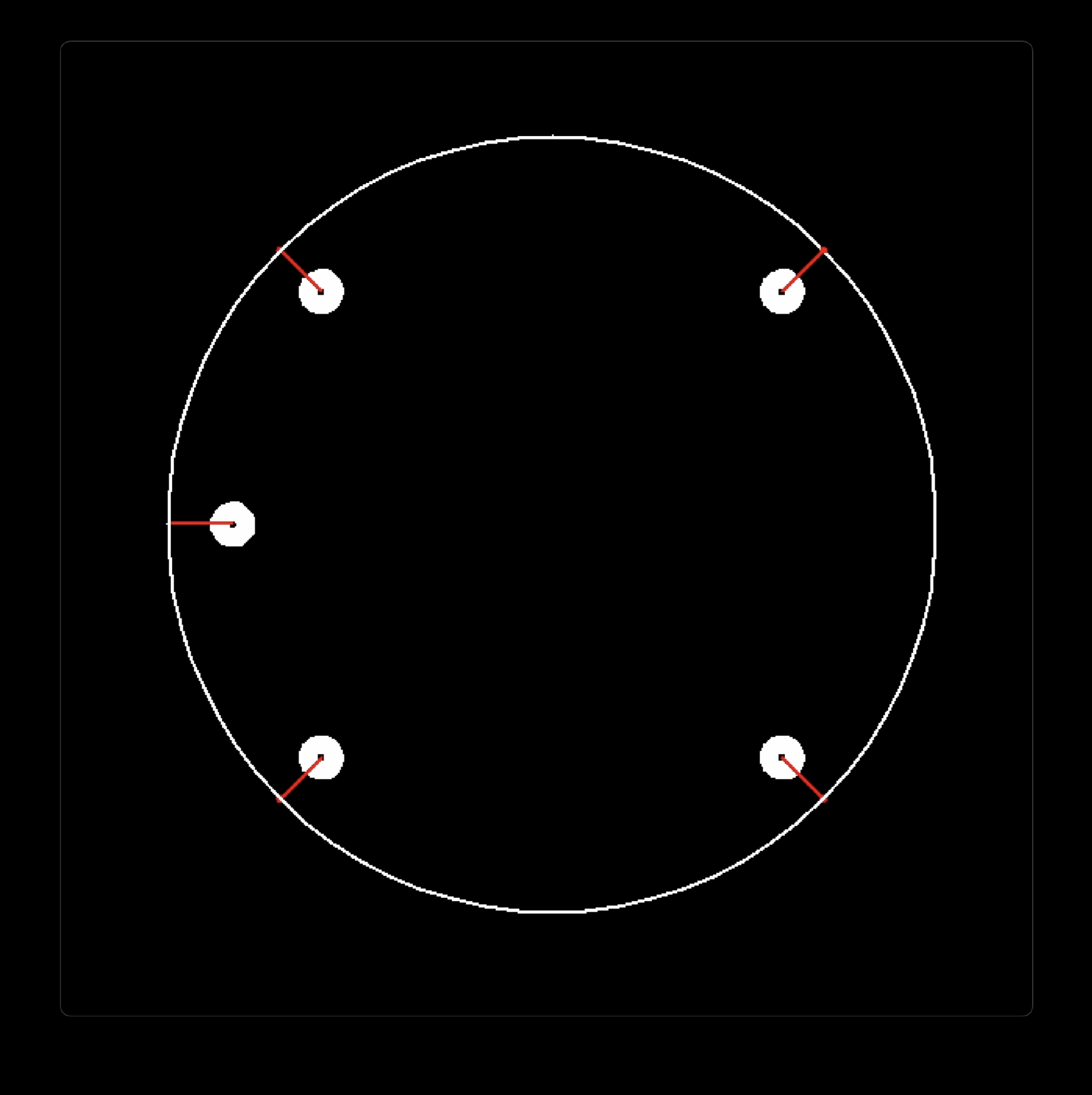}
	c)\includegraphics[width=0.27\textwidth]{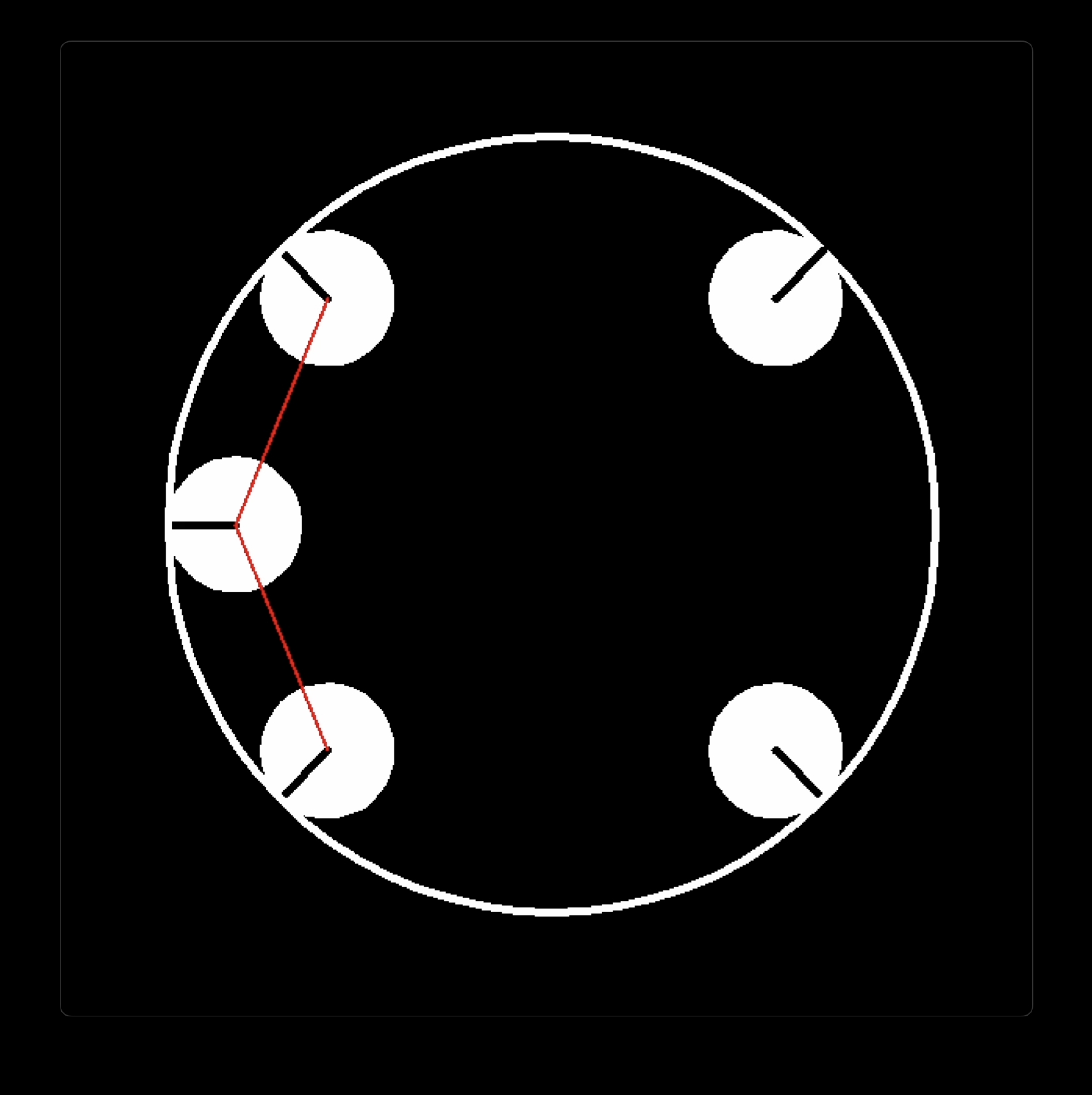}
	d)\includegraphics[width=0.27\textwidth]{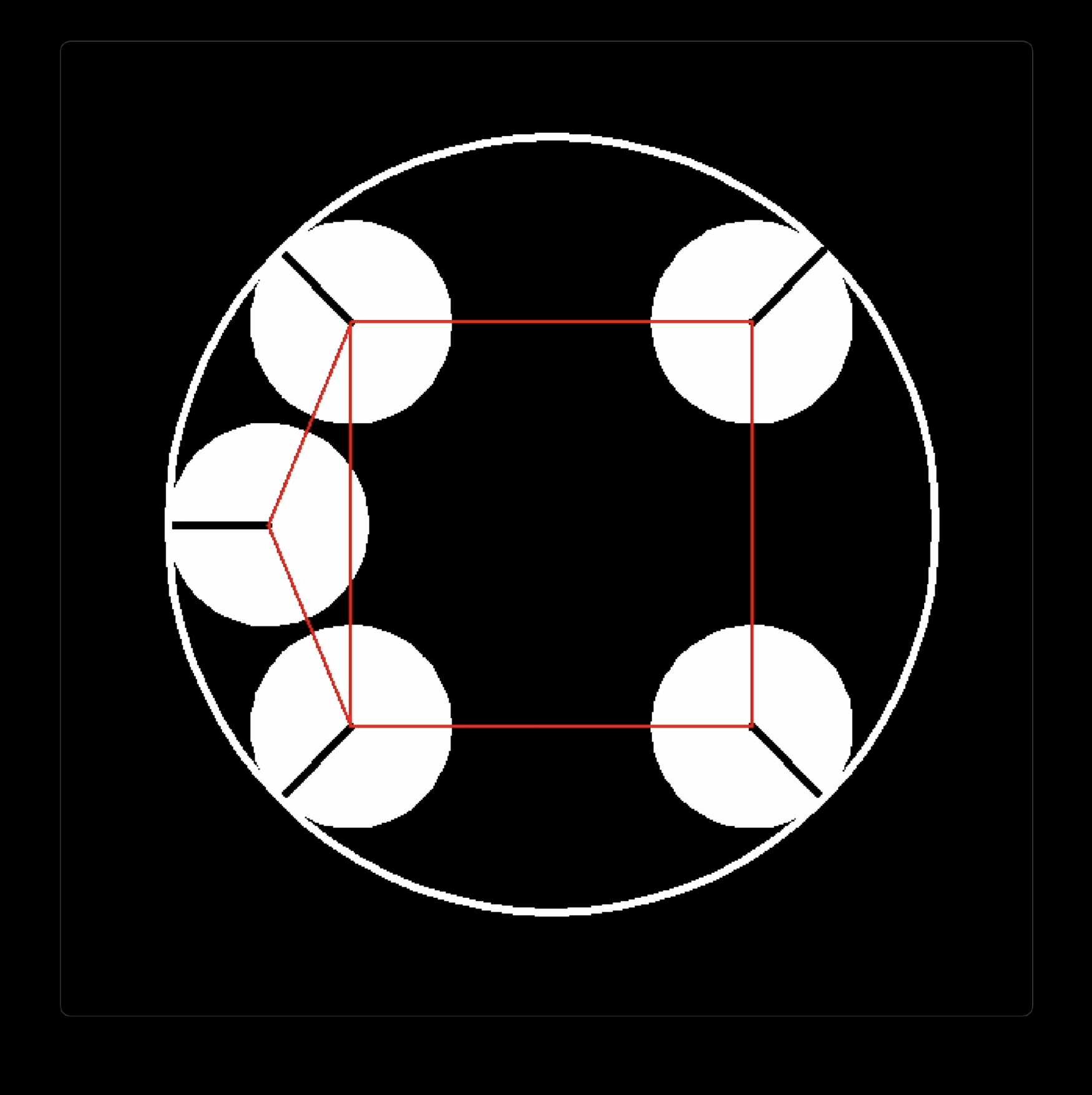}
	e)\includegraphics[width=0.27\textwidth]{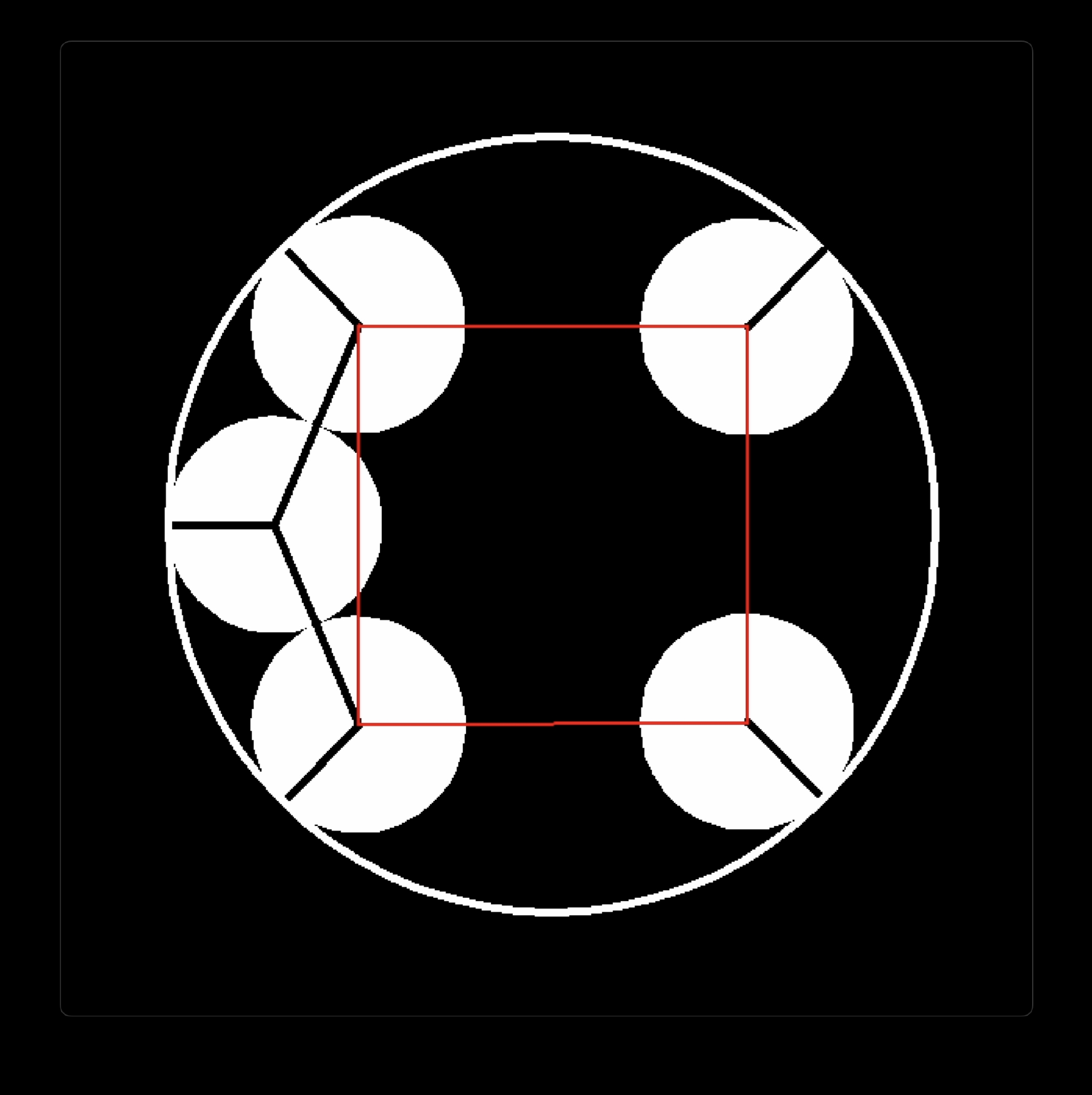}
	f)\includegraphics[width=0.27\textwidth]{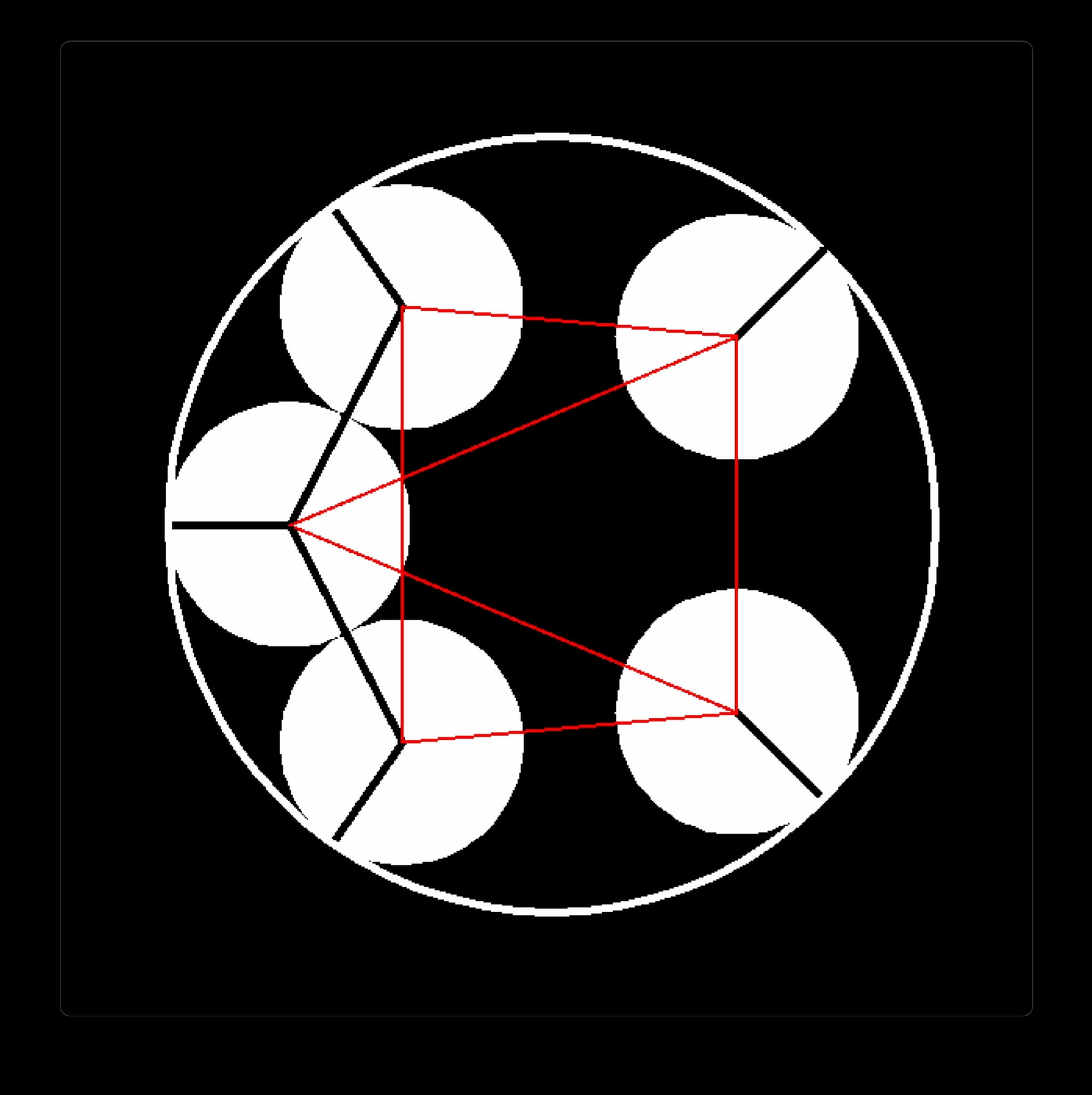}
	g)\includegraphics[width=0.27\textwidth]{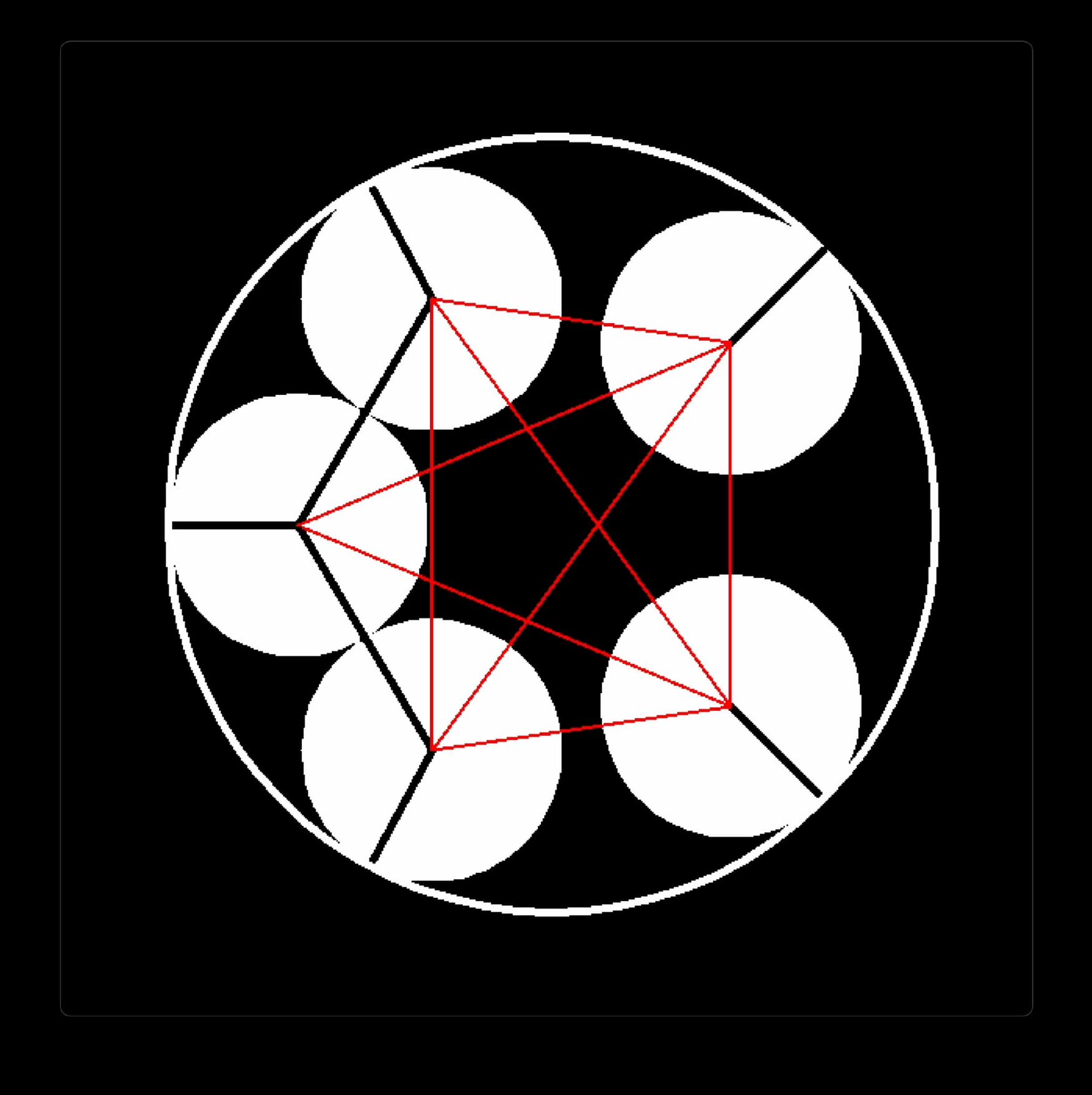}
	h)\includegraphics[width=0.27\textwidth]{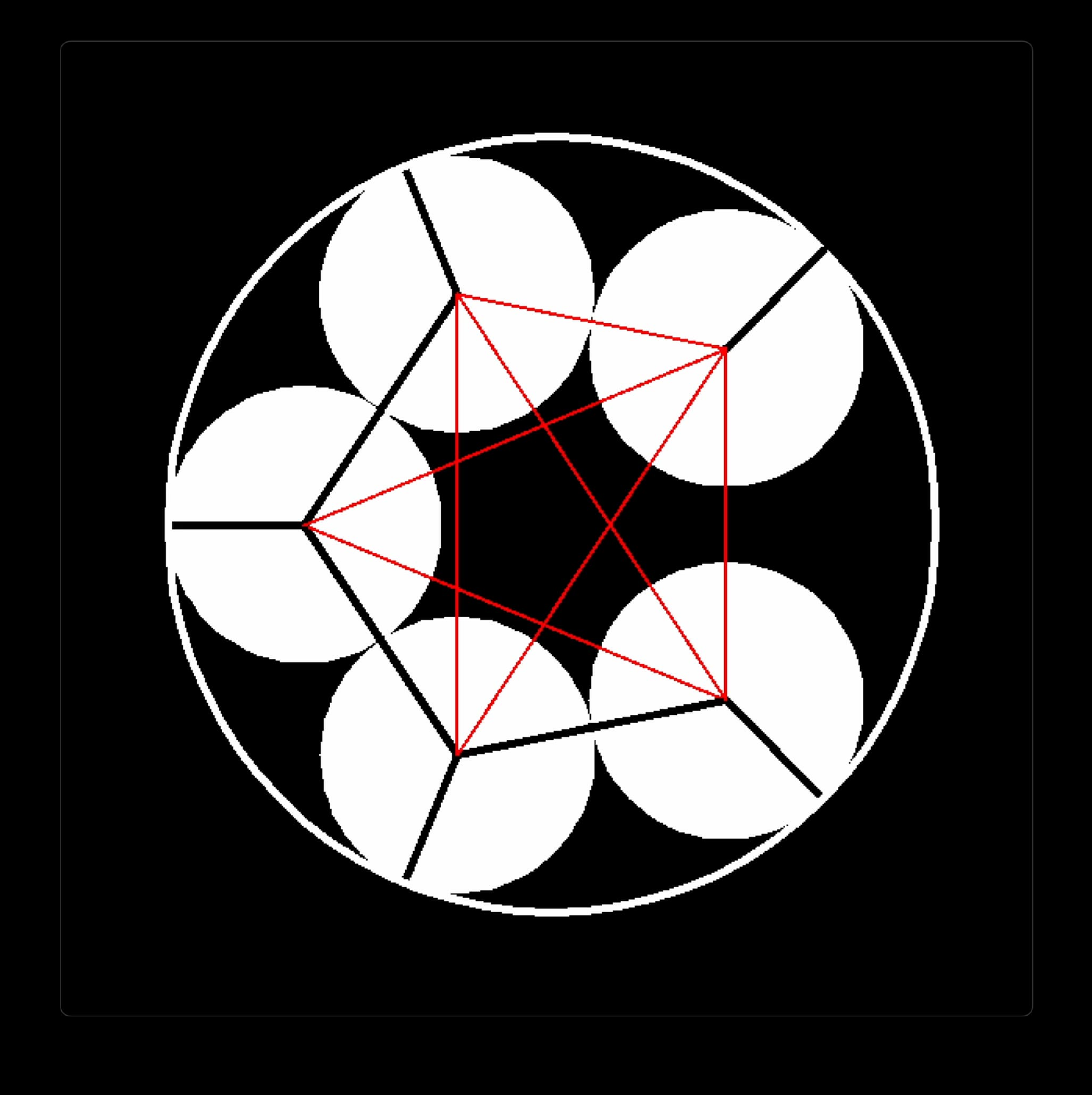}
	i)\includegraphics[width=0.27\textwidth]{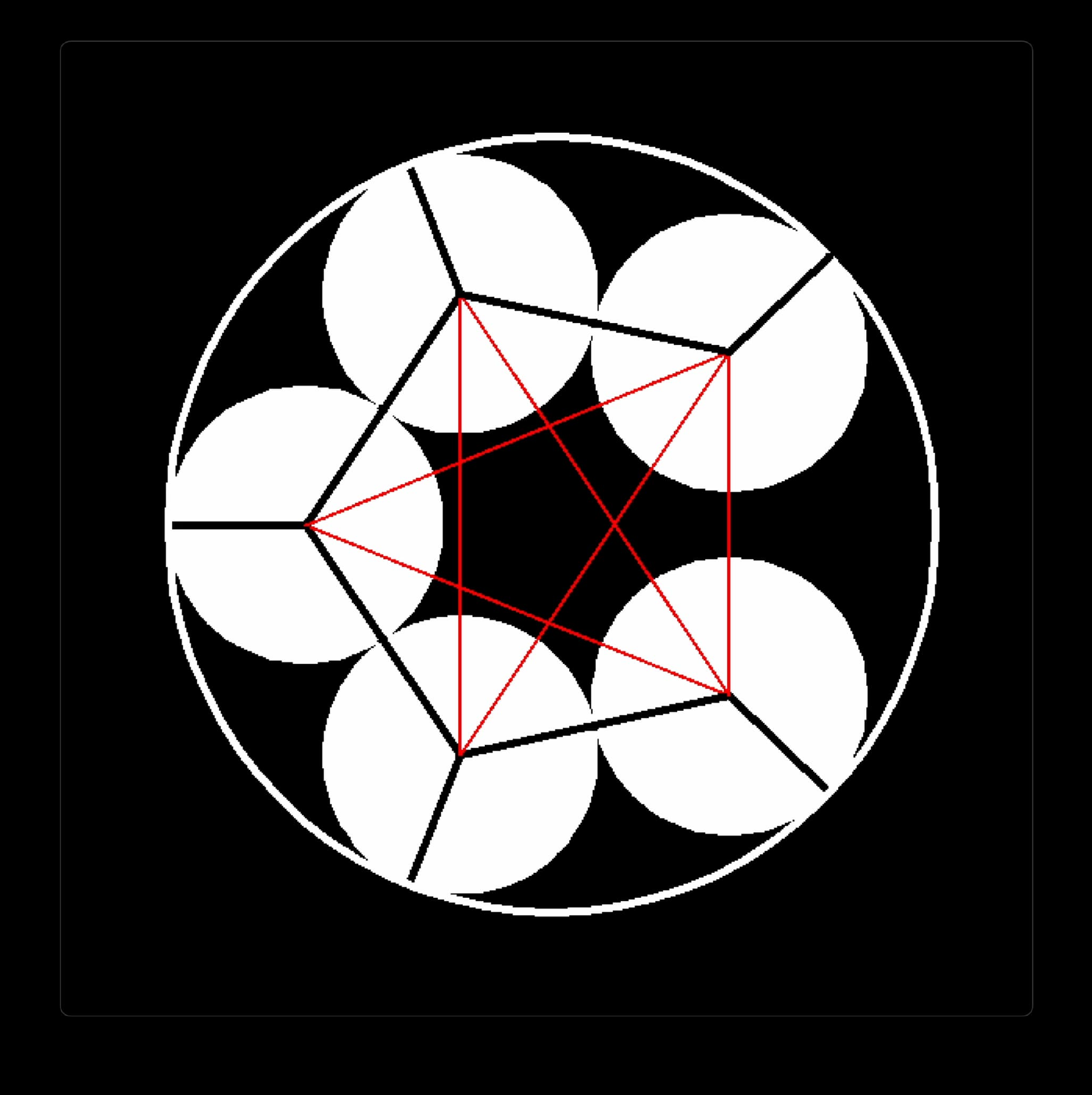}
	j)\includegraphics[width=0.27\textwidth]{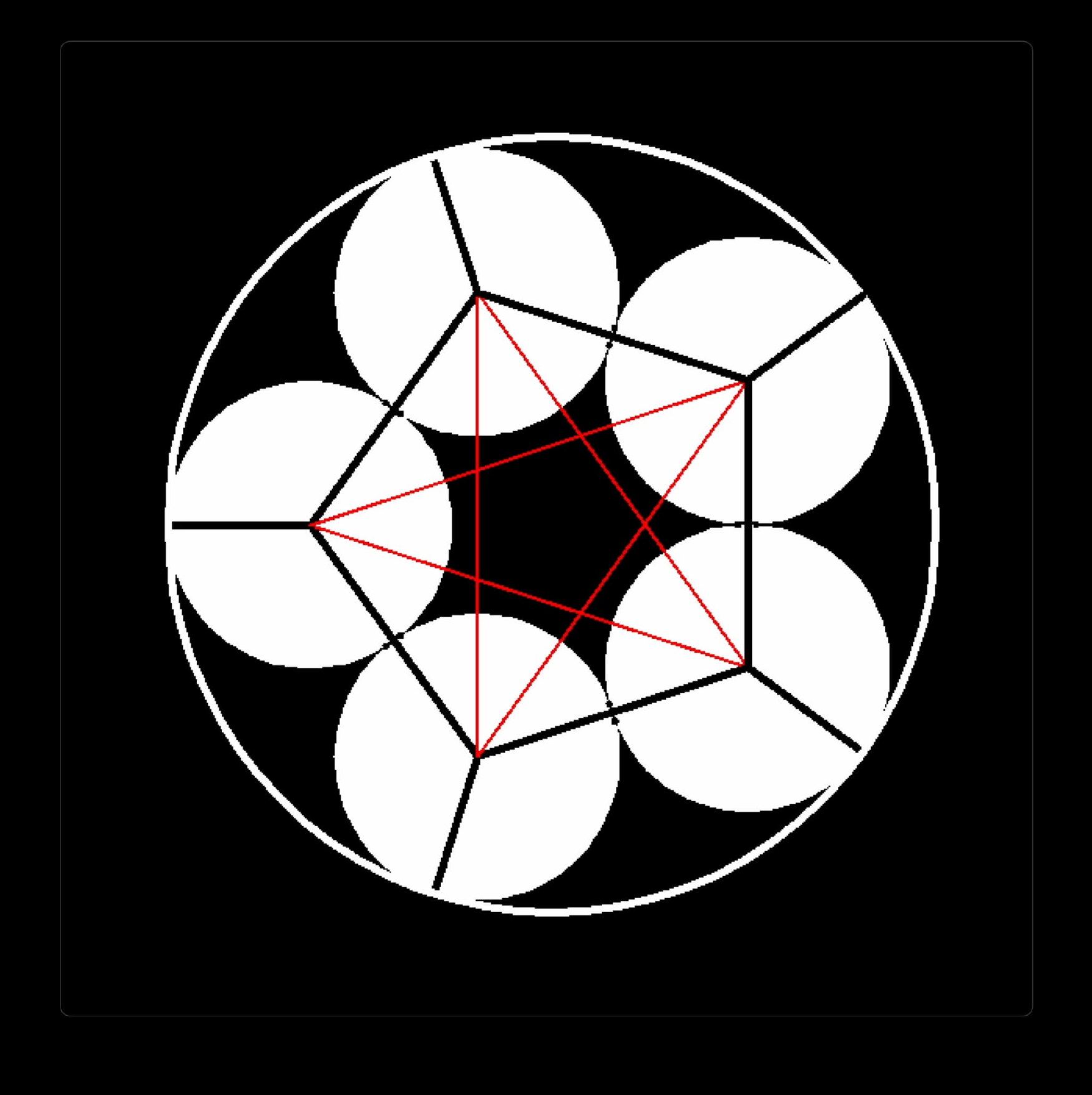}
	k)\includegraphics[width=0.27\textwidth]{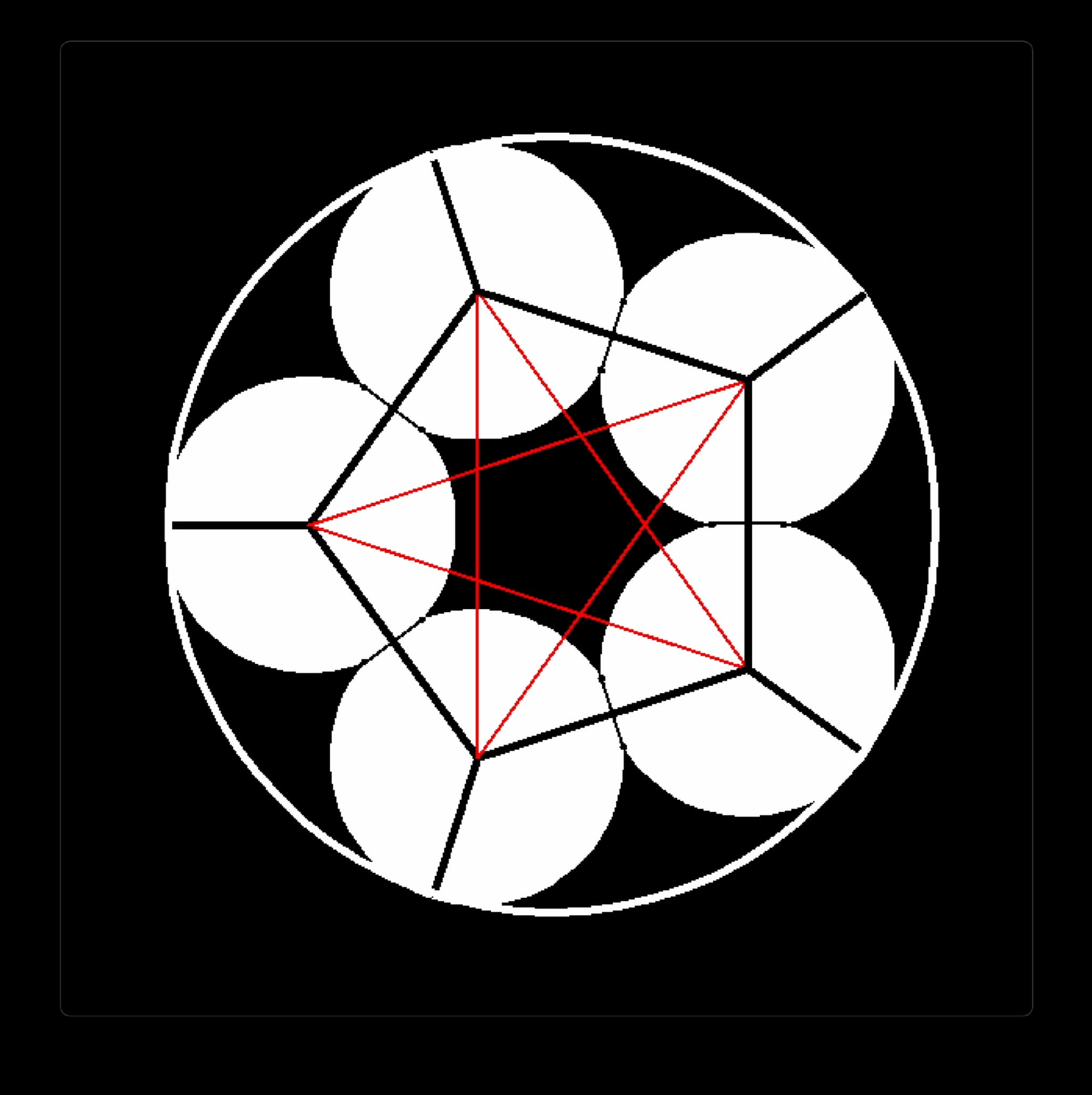}
	l)\includegraphics[width=0.27\textwidth]{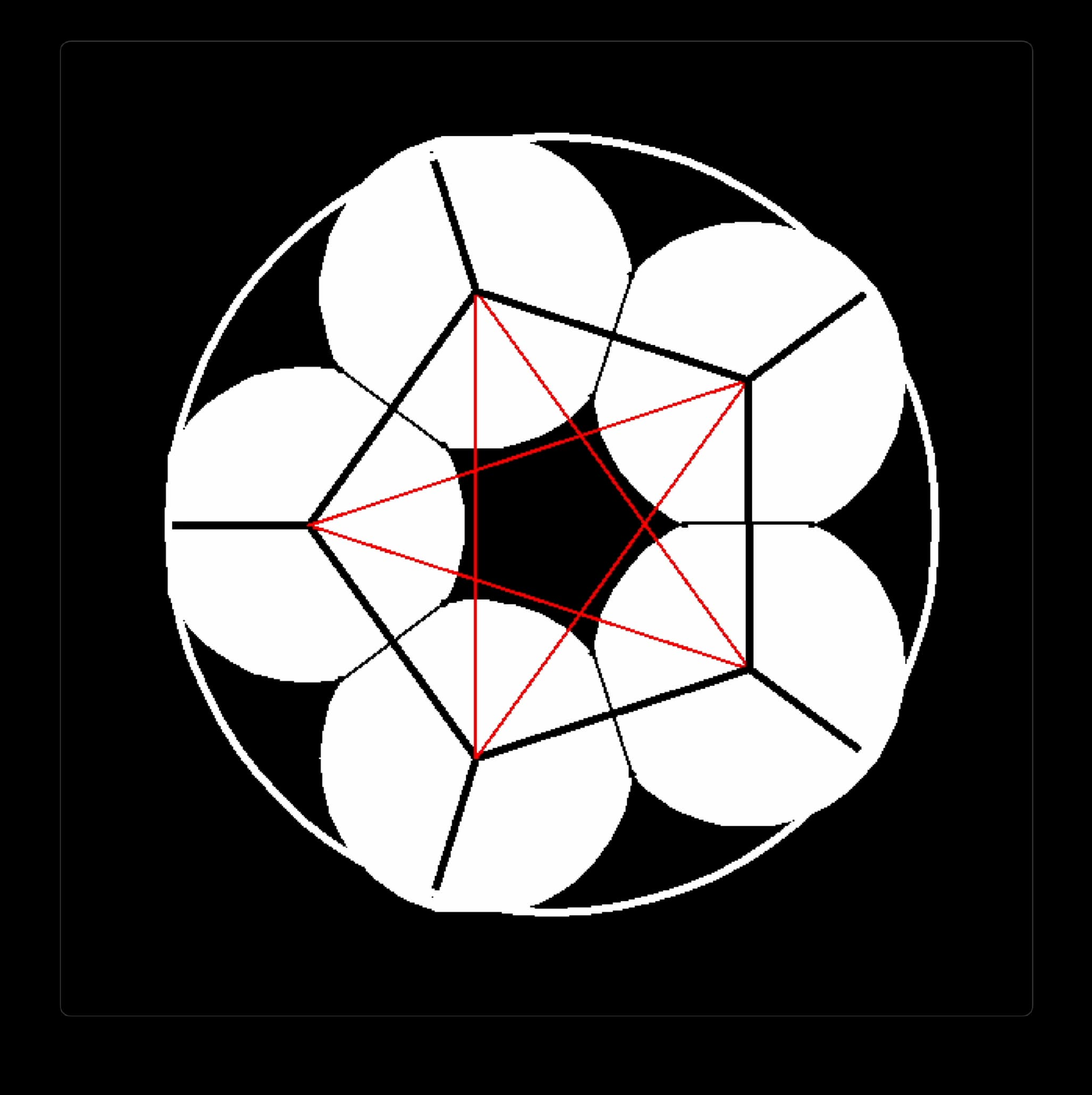}
	\caption{(Colour online) Simulated growth under circular confinement after displacing the initially central particle of figure~\ref{fig7} toward the boundary. (a--d) Formation of an entropic network whose topology is compatible with the amorphous-like configuration. (e--l) Development of the energetic contact network and subsequent elastic deformation while the amorphous-like topology is retained. Comparison with figure~\ref{fig7} illustrates the sensitivity of structural selection to the initial configuration and to the topology established during the early stage of growth.
		Supplementary video: \url{https://youtu.be/kyOVGXbuD2Q}. }
	\label{fig8}
\end{figure*}

The complementary role of the initial configuration is illustrated in figure~\ref{fig8}. Here the particle located near the center in the initial configuration of figure~\ref{fig7} is displaced toward the boundary before growth begins. This modification changes the topology of the excluded-volume constraints formed during the early stage. By approximately figure~\ref{fig8}(d), the particles have developed a cage structure compatible with the amorphous-like arrangement. Subsequent growth therefore proceeds continuously within this structural basin, without the pronounced rearrangement observed in figure~\ref{fig7}.

Once the energetic contact network becomes system-spanning, additional growth is increasingly accommodated by elastic deformation, but the amorphous-like topology established during the earlier geometrical stage is retained. Figure~\ref{fig8} thus provides the circular-confinement counterpart of figure~\ref{fig6}: in both cases, an appropriate initial arrangement produces an entropic network whose topology is already compatible with the structure subsequently stabilized during growth. The important difference is which structure is favored by the corresponding boundary geometry.

Taken together, figures~\ref{fig5}--\ref{fig8} demonstrate that structural selection during particle growth cannot be attributed independently either to the initial configuration or to the elastic energy accumulated at later stages. During the first stage, when appreciable deformation is absent, the initial coordinates determine the sequence in which excluded-volume constraints appear and thereby establish the topology of the entropic network. This geometrical network defines the accessible configurational pathways and provides a memory of the formation process. During the subsequent stage, physical contacts generate an energetic network that transmits forces through the confined structure. Depending on its compatibility with the pre-existing geometrical constraints and with the boundary geometry, this network may either stabilize the selected configuration or drive the system toward another structural basin.

The comparison between square and circular confinement is particularly revealing. Flat walls permit directional force transmission and can support mechanically connected paths between opposite sides of the square box. The curved wall of the circular container instead continuously changes the direction of the wall normal and therefore redirects the forces generated by particle-wall contacts. Consequently, the same competition between geometrical constraints and elastic loading can lead to different structural pathways under the two confinement geometries. The final configuration is therefore a result of the combined effects of the initial particle arrangement, the topology developed during the geometrically dominated stage, and the mechanical constraints imposed by the boundary.

The simulation results therefore suggest that the structural evolution of the confined hydrogel particles can be separated into two closely coupled stages. During the first stage, particle growth is accommodated predominantly by translational rearrangements, while overlaps of the excluded volumes progressively restrict the accessible configurational space. The resulting entropic network divides this space into geometrically constrained regions and produces cages that determine which structural configurations remain accessible. Since appreciable particle deformation has not yet developed, this stage is governed primarily by geometry and is closely related to the configurational landscape of the corresponding hard-disk system.
This interpretation is consistent with the free-volume picture developed for hard-particle systems. In extended hard-disk systems, changes in the connectivity of free volume have been associated with a percolation transition from extensive to localized free volume~\cite{Hoover}. For the present system of only five particles, no thermodynamic percolation transition is implied; nevertheless, the same geometrical idea is useful for describing how increasing particle size progressively divides the accessible space and produces connected excluded-volume constraints. 
{Similarly, the restrictions arising during this stage should be understood as geometrical bottlenecks for overlap-free particle rearrangements, rather than as thermodynamic free-energy barriers or barriers in the microscopic potential energy of the hard-disk reference system.}
As demonstrated for confined hard disks by Hunter and Weeks~\cite{Weeks}, projection of the full configurational space onto a reduced coordinate can produce an effective free-energy landscape containing minima and barriers even though the potential energy of all allowed hard-particle configurations is identical.

The second stage begins when the geometric freedom available for further rearrangement becomes sufficiently restricted so that continued growth produces appreciable particle-particle and particle-wall deformation. The corresponding elastic contacts form the energetic network, which develops within the geometric constraints established during the first stage. 
{Initially, these contacts may simply displace particles along geometrically accessible pathways without producing appreciable elastic deformation.}
Once mechanically connected paths extend across the confined structure, however, further growth can produce substantial elastic deformation and storage of mechanical energy.
The subsequent response depends on the compatibility between the energetic network and the topology already established by the entropic network. When both favor the same structural arrangement, as illustrated by figures~\ref{fig6} and~\ref{fig8}, continued growth predominantly reinforces that configuration and is accommodated through elastic deformation. When mechanical loading is incompatible with the geometrically selected configuration, as in figures~\ref{fig5} and \ref{fig7}, elastic energy can accumulate until a collective rearrangement becomes accessible. The energetic network can then reorganize the structure and carry the system to another basin of the configurational landscape.

This picture provides a physical interpretation of the adaptability and cooperativity introduced in our previous work~\cite{Huerta_elastic}. Adaptability corresponds to the capability of the deformable particles to accommodate continued growth within a configuration selected by the geometrical constraints, whereas cooperativity emerges when mechanically connected particles respond collectively to the elastic loading. Therefore, the two phenomena are  not independent of the preceding self-organization stage: they develop within, and are conditioned by, the topology generated during formation of the entropic network.

The comparison between square and circular confinement further shows that this mechanism is controlled not only by particle interactions but also by boundary geometry. The flat walls of the square box permit directional transmission of elastic forces and provide mechanical pathways that are absent, or differently oriented, under circular confinement. Consequently, particle deformability does more than soften the hard-disk geometrical constraints: together with the confining boundary, it modifies the accessible pathways between structural configurations. The resulting landscape is therefore determined by the interplay of excluded-volume geometry, elastic deformation, and the history of network formation.

Finally, the simulations provide a consistent interpretation of the experimentally observed transition in figure~\ref{fig1}. The long-lived amorphous-like arrangement corresponds to a configuration selected and temporarily stabilized by the geometrical constraints formed during growth. Continued hydration subsequently produces a mechanically connected elastic network and increasing deformation. Under square confinement, the resulting mechanical loading eventually enables a collective rearrangement toward the crystalline-like configuration. The experimentally observed transition can thus be understood as a consequence of the competition between a geometrically constrained entropic network and an increasingly loaded energetic network, rather than as either a purely hard-particle rearrangement or a purely elastic instability.

\section{Conclusions}
\label{sec-5}
In this work, we have investigated experimentally and theoretically the structural evolution of five hydrogel particles growing by hydration under quasi-two-dimensional confinement. The experiment with a square container reveals a pronounced collective rearrangement from a long-lived amorphous-like configuration toward a more ordered crystalline-like structure. By combining the experimental observations with simulations based on our previously introduced elastic model, we have interpreted this transition in terms of the competition between geometrical constraints and elastic interactions that develop progressively during particle growth.

The structural evolution can be separated into two closely coupled stages. During the initial self-organization stage, growth is accommodated mainly through particle displacement, with little elastic deformation. At the same time, overlaps of excluded volumes progressively restrict the accessible configurational space and form the entropic network. 
This network generates cages and geometrical constraints analogous to those occurring in the corresponding five-hard-disk system. 
Once the available configurational freedom becomes sufficiently restricted, continued growth produces appreciable particle-particle and particle-wall deformation. The resulting energetic network can then transmit mechanical forces through the confined structure and store elastic energy.

The simulations show that the structural pathway depends sensitively on the topology established during the initial stage of growth. Small changes in the initial particle configuration modify the sequence in which excluded-volume constraints develop and can therefore select different configurational pathways. When the subsequently formed energetic network is compatible with this geometrical organization, it stabilizes the selected structure and further growth is accommodated predominantly through deformation. When the mechanical loading becomes incompatible with the geometrically constrained configuration, elastic energy can accumulate until a collective rearrangement becomes accessible. 
{In this way, the topology of the entropic network provides a geometrical memory of formation that conditions the subsequent mechanical response, while the energetic network enables adaptability and cooperative structural reorganization.}

Comparison between square and circular confinement demonstrates that the boundary geometry is an essential part of this mechanism. Flat walls permit directional transmission of elastic forces and mechanically connected pathways between opposite sides of the square container, whereas a circular boundary continuously redirects particle-wall forces. Consequently, the same interplay between excluded-volume constraints and elastic loading can produce different structural pathways under the two confinement geometries. Elastic deformation, in turn, opens mechanically accessible pathways between structural configurations that would remain disconnected in the corresponding hard-disk system.

{The observed amorphous-like-to-crystalline-like rearrangement can thus be understood as a consequence of the competition between the entropic and energetic networks. The former characterizes the geometrical constraints on possible overlap-free rearrangements, whereas the latter provides the mechanical loading required to reorganize the structure. In the present athermal system, this competition represents the interplay between excluded-volume geometry and elastic interactions rather than between thermodynamic entropy and energy.}
The five-particle system considered here provides a minimal setting in which excluded-volume constraints, elastic deformation, confinement, and history-dependent structural selection can be followed directly. Extension to larger systems would be particularly useful for determining how these mechanisms evolve toward collective behavior characteristic of many-particle soft and deformable materials.

\section*{Acknowledgements}
A.H. thanks Natalia Trujillo and Ruth Bustos for their assistance with the hydrogel-particle video recordings, and Martha Timal for the construction of the acrylic box. A.H. also thanks Dr. Luis A. P\'erez and Dr. Alejandro Vasquez for valuable discussions and suggestions during his sabbatical research activities at the Institute of Physics, UNAM.

\ukrainianpart

\title{Енергетичний ландшафт та структурні переходи у системі просторово обмежених гідрогелевих частинок} 

\author{А. Уерта\refaddr{label1},
	А. Трохимчук\refaddr{label4}}

\addresses{
	\addr{label1}
	Факультет фiзики, Унiверситет Веракруза, кампус Арко-Сур, Paseo 112, C.P. 91097 Халапа, Мексика
	\addr{label4}
	Інститут фізики конденсованих систем ім. І.~Р.~Юхновського Національної академії наук України, вул. Свєнціцького, 1, 79011 Львів, Україна
}

\makeukrtitle

\begin{abstract}
	\tolerance=3000%
	
	Експериментально та теоретично досліджено самоорганізацію п’яти гідрогелевих частинок, розміри яких зростають унаслідок гідратації у водному середовищі в умовах квазідвовимірного обмеження контейнером квадратної форми. У системі відбувається виразна структурна перебудова з метастабільної аморфоподібної конфігурації в більш упорядковану кристалоподібну. Для опису цієї поведінки використано пружну модель, що ґрунтується на двох взаємопов’язаних мережах: ентропійній мережі, яка відображає геометричні обмеження, зумовлені збільшенням виключеного об’єму, та енергетичній мережі, яка виникає внаслідок пружних контактів між частинками, а також між частинками та стінками контейнера. На початковому етапі, переміщення частинок і поступове перекриття їхніх виключених об’ємів призводять до формування геометричних обмежень та кліток, що дає змогу зіставити конфігураційний ландшафт системи з ландшафтом п’яти твердих дисків в умовах аналогічного просторового обмеження. Зі зростанням розмірів частинок пружні контакти утворюють мережу, яка охоплює всю систему та здатна накопичувати пружну енергію. Конкуренція між геометричними обмеженнями та пружною деформацією відкриває механічно доступні шляхи переходу між структурними конфігураціями, уможливлюючи спостережувану перебудову. Отримані результати демонструють, як здатність частинок до деформації та геометрія контейнера змінюють конфігураційний ландшафт і сприяють структурній реорганізації просторово обмеженої системи м’яких частинок.
	
	\keywords м’яка речовина, енергетичний ландшафт, гідрогелі, феноменологічна пружна модель, самоорганізація, адаптивність, кооперативність, ентропійна та енергетична мережі
\end{abstract}

\lastpage
\end{document}